\documentclass[journal]{IEEEtran} %13 page
\usepackage{algorithm}
\usepackage{array}
\usepackage[caption=false,font=normalsize,labelfont=sf,textfont=sf]{subfig}
\usepackage{textcomp}
\usepackage{stfloats}
\usepackage{url}
\usepackage{verbatim}
\usepackage{cite}
\usepackage{amsmath,amssymb,amsfonts}
\usepackage{graphicx,color}
\usepackage{fix-cm}
\usepackage{afterpage}
\usepackage{tabu}
\usepackage[utf8]{inputenc}
\usepackage[english]{babel}
\usepackage{bbm} %for the indicator function
\usepackage{epstopdf}
\usepackage{amsxtra}
\usepackage{amstext}
\usepackage{latexsym}
\usepackage{dsfont} % for \mathds{N}
\usepackage{xcolor}
\usepackage{units}
\usepackage{multirow}
\usepackage{lipsum}%,graphicx,subcaption}
\usepackage{bm}
\usepackage{multicol}
\usepackage{setspace}
\usepackage{tikz}
\usepackage{booktabs} % for clean horizontal lines
\usepackage{float}

\usepackage{pifont}
\newcommand{\cmark}{\ding{51}}
\newcommand{\xmark}{\ding{55}}

\usepackage{tablefootnote}

\newcolumntype{P}[1]{>{\centering\arraybackslash}p{#1}}
\newcolumntype{M}[1]{>{\centering\arraybackslash}m{#1}}
\newcolumntype{L}[1]{>{\raggedleft\arraybackslash}m{#1}}
\newcolumntype{R}[1]{>{\raggedright\arraybackslash}m{#1}}

\usepackage{svg}

\definecolor{darkgreen}{rgb}{0,0.75,0}
\usepackage[colorlinks=true]{hyperref}
\hypersetup{
	pdfauthor = {Bumin K. Yildirim},
	pdfcreator = {Bumin K. Yildirim},
	pdfnewwindow,
	pdffitwindow=true,
	colorlinks=true,
	linkcolor=blue,       % color of internal links (change box color with linkbordercolor)
	citecolor=darkgreen,      % color of links to bibliography
	filecolor=red,        % color of file links
	urlcolor=cyan
}
\usepackage{xurl}
\newcommand{\orcid}[1]{\href{https://orcid.org/#1}{\includegraphics[width=8pt]{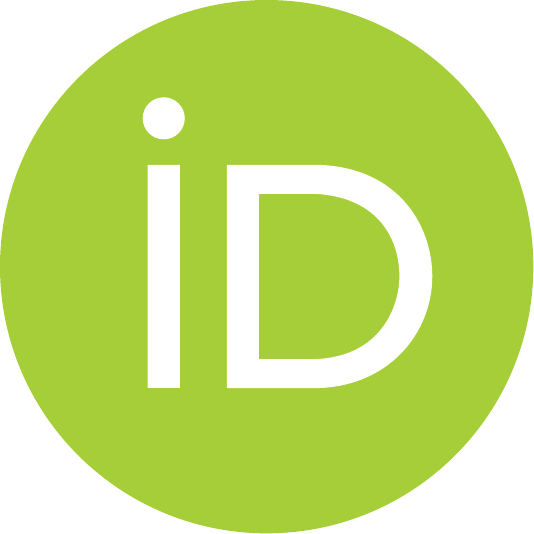}}}
\definecolor{maroon}{RGB}{186,0,0}
\definecolor{purple}{RGB}{96,26,149}
\definecolor{mavi}{RGB}{46,76,255}
\definecolor{haki}{RGB}{38,99,33}
\newcommand{\sub}{sub-6~GHz}

\usepackage{threeparttable}   % for table footnotes

\usepackage{acronym}
\input{acronym}
\makeatletter
\let\NAT@parse\undefined
\makeatother
\usepackage{algpseudocode}
\algnewcommand{\LineComment}[1]{\State \(\triangleright\) #1}
\algnewcommand{\Break}{\State \textbf{break}}
\algnewcommand{\Continue}{\State \textbf{continue}}
\usepackage{makecell}
\newcommand{\nth}[1]{{#1}^{\text{th}}}

\begin{document}
\bstctlcite{BSTcontrol}

\title{Disentangling Material and Geometric Fidelity in Ray-Tracing-Based Wireless Digital Twins}

\author{
Bumin~K.~Yildirim{,}\textsuperscript{\protect\orcid{0000-0001-5078-3224}}~\IEEEmembership{Graduate Student Member,~IEEE},
Asmaa~Abdallah{,}\textsuperscript{\protect\orcid{0000-0003-3387-9333}}~\IEEEmembership{Senior~Member,~IEEE},\\
Abdulkadir~Celik{,}\textsuperscript{\protect\orcid{0000-0001-9007-9979}}~\IEEEmembership{Senior~Member,~IEEE},
and Ahmed~M.~Eltawil{,}\textsuperscript{\protect\orcid{0000-0003-1849-083X}}~\IEEEmembership{Senior Member,~IEEE}.

\thanks{B.~K.~Yildirim,~A.~Abdallah,~and~A.~M.~Eltawil are with the Computer, Electrical and Mathematical Sciences and Engineering (CEMSE) Division, King Abdullah University of Science and Technology (KAUST), Thuwal, 23955-6900, KSA.}
\thanks{A. Celik is with the School of Electronics and Computer Science, University of Southampton, Southampton SO17 1BJ, U.K.} 
\thanks{The authors gratefully acknowledge financial support for this work from KAUST.}
\thanks{This work has been submitted to the IEEE for possible publication. Copyright may be transferred without notice, after which this version may no longer be accessible.}
}

%\markboth{IEEE TRANSACTIONS ON MOBILE COMPUTING,~Vol.~, No.~, October~2026}%
\markboth{Submitted to IEEE TRANSACTIONS ON MOBILE COMPUTING}%
{Yildirim \MakeLowercase{\textit{et al.}}: Disentangling Material and Geometric Fidelity in Ray-Tracing-Based Wireless Digital Twins}

% Remember, if you use this, you must call \IEEEpubidadjcol in the second

\maketitle

\begin{abstract}
Ray-tracing (RT)-based wireless digital twins (DTs) are increasingly used to generate site-specific channel data, yet how geometric completeness and radio material accuracy, independently and jointly, affect channel properties remains underexplored. This paper addresses this gap with six fidelity scenarios in Sionna RT on a suburban CARLA map, which cross three geometry levels, namely buildings, street-level objects, and foliage, with concrete-only and high-fidelity (HF) material assignments. We evaluate multipath channel metrics across the $3.5$, $13$, $28$, and $60$ GHz bands, encompassing map-wide links alongside targeted open line-of-sight (LoS), vegetated, and reflection-dominated non-LoS (NLoS) regions, in terms of path counts, delay and angular spreads, dominant-path phase, capacity, Doppler spread, and multipath similarity. The results show that the dominant fidelity element depends on the propagation condition. In the NLoS region, the materials have the largest effect on the effective number of paths, the dominant-path phase, and the capacity. In the vegetated region, omitting foliage preserves LoS paths that the reference scene blocks, thereby overestimating capacity relative to the reference by a factor of $1.64$ at $3.5$ GHz and $1.87$ at $60$ GHz. In the open LoS region, street-level objects and their materials leave the capacity almost unchanged, yet omitting them underestimates the root-mean-square Doppler spread of a moving receiver by about 45\%. The effect of the materials also depends on the geometry, and map-wide averages dilute these regional effects. Finally, the added geometry increases the solver time only modestly, and the HF materials add a negligible cost, so the main cost of an HF DT lies in scene preparation.
\end{abstract}


\section{Introduction} \label{sec:intro}

\IEEEPARstart{D}{igital twins} (DTs)\acused{dt} are virtual replicas of wireless communication environments and are expected to play a central role in the design and operation of \ac{6g_adj} networks across all layers\cite{dt_main1_definition,akgun2024advancing}, which are expected to be driven by core technologies such as \ac{ai}, \ac{isac}, and \ac{mmimo} systems operating at high frequencies\cite{6g_surv_saad, isac}. Since these concepts demand accurate radio propagation modeling \cite{nokia2025dt, alkh_dt_mag}, stochastic channel models, which rely on simplified geometries and statistical fading distributions, cannot fully reproduce the site-specific propagation against which these systems must be evaluated \cite{stoch_worse}. As a remedy, deterministic wave-propagation modeling, particularly \ac{rt}, has emerged as the cornerstone of site-specific wireless \ac{dt} \cite{sionna}. By simulating multipath channel components on virtual 3D models, \ac{rt} provides \ac{csi}, narrowing the gap between simulated and real-world deployments \cite{open_wireless,sionna}. For mobile users, the \ac{dt} must also capture the time variation of the channel~\cite{karim2026dt}. This is particularly important in vehicular communications, where high user mobility causes rapid channel variation and requires frequent beam tracking and realignment \cite{giordani2017mmwave}.

Any framework that simulates site-specific propagation needs an accurate model of the operating environment \cite{zhou2026fidelity, delmoro2025site}, and the fidelity of a \ac{dt} is bounded by the quality of this representation \cite{nokia2025dt,yinghorama}. However, constructing and maintaining a \ac{hf} \ac{dt} of a large urban environment is costly in terms of 3D sensing, reconstruction, storage, and \ac{rt} simulation \cite{zhou2026fidelity}, and while scene geometry has become relatively easy to acquire, characterizing radio materials remains challenging and requires calibration through channel measurements \cite{ref_cazzella}. The design of a \ac{dt} must therefore balance the level of detail against these costs \cite{nokia2025dt,carla_bldg_conc_toward_rt_dt}. Building footprints are readily available from platforms such as OpenStreetMap (OSM) \cite{OpenStreetMap}, but they lack 3D geometry for street-level objects and foliage. Furthermore, material assignment typically requires manual labeling of each object \cite{yinghorama}, so many \acp{dt} assign a single generic material to all surfaces. Such simplifications are particularly relevant in vehicular scenarios at \ac{mmwave} frequencies, where increased reflectivity and scattering from common objects make realistic channels difficult to simulate \cite{giordani2017mmwave}. They create a sim-to-real gap, and algorithms optimized on the resulting channel statistics suffer performance degradation when deployed under real-world conditions \cite{alk_jiang_dt_realw,alk_dt_aided_csi_fb, ai_based_csi_fb}.

To design scalable and efficient \acp{dt}, it is essential to understand how sensitive the delay and angular spreads, the dominant-path phase, the channel capacity, and the Doppler spread are to geometric and material simplifications both separately and jointly. This necessitates a systematic investigation of whether the inclusion of specific 3D meshes such as foliage and street-level objects or the accurate assignment of radio materials is the primary driver of propagation fidelity. Quantifying these effects indicates whether the effort required to model and calibrate every scene object in detail is justified in practice. To this end, this paper evaluates six \ac{dt} scenarios that progressively add street-level objects, foliage, and \ac{hf} radio materials to a suburban scene and compares their channels across four frequency bands from \sub{} to \ac{mmwave}.

\subsection{Related Work} \label{sec:related_work}

Prior studies have investigated isolated dimensions of \ac{dt} fidelity, which can be categorized by the specific fidelity aspect they address. The first group of fidelity studies covers mesh-level and sampling-level geometric fidelity. The effect of 3D mesh decimation on \ac{dt} execution performance and received-power accuracy was investigated in an indoor setting \cite{karthik2025experiments}. Sampling-level geometric fidelity was addressed by a method that selectively refines the buildings that most influence signal propagation, evaluated in terms of radio map and \ac{mmimo} beamforming accuracy \cite{zhou2026fidelity}. Moreover, in indoor environments, manual modeling is being bypassed by automated frameworks that segment individual objects from LiDAR scans~\cite{3dwifisignal} or process RGB video to both segment objects and automatically assign radio materials to each~\cite {yinghorama}. In~\cite{karthik2025experiments} and~\cite{zhou2026fidelity}, the resolution of an existing geometry is varied, and in~\cite{3dwifisignal} and~\cite{yinghorama} the scene construction is automated, but these works do not separate the effects of geometric and material fidelity on the channel.

A second group focuses on the fidelity of material parameters and their physical limitations. A fundamental calibration data paradox was identified in \cite{ai2025propagation}. While a \ac{dt} is intended to alleviate real-world data scarcity, its material calibration itself requires extensive measurements. To mitigate this paradox, the spatial distribution of the radio material parameters was modeled as a learnable and continuous \ac{em} property field calibrated to effectively operate under sparse measurements \cite{ai2025propagation}. Furthermore, a multi-stage material calibration algorithm has been developed \cite{Shi_calibration_ecis}. However, material calibration is sensitive to geometric inaccuracies, since discrepancies as small as a fraction of an operating wavelength can significantly affect the predicted path phases and prevent the calibration from converging to meaningful material parameters \cite{ruah2024calibrating}. As a result, calibration schemes can return incorrect material parameters that compensate for the wrongly predicted constructive or destructive superposition of the paths, and schemes that rely on the \ac{rt}-predicted phases may fail to converge to meaningful material parameters \cite{ruah2024calibrating}. This finding is further supported in~\cite{delmoro2025site} by the observation that the downstream channel estimation task is far more vulnerable to small positioning errors than to material mismatches. To cope with these issues, an output-level \ac{csi} calibration was proposed, in which a \ac{dl} model uses user positions and \ac{dft} weights from a low-fidelity \ac{dt} to reduce the gap to real-world channel conditions \cite{alikhani2025wireless}. These methods improve \ac{dt} accuracy, but they assume a complete 3D geometry and do not quantify how missing street-level objects or foliage affect the channel.

Alongside material calibration, a third group evaluates the effect of \ac{dt} fidelity on downstream wireless tasks and on ray-traced paths. The impact of four global fidelity dimensions on \ac{dl}-based \ac{csi} reconstruction was studied in~\cite{alk_dt_aided_csi_fb}, where mesh-level geometric fidelity, \ac{rt} solver configuration, and hardware parameters were found to outweigh \ac{em} material modeling, contrary to the emphasis on material calibration in the previous group. Similarly, real-time frameworks for edge computing and mobility emulation adapt geometric decimation and solver settings to manage the computational load \cite{multiverse, 2026_adaptwin, open_wireless}. In these works, fidelity combines \ac{rt} solver settings with the environmental representation. At $\unit[60]{GHz}$, adding lamp posts and tree trunks modeled as cylinders to an \ac{rt} scene was shown to create additional strong \acp{mpc}, although the path loss and \ac{rms} delay spread in \ac{los}-dominated conditions remained almost unchanged \cite{goktepe2016influence}. At $\unit[28]{GHz}$, improving object-level geometric fidelity by adding parked vehicles and material assignment fidelity by segmenting facade windows was shown to change the ray-traced paths, as quantified by the Hausdorff and \ac{crt} distances \cite{ref_cazzella}. However, both studies evaluate a single band, compare each change separately against a fixed baseline, which hides the interaction between geometry and materials, and do not consider the time variation of the channel for a mobile \ac{rx} \cite{goktepe2016influence,ref_cazzella}.

In vehicular networks, \ac{v2v} measurements at $\unit[60]{GHz}$ showed that overtaking trucks produce an \ac{rms} Doppler spread twice that of cars \cite{zochmann2019position}, indicating that the objects in the environment shape the time variation of the channel. Sionna \ac{rt} was integrated into the loop of a \ac{v2x} network simulator with per-path Doppler shifts, and adding parked vehicles, trees, and street furniture to the scene was suggested to reduce the remaining gap to field measurements \cite{van3twin}. Moreover, the \ac{rms} Doppler spread predicted by \ac{rt} with simplified geometry and materials was found to be smaller than the measured value, which was attributed to missing \acp{mpc} and incorrect path powers \cite{abbas2015simulation}.

As summarized in Table~\ref{tab:related_comparison}, none of these studies varies street-level objects, foliage, and materials within a joint design across multiple frequency bands, or evaluates how these elements affect the Doppler spread of a mobile \ac{rx}. This paper addresses this gap with a progressive fidelity ladder from $3.5$ to $\unit[60]{GHz}$, quantifying which channel metrics are driven by geometric omissions and which by material inaccuracies.

% Table \ref{table:literature_comparison} contrasts representative studies against our work.

\begin{table*}[t]
\centering
\caption{Comparison with related \ac{dt} fidelity studies.}
\label{tab:related_comparison}
\begin{threeparttable}
\footnotesize
\setlength{\tabcolsep}{4pt}
\begin{tabular}{l c cccc c cccccc}
\toprule
 & & \multicolumn{4}{c}{Varied fidelity elements\tnote{a}} & & \multicolumn{6}{c}{Evaluated metrics\tnote{e}} \\
\cmidrule(lr){3-6} \cmidrule(lr){8-13}
Work & Bands (GHz) & Building resolution & Objects\tnote{b} & Foliage & Materials & Joint design & Spreads\tnote{c} & Phase & Capacity & Similarity\tnote{d} & Doppler & Runtime \\
\midrule
\cite{alk_dt_aided_csi_fb} & 3.5 & \cmark & \xmark & \xmark & \cmark & \xmark & \xmark & \xmark & \xmark & \xmark & \xmark & \xmark \\
\cite{Shi_calibration_ecis} & 5.5 & \xmark & \xmark & \xmark & \cmark & \xmark & \cmark & \xmark & \xmark & \xmark & \xmark & \xmark \\
\cite{abbas2015simulation} & 5.6 & \xmark & \xmark & \xmark & \xmark & \xmark & \cmark & \xmark & \xmark & \xmark & \cmark & \xmark \\
\cite{yinghorama} & 6.75, 16.95 & \cmark & \xmark & \xmark & \cmark & \xmark & \xmark & \xmark & \xmark & \xmark & \xmark & \xmark \\
\cite{carla_bldg_conc_toward_rt_dt} & 28 & \cmark & \xmark & \xmark & \xmark & \xmark & \xmark & \xmark & \xmark & \xmark & \xmark & \cmark \\
\cite{ref_cazzella} & 28 & \xmark & \cmark & \xmark & \cmark & \xmark & \xmark & \xmark & \xmark & \cmark & \xmark & \xmark \\
\cite{goktepe2016influence} & 60 & \xmark & \cmark & \xmark & \xmark & \xmark & \cmark & \xmark & \xmark & \xmark & \xmark & \xmark \\
This work & 3.5, 13, 28, 60 & \xmark & \cmark & \cmark & \cmark & \cmark & \cmark & \cmark & \cmark & \cmark & \cmark & \cmark \\
\bottomrule
\end{tabular}
\begin{tablenotes}[flushleft]
\footnotesize
\item($a$) A checkmark indicates that the element is changed between the compared \acp{dt}, not only present in the scene; ($b$) street-level objects; ($c$) delay or angular dispersion; ($d$) multipath similarity distances; ($e$) while works without a checked metric evaluate other quantities, such as received power, radio maps, or task-level accuracy.
\end{tablenotes}
\end{threeparttable}
\end{table*}

\subsection{Contributions and Paper Organization} \label{sec:contributions}

In this work\footnote{A preliminary version of this work, limited to $\unit[13]{GHz}$, has been submitted to~\cite{yildirim2027vtc}. This paper extends it to four frequency bands, adds the delay, angular, and capacity metrics, and details the scene construction and material modeling.}\textsuperscript{,}\footnote{The code to reproduce all results and figures of this work, together with access to the ray-traced path data of all scenarios, is available at \url{https://github.com/yildirimbk/Wireless_Digital_Twin_Fidelity_Effects}.}, we analyze the separate and joint effects of object-level geometric and radio material fidelity on \ac{rt}-based \acp{dt}. We use the CARLA~\cite{carla} Town 1 suburban map in Sionna \ac{rt}~\cite{sionna} and evaluate the channel at $3.5$, $13$, $28$, and $\unit[60]{GHz}$, over map-wide links and three targeted regions, namely open \ac{los}, vegetated, and reflection-dominated \ac{nlos}. The main contributions and findings of this paper are summarized as follows.

\begin{itemize}

    \item We design six \ac{dt} fidelity scenarios ($\mathrm{S_1}$ to $\mathrm{S_6}$) with progressive geometric complexity, spanning baseline buildings, secondary street-level objects, and foliage, with two material levels, namely concrete only and $9$ \ac{hf} frequency-dependent materials, so that the effect of each element and their interaction can be isolated across the FR1, FR3, FR2-1, and FR2-2 bands.

    \item We evaluate the dominant propagation mechanism, the \ac{nop} and \ac{efnop}, the \ac{rmsds}, the azimuth \ac{rmsas}, the dominant-path phase, the wideband capacity, the \ac{rms} Doppler spread of a moving \ac{rx}, and the multipath similarity through the \ac{crt} distance~\cite{ref_cazzella}. We further define the \ac{dpr} and propose the T-\ac{crt}, which restricts the comparison to paths detectable under a per-band threshold, thereby removing the \ac{crt}'s dependence on an arbitrary path budget.

     \item We show that the dominant fidelity element depends on the propagation condition. In the reflection-dominated \ac{nlos} region, material fidelity has the largest effect on the \ac{efnop}, the dominant-path phase, and the capacity. In this region, the T-\ac{crt} approaches zero only with \ac{hf} materials. In the vegetated region, omitting foliage preserves \ac{los} paths that the reference scene blocks, which overestimates the capacity and produces the largest T-\ac{crt}. The effect of the \ac{hf} materials also depends on the geometry. In the open \ac{los} region, the materials change the channel much more once street-level objects are present, whereas in the vegetated region, the foliage masks their effect.

    \item We show that fidelity also governs how fast the channel varies for a moving \ac{rx}. In the open \ac{los} region, where the capacity remains almost unchanged, omitting the street-level objects and \ac{hf} materials underestimates the \ac{rms} Doppler spread by about $45\%$ and changes the effective multipath structure, whereas foliage roughly triples the Doppler spread in the vegetated region.

    \item We show that map-wide averages dilute these regional effects, and that the added geometry increases the solver time per link only from $\unit[95.1]{}$ to $\unit[122.5]{ms}$ while \ac{hf} materials add a negligible cost, so the main cost of a~\ac{hf}-\ac{dt}~lies in scene preparation.

\end{itemize}

The remainder of this paper is organized as follows. Section~\ref{sec:system_model} presents the \ac{rt} scene design, the fidelity scenarios, and the radio materials. Section~\ref{sec:sim_campaigns_main} describes the simulation campaign and the channel metrics. Section~\ref{sec:results} presents the numerical results, and Section~\ref{sec:conclusion} concludes the paper.

\begin{figure}[t]
		\centering		
        \includegraphics[width=0.85\columnwidth]{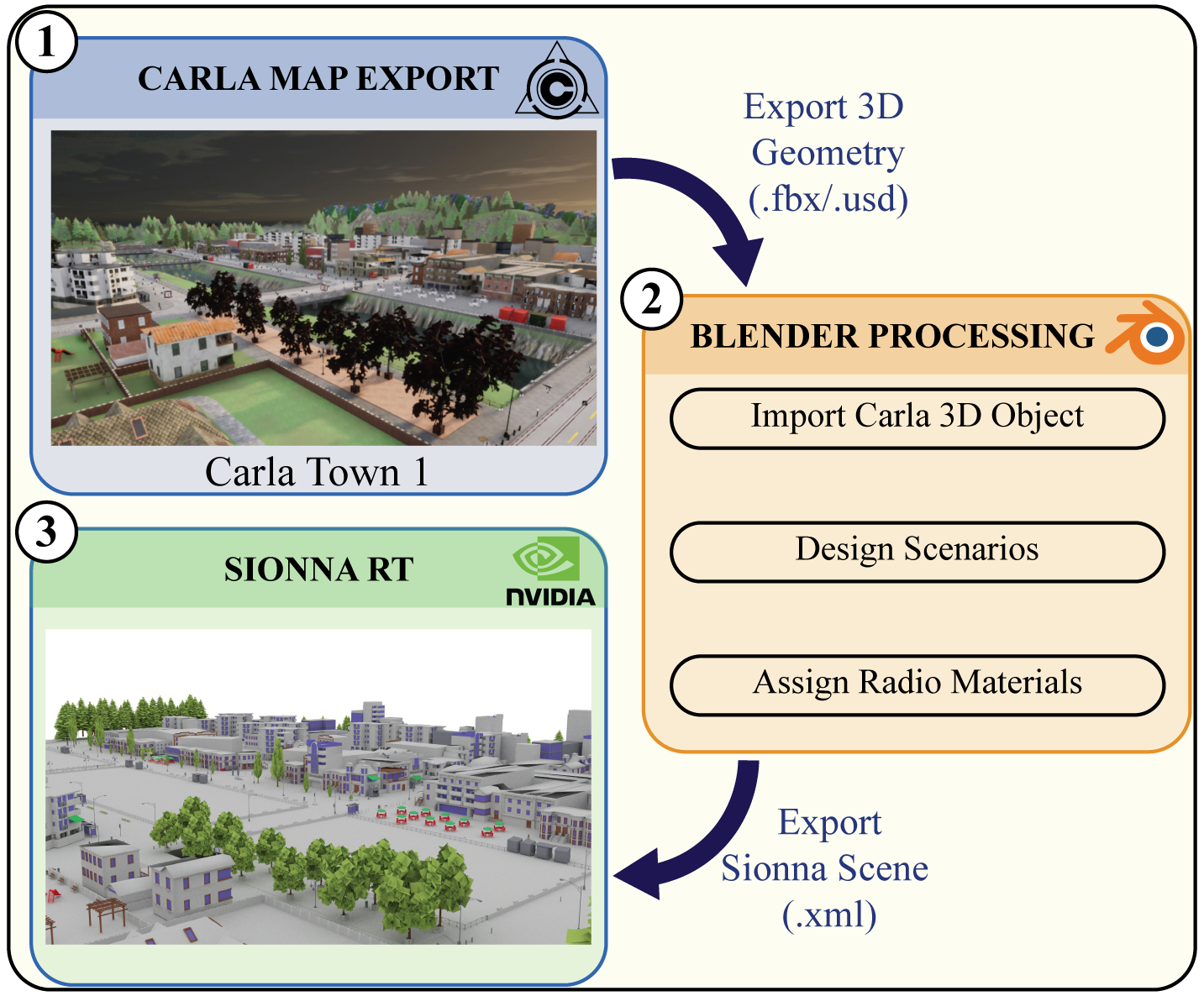}
		\caption{CARLA-to-Sionna RT scene export pipeline.}
        \label{fig:carla_sionna_pipeline}
\end{figure}

\begin{figure*}[t]
		\centering		
        \includegraphics[width=1.0\textwidth]{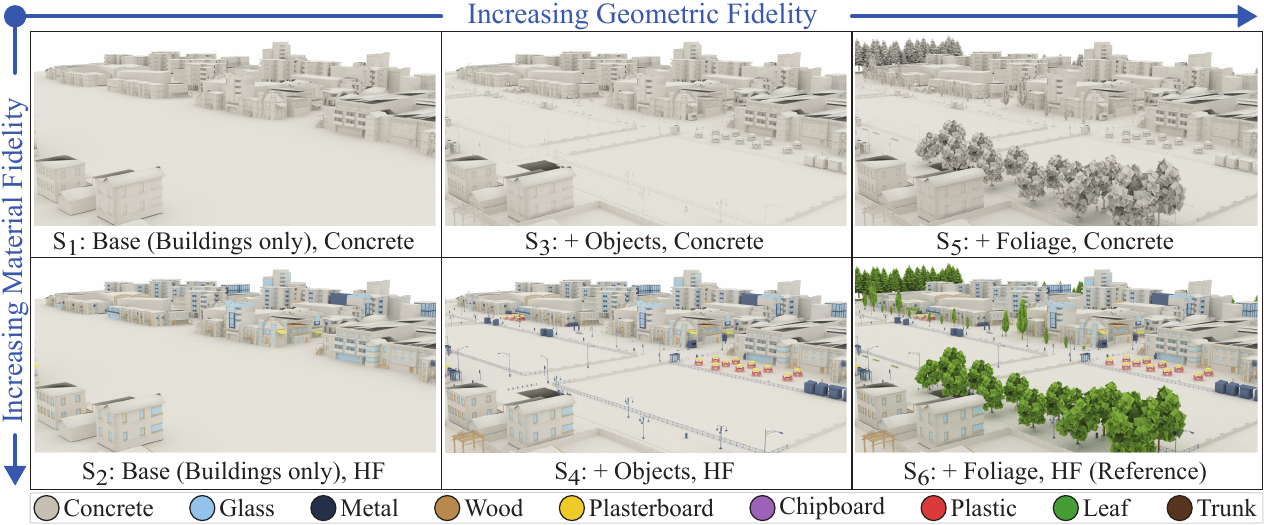}
		\caption{Representative scenes for the six fidelity scenarios ($\mathrm{S_1}$-$\mathrm{S_6}$) rendered in Sionna RT environment. The columns illustrate the progressive addition of geometric complexity, while the rows contrast baseline concrete material assignment ($\mathrm{S_1}$, $\mathrm{S_3}$, and $\mathrm{S_5}$) with accurate, high-fidelity (HF) radio materials ($\mathrm{S_2}$, $\mathrm{S_4}$, and $\mathrm{S_6}$).}
        \label{fig:scenarios}
\end{figure*}

\section{System Model and Simulation Parameters}\label{sec:system_model}

This section describes the \ac{rt} scene generation, the \ac{dt} fidelity scenarios, and the radio material properties.

\subsection{Sionna Ray Tracing Scene Design} \label{sec:dt_scene_town01}

We employ \ac{carla}~\cite{carla} Town 1, a suburban map with a variety of buildings, street furniture, traffic signs, parked vehicles, and vegetation, as our wireless propagation environment. Fig.~\ref{fig:carla_sionna_pipeline} illustrates the three-stage framework used to convert the \ac{carla} map into a Sionna \ac{rt} scene. 

\textcircled{\footnotesize \textbf{1}} The Town 1 geometry is first exported from \ac{carla} as 3D mesh assets in the Filmbox (FBX) and Universal Scene Description (USD) formats. 

\textcircled{\footnotesize \textbf{2}} These assets are then imported into Blender~\cite{blender} (version 3.3.1), where the scene is organized into the scenarios of Section~\ref{sec:fid_scenarios} and radio materials are assigned.

\textcircled{\footnotesize \textbf{3}} Finally, the scenes are exported with the Mitsuba Blender add-on~\cite{mitsubablender} (version 0.1) in the Mitsuba eXtensible Markup Language (XML) format and loaded into Sionna \ac{rt}~\cite{sionna} (version 1.2.1). 

All scenarios share a concrete ground plane at $z=0$, and the \ac{carla} map's river geometry is excluded to focus on the primary urban scatterers.

\subsection{Scenario Definitions: $\mathrm{S_1}$ to $\mathrm{S_6}$} 
\label{sec:fid_scenarios}

Fig.~\ref{fig:scenarios} presents the six fidelity scenarios $\mathrm{S_1}$ to $\mathrm{S_6}$. The columns capture progressive object-level geometric fidelity, while the rows distinguish between single concrete properties and accurate material-assignment fidelity. Rather than an arbitrary grid, each scenario is purposefully designed to reflect real-world constraints of \ac{dt} construction pipelines.

\begin{itemize}
    \item \textbf{Buildings-only geometry ($\boldsymbol{\mathrm{S}_1}$, $\boldsymbol{\mathrm{S}_2}$):} $\mathrm{S_1}$ and $\mathrm{S_2}$ represent \acp{dt} built from OpenStreetMap~\cite{OpenStreetMap} or similar cadastral data, which typically provide only building meshes without street furniture, vegetation, or material information. $\mathrm{S_1}$ is the baseline, with all building surfaces assigned concrete, whereas $\mathrm{S_2}$ assigns \ac{hf} materials to the same geometry, with the vertical building surfaces consisting of concrete ($75.0\%$), glass ($13.3\%$), metal ($6.2\%$), and wood ($5.4\%$).

    \item \textbf{Adding street-level objects ($\boldsymbol{\mathrm{S}_3}$, $\boldsymbol{\mathrm{S}_4}$):} $\mathrm{S_3}$ and $\mathrm{S_4}$ add street-level objects, such as street lights, traffic signs, fences, benches, bus stops, kiosks, and parked vehicles, which are typically captured through photogrammetry and LiDAR~\cite{lidar_ai_aug_5g6g, 3dwifisignal}. $\mathrm{S_3}$ assigns concrete to all surfaces, whereas $\mathrm{S_4}$ uses \ac{hf} materials, adding plastic and chipboard to those of $\mathrm{S_2}$. Although photogrammetry and LiDAR also capture vegetation, foliage is omitted in these scenarios to isolate the contribution of the street-level objects.

    \item \textbf{Adding foliage ($\boldsymbol{\mathrm{S}_5}$, $\boldsymbol{\mathrm{S}_6}$):} $\mathrm{S_5}$ and $\mathrm{S_6}$ add trees and bushes to complete the scene. $\mathrm{S_5}$ represents a pipeline in which the foliage geometry is captured but assigned concrete, whereas $\mathrm{S_6}$ assigns dedicated leaf and trunk materials. As the most complete scenario, $\mathrm{S_6}$ serves as the reference against which every other scenario is compared.
\end{itemize}

Although capturing detailed geometry is increasingly automated, accurate material assignment requires extensive manual effort or advanced semantic segmentation~\cite{yinghorama,lidar_ai_aug_5g6g}, so most \ac{dt} datasets rely on simplified, building-only environments. The six scenarios therefore quantify how much each geometric and material refinement changes the simulated channel.

\subsection{Radio Material Properties and RT Solver Configuration} \label{sec:materials_config}

The relative permittivity $\varepsilon_{\mathrm{r}}$ and the conductivity $\sigma$ of concrete, glass, metal, wood, plasterboard, and chipboard follow the frequency-dependent models of ITU-R P.2040-4~\cite{itu_rec_40}. Plasterboard is assigned to fabric-like attachments such as awnings and table umbrellas, which cover $0.04\%$ of the building surfaces. Leaf, plastic, and trunk are not covered by~\cite{itu_rec_40} in the simulated bands, so we derive custom \ac{em} properties for them.

For leaf and plastic, we fix $\varepsilon_{\mathrm{r}}$ and the loss tangent $\tan\delta$ across the band and calculate the frequency-dependent conductivity as~\cite{balanis2012advanced}
\begin{equation}
\label{eq:conduc}
\sigma(f) = 2\pi f \varepsilon_{\mathrm{0}} \varepsilon_{\mathrm{r}} \tan\delta,
\end{equation}
where $\varepsilon_{\mathrm{0}}=8.854\times10^{-12}$ F/m is the vacuum permittivity and $f$ is the frequency in Hz. Since the conductivity of lossy dielectrics grows approximately linearly with frequency, a constant $\sigma$ from $\unit[3.5]{GHz}$ to $\unit[60]{GHz}$ would imply a loss tangent that decreases by more than an order of magnitude over the band, which is inconsistent with the wideband behavior of vegetation~\cite{ulaby_p2} and of the ITU materials~\cite{itu_rec_40}. Following the digital foliage of Lai et al.~\cite{lai2023}, leaves are assigned $\varepsilon_{\mathrm{r}} = 1.5$ and $\tan\delta = 0.33$. For plastic, we apply $\varepsilon_{\mathrm{r}} = 2.71$ and $\tan\delta = 0.0073$ from the cavity perturbation measurements of Riddle et al.~\cite{riddle2003}.

\begin{figure}[t]
    \centering
    \includegraphics[width=\columnwidth]{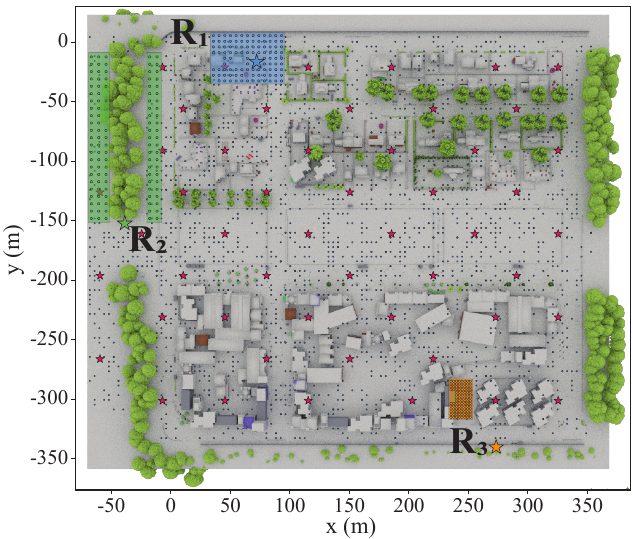}
    \caption{Top-down view of the three targeted regions, where the large blue, green, and orange stars denote \ac{tx} positions, with corresponding dots denoting \ac{rx} positions, and the map-wide sampling links are denoted by small red stars (\acp{tx}) and corresponding black dots (\acp{rx}) across the full map.}
    \label{fig:dataset_vis}
\end{figure}

Trunk and branch geometries follow the dual-dispersion vegetation model of~\cite{ulaby_p2} at a gravimetric moisture content of $0.4$. Due to the dielectric relaxation of the water content, $\varepsilon_{\mathrm{r}}$ decreases from $10.72$ to $4.74$ between $\unit[3.5]{GHz}$ and $\unit[60]{GHz}$, while $\sigma$ increases from $\unit[0.66]{S/m}$ to $\unit[6.29]{S/m}$. Hence, \eqref{eq:conduc} is not applied to trunks. The values at $\unit[3.5]{GHz}$ and $\unit[13]{GHz}$ lie within the range measured for tree trunks~\cite{ulaby_p1}.

Diffuse reflection (scattering) plays a significant role in radio propagation modeling. In urban measurements at $\unit[28]{GHz}$, it accounted on average for $20\%$ of the total received power~\cite{charbonnier2020}. \Ac{rt} limited to specular reflection and diffraction cannot reproduce this contribution, which shapes the delay and angular spreads of the channel~\cite{degliesposti2007}. Since frequency-dependent $S_{\mathrm{sc}}$ values are rarely reported in the literature, we anchor our assignments to measured values. In~\cite{degliesposti2007}, the best-fit scattering coefficients ranged from $0.05$ for a smooth metal wall to $0.4$ for an irregular brick building wall, so we assign $0.05$ to $0.10$ to metal and $0.25$ to $0.35$ to concrete across the frequency range. Vegetation requires larger coefficients, since its interaction with the incident wave is dominated by scattering rather than absorption. ITU-R P.833 reports a single-scattering albedo between $0.90$ and $0.99$ at $\unit[12.5]{GHz}$ for six of its seven in-leaf tree species~\cite{itu_p833}, so we assign $0.50$ to $0.75$ to leaves and $0.50$ to trunks. The remaining materials are ordered by their relative surface roughness and receive frequency-independent values of $0.10$ for glass, $0.15$ for plastic, $0.20$ for plasterboard, $0.25$ for chipboard, and $0.30$ for wood. Coefficients between the anchor frequencies are obtained by log-linear interpolation. Holding $S_{\mathrm{sc}}$ of all materials at its $\unit[3.5]{GHz}$ value at $\unit[28]{GHz}$ and $\unit[60]{GHz}$ reverses none of the $\mathrm{S_1}$ to $\mathrm{S_2}$ and $\mathrm{S_2}$ to $\mathrm{S_6}$ effects reported in Section~\ref{sec:results}. Since $S_{\mathrm{sc}}$ is a material property, the material steps change $\varepsilon_{\mathrm{r}}$, $\sigma$, and $S_{\mathrm{sc}}$ together. Diffuse reflections from concrete, glass, metal, wood, plasterboard, chipboard, and plastic follow a single-lobe directive pattern with $\alpha_{\mathrm{R}} = 4$, consistent with the calibrations for building walls in~\cite{degliesposti2007}, which concentrate diffuse energy around the specular direction. Leaves and trunks do not form a single surface lobe, so we use a Lambertian pattern for them as a simplification.

Propagation paths are computed with Sionna \ac{rt}, which combines ray shooting from a Fibonacci lattice with the image method~\cite{sionna}. In our configuration, the solver launches $10^{6}$ rays per source and traces paths with up to three interactions, including specular reflection, diffuse reflection, and diffraction. Refraction is disabled, so foliage acts as an opaque obstacle, and the power behind a canopy arrives along paths around it. At $\unit[60.5]{GHz}$, this is consistent with the attenuation of about $\unit[24]{dB}$ to $\unit[35]{dB}$ measured through single trees in leaf~\cite{itu_p833}. At lower frequencies, where the specific attenuation of vegetation is lower~\cite{itu_p833}, the foliage effects reported in this work correspond to canopy blockage and are likely overstated. Moreover, the \ac{tx} and \ac{rx} use isotropic, vertically polarized antennas to separate the effect of the propagation environment from that of a specific array design.

Although the \ac{rt} solver removes duplicate paths~\cite{sionna}, identical copies of paths can persist in the raw output, differing only by numerical rounding errors. Paths that share the same interaction sequence and whose delay, angles of arrival, power, and phase differ by less than $\unit[1]{ns}$, $0.01^{\circ}$, $\unit[0.01]{dB}$, and $0.1^{\circ}$, respectively, are therefore treated as duplicates and removed, and only the strongest copy is retained.

\section{Simulation and Evaluation Framework} \label{sec:sim_campaigns_main}

This section introduces the dataset and defines the metrics used to compare the \ac{dt} fidelity scenarios.

\begin{table}[t]
\centering
\caption{Per-frequency simulation parameters.}%: bandwidth, receiver noise figure, derived noise floor, EIRP, and EffNoP relative power threshold.}
\label{tab:freq_params}
\resizebox{\columnwidth}{!}{%
\begin{tabular}{lccccc}
\toprule
Freq. & $B_{f}$ (MHz) & $NF_{f}$ (dB) & $P_{\mathrm{noise}}$ (dBm) & EIRP (dBm) & Thresh. (dB) \\
\midrule
FR1 (3.5 GHz)  & 100 & 7  & $-86.98$ & 30.0 & -117\\
FR3 (13 GHz)   & 200 & 9  & $-81.97$ & 43.9 & -125.9 \\
FR2 (28 GHz)   & 400 & 10 & $-77.96$ & 52.0 & -130 \\
60 GHz   & 400 & 10 & $-77.96$ & 59.0 & -137 \\
\bottomrule
\end{tabular}%
}
\end{table}

\subsection{Dataset Description} \label{sec:dataset_ch_level}

As illustrated in Fig.~\ref{fig:dataset_vis}, the data collection includes two complementary sampling strategies. We define three targeted regions representing distinct environmental conditions, along with comprehensive map-wide sampling that covers the entire map.

Each of the three targeted regions is anchored to a single \ac{tx} at a height of $\unit[10]{m}$, with \acp{rx} at a height of $\unit[1.5]{m}$ placed on a regular grid, from which positions inside or beneath objects are removed. Each region therefore corresponds to one \ac{tx} site and constitutes a site-specific case study, with $102$, $111$, and $104$ \acp{rx} in $\mathrm{R_1}$, $\mathrm{R_2}$, and $\mathrm{R_3}$, respectively. $\mathrm{R_1}$ places the \ac{tx} on an open street with sparse buildings and street-level objects and serves as an \ac{los}-dominant reference. $\mathrm{R_2}$ places the \acp{rx} around dense tree canopies, so that foliage obstructs many of the \ac{tx}-\ac{rx} links. $\mathrm{R_3}$ maximizes the \ac{nlos} fraction by placing the links near a reflective building facade.

Complementing these targeted regions, the map-wide sampling places $31$ \acp{tx} distributed on a regular grid across the map. Each \ac{tx} is associated with $20$ \acp{rx} drawn at random from open-ground positions within an annulus of $\unit[12]{m}$ to $\unit[90]{m}$, yielding $620$ links that provide statistics independent of the targeted regions.

Every link is evaluated across all scenarios and frequencies. To reduce the stochastic variance arising from the ray sampling of the \ac{rt} solver and from scattering, each simulation is repeated with three random seeds. In every region and band, the largest difference between scenarios exceeds the seed-to-seed standard deviation by at least a factor of two. Continuous metrics are averaged over the seeds, phases are averaged as circular means, and categorical features are determined by majority vote.

\subsection{Evaluation Metrics Definitions} \label{sec:camp_1_metrisc_def}

To quantify the impact of \ac{dt} fidelity on channel-level properties, we define the following comparison metrics.

\begin{figure*}[!t]
    \centering
    \includegraphics[width=0.6\textwidth]{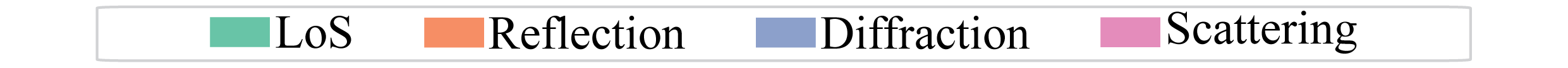}\\[-3mm]
    % --- Row 1: 3.5 GHz ---
    \subfloat[\hspace*{-8mm}]{\label{fig:3p5_r1}%
        \includegraphics[height=4.5cm]{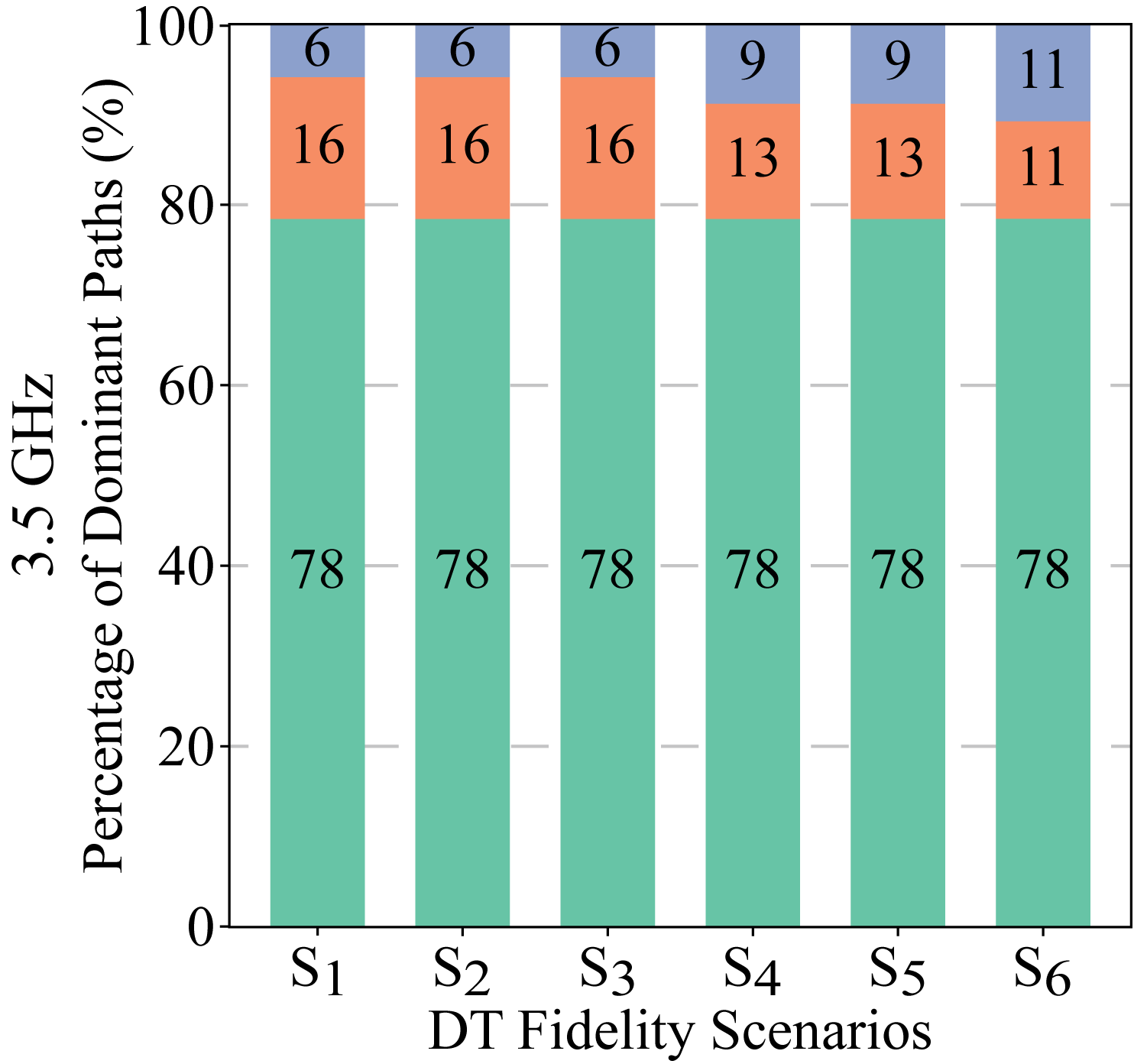}%
    }\hspace{-5mm}%
    \subfloat[\hspace*{-10mm}]{\label{fig:3p5_r2}%
        \includegraphics[height=4.5cm]{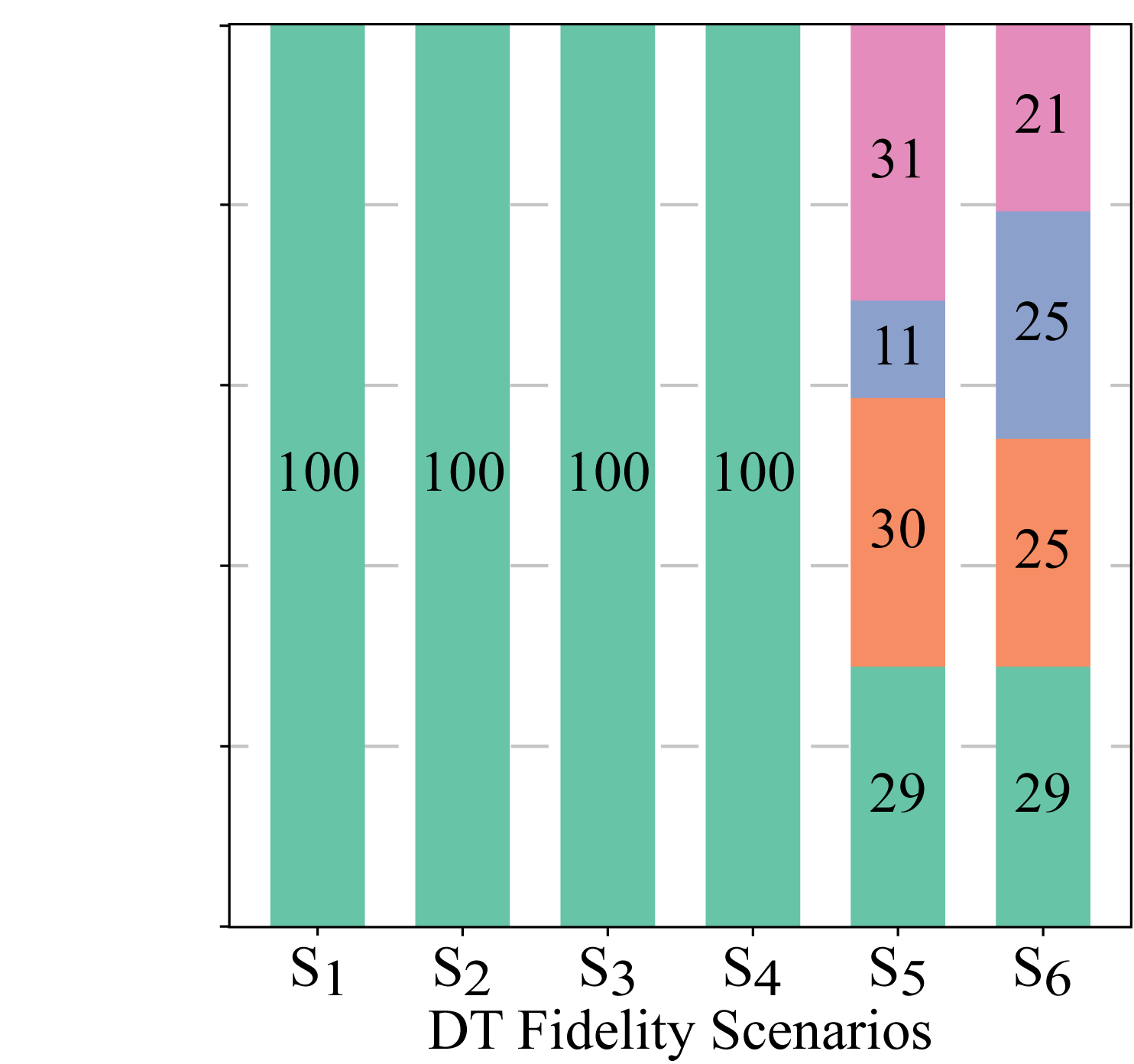}%
    }\hspace{-5mm}%
    \subfloat[\hspace*{-10mm}]{\label{fig:3p5_r3}%
        \includegraphics[height=4.5cm]{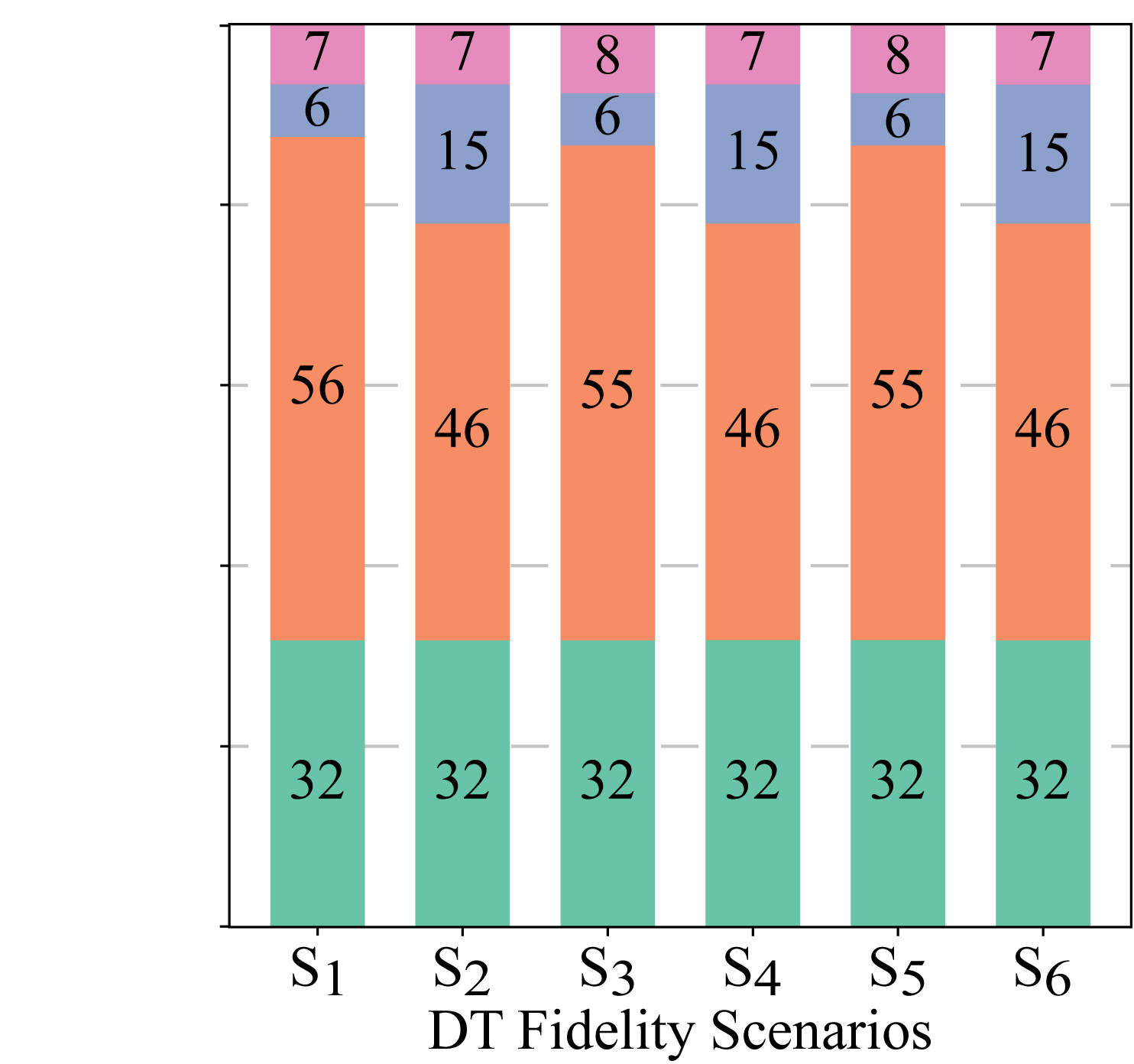}%
    }\hspace{-5mm}%
    \subfloat[\hspace*{-10mm}]{\label{fig:3p5_mapwide}%
        \includegraphics[height=4.5cm]{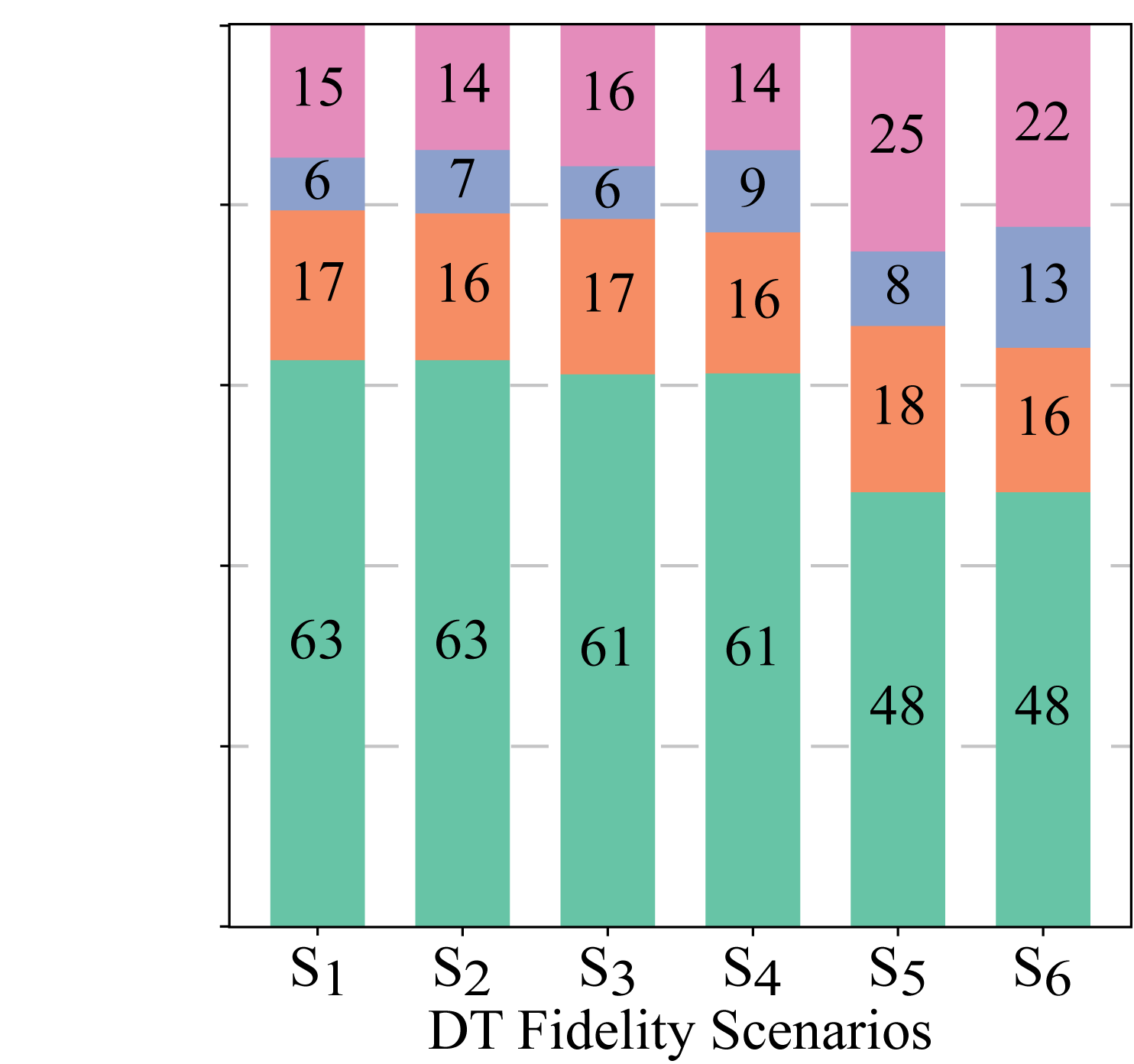}%
    } \\ \vspace{-3.5mm}%
    
    % --- Row 2: 60 GHz ---
    \hspace{0mm}% <--- ADJUST THIS SPACE to align bottom-left with top-left
    \subfloat[\hspace*{-8mm}]{\label{fig:60_r1}%
        \includegraphics[height=4.5cm]{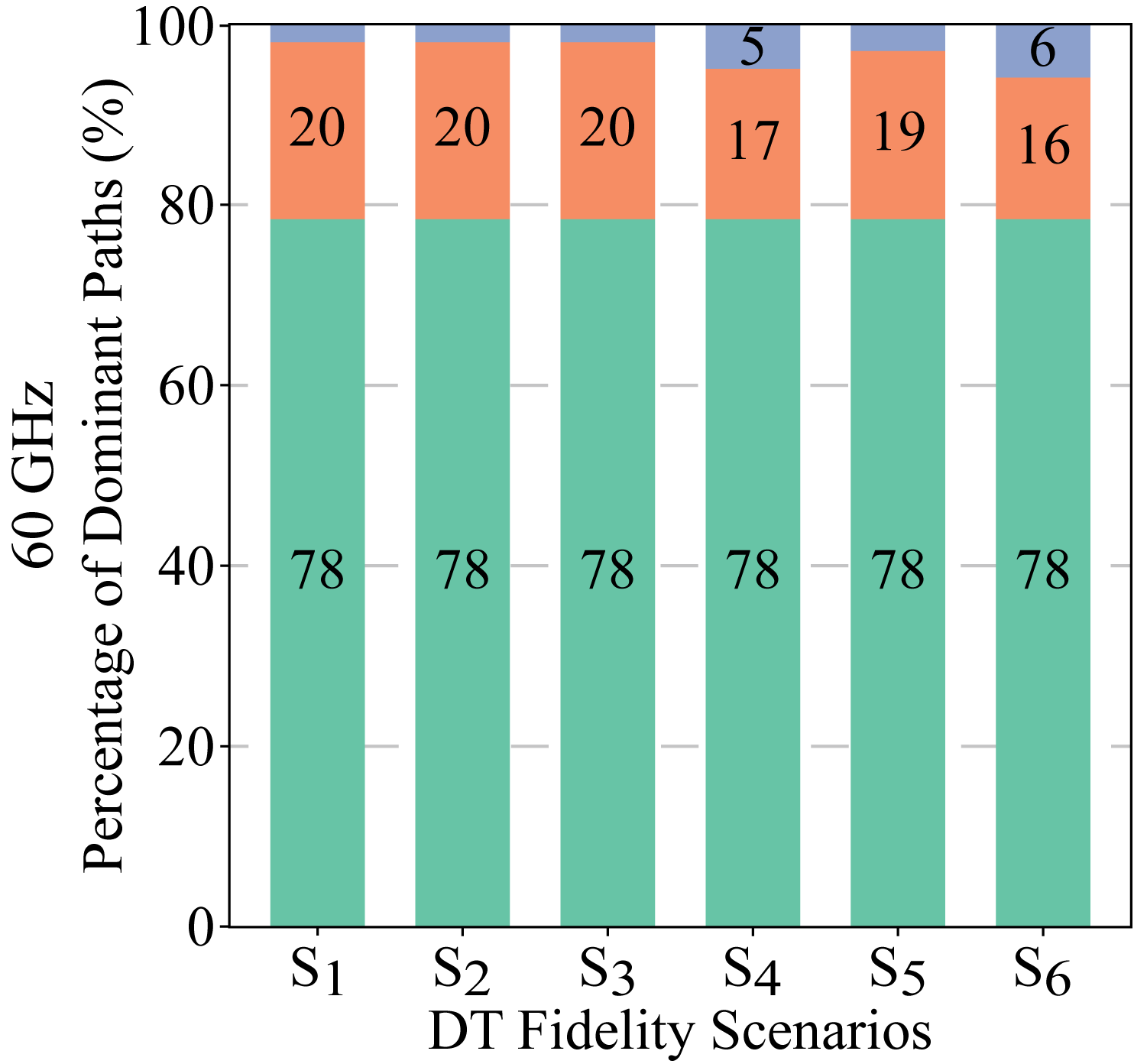}%
    }\hspace{-5mm}%
    \subfloat[\hspace*{-10mm}]{\label{fig:60_r2}%
        \includegraphics[height=4.5cm]{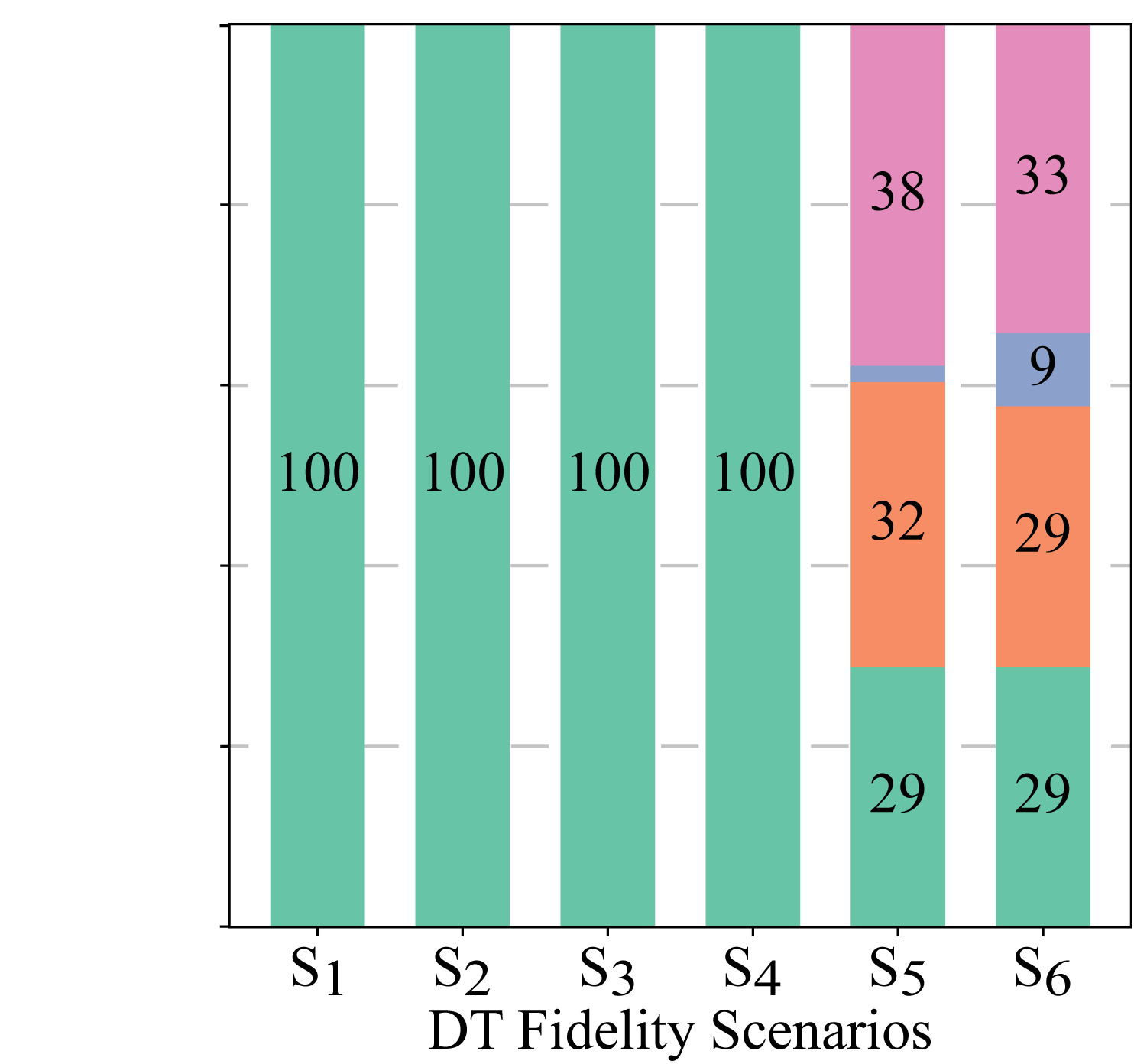}%
    }\hspace{-5mm}%
    \subfloat[\hspace*{-10mm}]{\label{fig:60_r3}%
        \includegraphics[height=4.5cm]{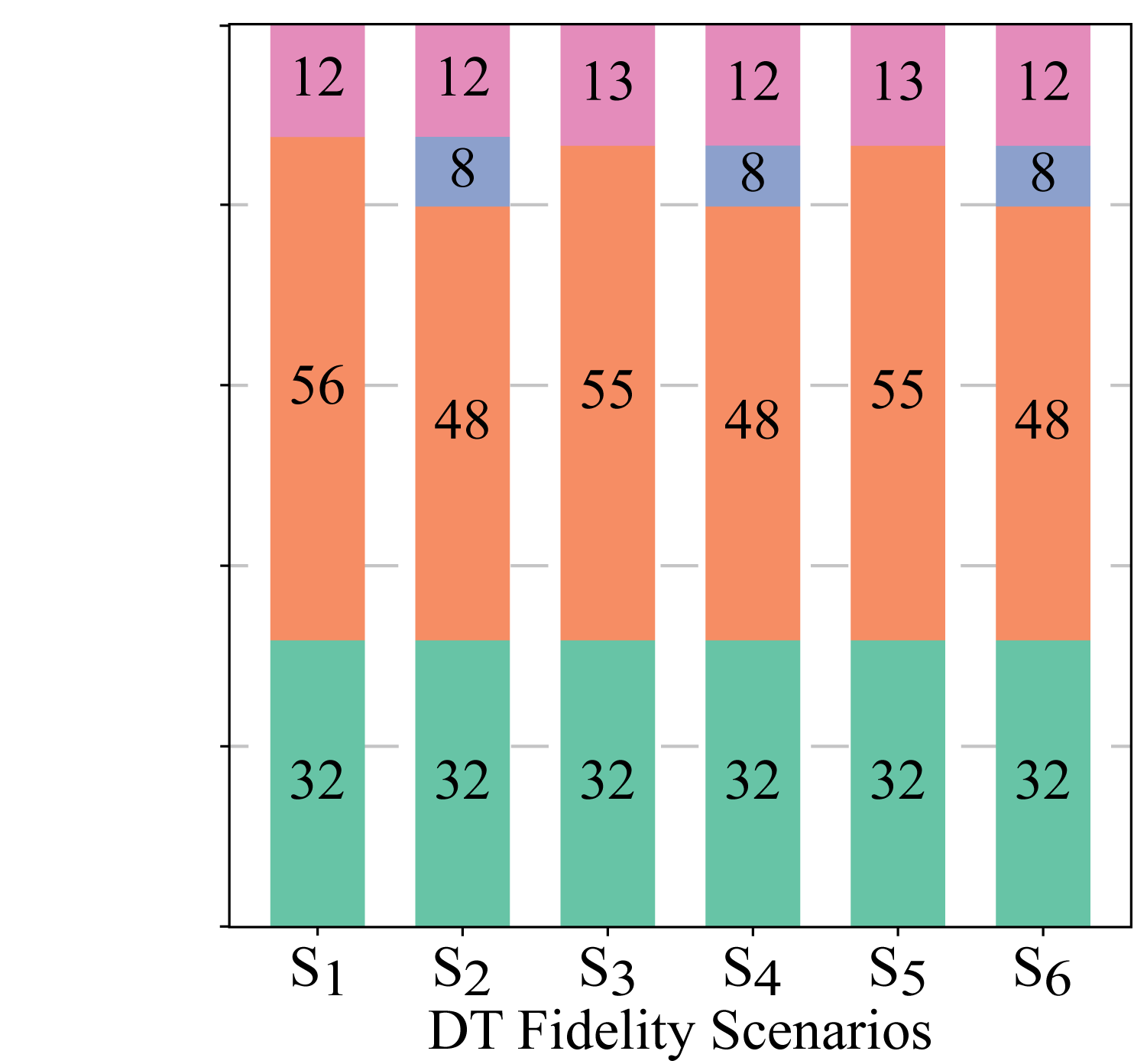}%
    }\hspace{-5mm}%
    \subfloat[\hspace*{-10mm}]{\label{fig:60_mapwide}%
        \includegraphics[height=4.5cm]{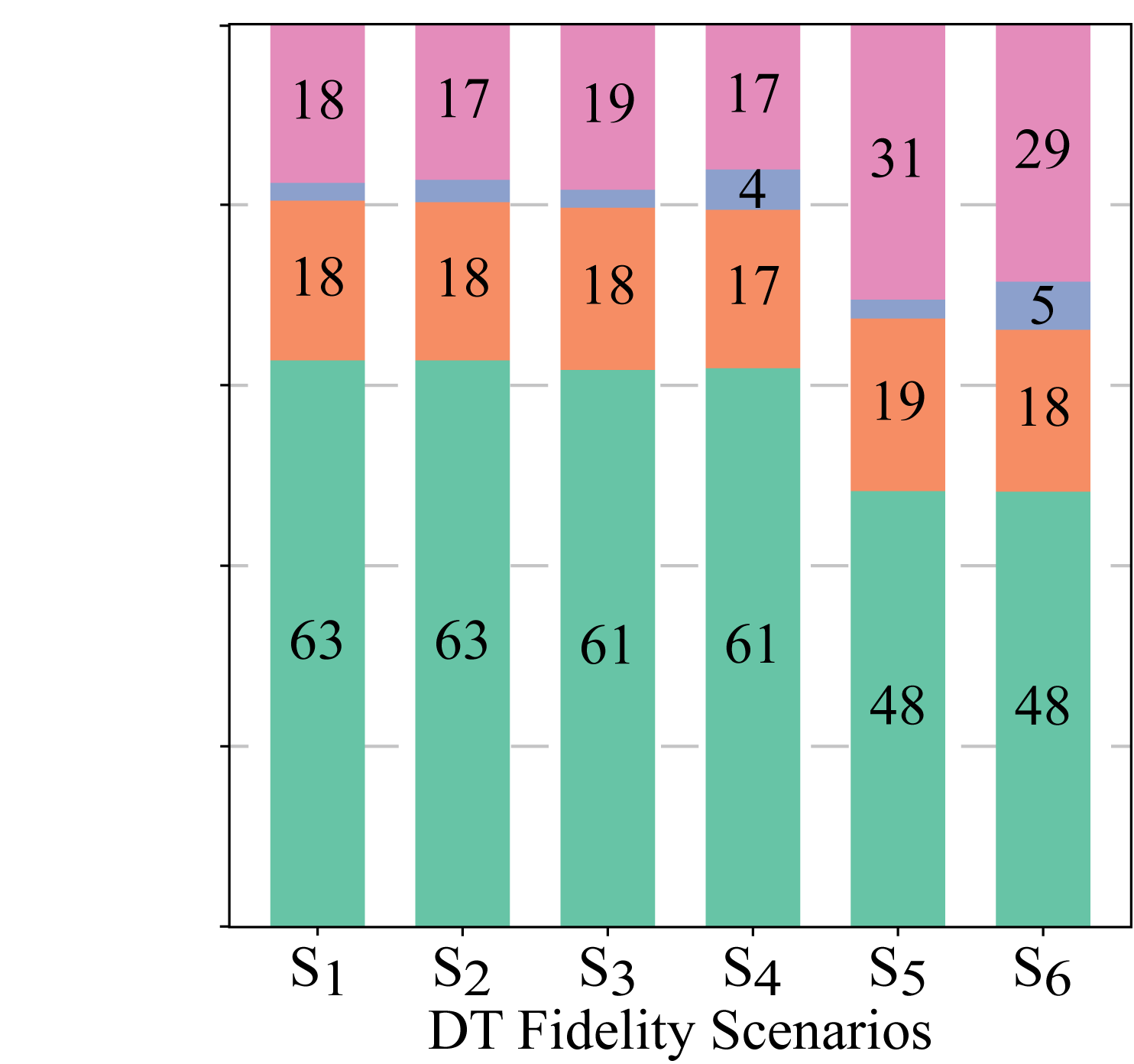}%
    }%
    \caption{Dominant propagation mechanisms at $\unit[3.5]{GHz}$ in (a) $\mathrm{R_1}$, (b) $\mathrm{R_2}$, (c) $\mathrm{R_3}$, and (d) map-wide; and at $\unit[60]{GHz}$ in (e) $\mathrm{R_1}$, (f) $\mathrm{R_2}$, (g) $\mathrm{R_3}$, and (h) map-wide.}
    \label{fig:prop_mech}
\end{figure*}

\paragraph{Number of paths (NoP) and Effective number of paths (EffNoP)}
\label{sec:metrics_path_count}

The \ac{nop} counts all paths generated by the \ac{rt} solver after duplicate removal for a given channel realization. It is dominated by paths far below any \ac{rx} detection capability, so we define the \ac{efnop} against an absolute detection threshold:
\begin{equation}
\mathrm{EffNoP}_{f} = \bigl|\{\, i : 10\log_{10} g_{i} \geq T_{f} \,\}\bigr|,
\label{eq:effnop}
\end{equation}
where $g_{i}$ is the isotropic path gain of path $i \in \{1, \dots, \mathrm{NoP}\}$ and $T_{f} = P_{\mathrm{noise},f} + \mathrm{SNR}_{\mathrm{req}} - \mathrm{EIRP}_{f}$. 
The \ac{rx} noise floor is $P_{\mathrm{noise},f} = N_{0} + 10\log_{10}(B_{f}) + \mathrm{NF}_{f}$ in $\unit{dBm}$, where $N_{0} = 10\log_{10}(k_{\mathrm{B}}T_{0}) \approx \unit[-174]{dBm/Hz}$ is the thermal noise density at $T_{0} = \unit[290]{K}$, $B_{f}$ is the channel bandwidth in $\unit[]{Hz}$, and $\mathrm{NF}_{f}$ is the noise figure. The detection margin $\mathrm{SNR}_{\mathrm{req}}$ is set to $\unit[0]{dB}$. The values used in this work are given in Table~\ref{tab:freq_params}.

The per-band \ac{eirp} accounts for the \ac{tx} power and array gain of a deployed system, which the single-element isotropic simulation excludes. Since the isotropic path gains contain the effective aperture $\lambda^{2}/4\pi$~\cite{balanis_antenna}, every path suffers an additional attenuation of $20\log_{10}(f/f_{0})$ relative to a reference frequency $f_{0}$, which deployed systems recover with arrays of fixed physical size~\cite{balanis_antenna, goldsmith_wireless}. We therefore scale the \ac{eirp} with frequency. The $\unit[30]{dBm}$ budget at $\unit[3.5]{GHz}$ is consistent with the 3GPP FR1 \ac{bs} power classes~\cite{3gpp_ts38_104}, and the $\unit[52]{dBm}$ budget at $\unit[28]{GHz}$ matches the saturated \ac{eirp} of 64-element 5G phased-array hardware~\cite{kibaroglu2018}. This $\unit[22]{dB}$ increase is comparable to the $\unit[18]{dB}$ aperture loss between the two bands. The $\unit[13]{GHz}$ budget is obtained by log-frequency interpolation between these anchors, and the $\unit[60]{GHz}$ budget by applying the same aperture scaling to the $\unit[28]{GHz}$ budget. Since the \ac{eirp} is applied to all departure directions, \ac{efnop} counts the paths that are detectable when each path is served with the full array gain. Reducing the \ac{eirp} at $\unit[60]{GHz}$ to $\unit[40]{dBm}$ lowers \ac{efnop} but preserves its ordering across the scenarios.

Since $T_{f}$ varies with frequency, $\mathrm{EffNoP}_{f}$ is an intra-band metric. A realization in which no path exceeds $T_{f}$ represents a link outage rather than a sparse channel, so such realizations are excluded from the \ac{efnop} statistics. With these budgets, the map-wide coverage of the reference $\mathrm{S_6}$, defined as the share of realizations with at least one path above $T_{f}$, decreases only from $76.2\%$ at $\unit[3.5]{GHz}$ to $68.5\%$ at $\unit[60]{GHz}$, so the bands are compared at similar operating points.

\begin{table*}[t]
\centering
\caption{Average NoP ($\times 10^{3}$) and EffNoP, reported as \ac{nop}~/~$\mathbf{EffNoP}$. Relative changes in the text are computed from the full-precision averages.}
\label{table:mean_nop_effnop_counts}
\small
\setlength{\tabcolsep}{2pt}
\renewcommand{\arraystretch}{1.15}
\resizebox{\linewidth}{!}{%
\begin{tabular}{l c c c c c c c c c c c c}
\toprule
& \multicolumn{6}{c}{$3.5$~GHz} & \multicolumn{6}{c}{$13$~GHz} \\
\cmidrule(lr){2-7} \cmidrule(lr){8-13}
Region & $\mathrm{S_1}$ & $\mathrm{S_2}$ & $\mathrm{S_3}$ & $\mathrm{S_4}$ & $\mathrm{S_5}$ & $\mathrm{S_6}$ & $\mathrm{S_1}$ & $\mathrm{S_2}$ & $\mathrm{S_3}$ & $\mathrm{S_4}$ & $\mathrm{S_5}$ & $\mathrm{S_6}$ \\
\midrule
$\mathrm{R_1}$ (Open LoS) & 30.4 / $\mathbf{38.5}$ & 29.8 / $\mathbf{37.7}$ & 23.1 / $\mathbf{59.8}$ & 19.8 / $\mathbf{52.2}$ & 23.7 / $\mathbf{52.4}$ & 33.1 / $\mathbf{49.4}$ & 25.2 / $\mathbf{19.1}$ & 24.8 / $\mathbf{18.7}$ & 19.2 / $\mathbf{30.5}$ & 16.5 / $\mathbf{28.3}$ & 19.7 / $\mathbf{26.3}$ & 25.9 / $\mathbf{25.5}$ \\
$\mathrm{R_2}$ (Foliage) & 57.4 / $\mathbf{10.7}$ & 56.8 / $\mathbf{11.7}$ & 55.4 / $\mathbf{10.9}$ & 54.4 / $\mathbf{13.4}$ & 54.8 / $\mathbf{9.7}$ & 68.9 / $\mathbf{9.5}$ & 47.6 / $\mathbf{5.8}$ & 47.2 / $\mathbf{6.4}$ & 45.9 / $\mathbf{5.8}$ & 45.2 / $\mathbf{7.2}$ & 45.4 / $\mathbf{5.1}$ & 54.9 / $\mathbf{5.4}$ \\
$\mathrm{R_3}$ (NLoS) & 23.8 / $\mathbf{12.5}$ & 22.5 / $\mathbf{22.8}$ & 6.4 / $\mathbf{12.2}$ & 4.7 / $\mathbf{22.8}$ & 6.8 / $\mathbf{11.9}$ & 6.6 / $\mathbf{22.8}$ & 19.7 / $\mathbf{7.5}$ & 18.6 / $\mathbf{13.0}$ & 5.3 / $\mathbf{7.4}$ & 4.0 / $\mathbf{12.2}$ & 5.6 / $\mathbf{7.3}$ & 5.3 / $\mathbf{12.2}$ \\
\midrule
Map-wide & 34.6 / $\mathbf{13.3}$ & 33.2 / $\mathbf{14.1}$ & 24.9 / $\mathbf{14.2}$ & 23.1 / $\mathbf{16.5}$ & 25.8 / $\mathbf{13.5}$ & 38.9 / $\mathbf{15.3}$ & 28.7 / $\mathbf{7.6}$ & 27.7 / $\mathbf{7.9}$ & 20.7 / $\mathbf{7.8}$ & 19.3 / $\mathbf{9.0}$ & 21.4 / $\mathbf{7.3}$ & 30.4 / $\mathbf{8.4}$ \\
\bottomrule
\end{tabular}
}
\vspace{6pt}
\resizebox{\linewidth}{!}{%
\begin{tabular}{l c c c c c c c c c c c c}
\toprule
& \multicolumn{6}{c}{$28$~GHz} & \multicolumn{6}{c}{$60$~GHz} \\
\cmidrule(lr){2-7} \cmidrule(lr){8-13}
Region & $\mathrm{S_1}$ & $\mathrm{S_2}$ & $\mathrm{S_3}$ & $\mathrm{S_4}$ & $\mathrm{S_5}$ & $\mathrm{S_6}$ & $\mathrm{S_1}$ & $\mathrm{S_2}$ & $\mathrm{S_3}$ & $\mathrm{S_4}$ & $\mathrm{S_5}$ & $\mathrm{S_6}$ \\
\midrule
$\mathrm{R_1}$ (Open LoS) & 22.3 / $\mathbf{8.2}$ & 22.0 / $\mathbf{8.0}$ & 17.0 / $\mathbf{12.7}$ & 14.7 / $\mathbf{13.8}$ & 17.5 / $\mathbf{11.4}$ & 22.1 / $\mathbf{12.9}$ & 15.5 / $\mathbf{7.7}$ & 15.4 / $\mathbf{7.6}$ & 11.9 / $\mathbf{11.4}$ & 10.5 / $\mathbf{13.0}$ & 12.2 / $\mathbf{10.2}$ & 16.4 / $\mathbf{12.2}$ \\
$\mathrm{R_2}$ (Foliage) & 42.2 / $\mathbf{3.5}$ & 41.8 / $\mathbf{3.7}$ & 40.6 / $\mathbf{3.4}$ & 40.0 / $\mathbf{4.1}$ & 40.2 / $\mathbf{2.7}$ & 47.5 / $\mathbf{3.1}$ & 29.3 / $\mathbf{3.5}$ & 29.2 / $\mathbf{3.6}$ & 28.2 / $\mathbf{3.4}$ & 27.9 / $\mathbf{3.9}$ & 27.9 / $\mathbf{2.8}$ & 33.8 / $\mathbf{3.1}$ \\
$\mathrm{R_3}$ (NLoS) & 17.4 / $\mathbf{5.0}$ & 16.5 / $\mathbf{8.1}$ & 4.7 / $\mathbf{4.9}$ & 3.5 / $\mathbf{8.2}$ & 5.0 / $\mathbf{4.9}$ & 4.7 / $\mathbf{8.2}$ & 12.1 / $\mathbf{4.9}$ & 11.5 / $\mathbf{7.5}$ & 3.3 / $\mathbf{4.8}$ & 2.5 / $\mathbf{7.5}$ & 3.5 / $\mathbf{4.8}$ & 3.4 / $\mathbf{7.5}$ \\
\midrule
Map-wide & 25.4 / $\mathbf{5.2}$ & 24.6 / $\mathbf{5.4}$ & 18.3 / $\mathbf{5.2}$ & 17.2 / $\mathbf{5.9}$ & 19.0 / $\mathbf{4.9}$ & 25.9 / $\mathbf{5.5}$ & 17.7 / $\mathbf{5.0}$ & 17.3 / $\mathbf{5.1}$ & 12.8 / $\mathbf{4.9}$ & 12.1 / $\mathbf{5.4}$ & 13.2 / $\mathbf{4.6}$ & 19.1 / $\mathbf{5.0}$ \\
\bottomrule
\end{tabular}
}
\end{table*}

\paragraph{Root mean square delay spread (RMS-DS) and Dominant-path power ratio (DPR)} \label{sec:metrics_delay_dom}

Given the path delays $\tau_{i}$, the \ac{rmsds} is the power-weighted standard deviation $\sigma_\tau = \sqrt{\sum_{i} w_{i}(\tau_{i}-\bar\tau)^2}$, where $w_{i} = P_{i} / \sum_{j} P_{j}$ is the normalized power of path $i$ and $\bar\tau = \sum_{i} w_{i}\tau_{i}$ is the power-weighted mean delay.

To characterize multipath sparsity, we define the \ac{dpr}
\begin{equation}
    \rho_{\mathrm{dom}} = 10\log_{10}\left( \frac{P_{\mathrm{max}}}{\sum_{i \neq \mathrm{max}} P_{i}} \right),
\end{equation}
which compares the power of the strongest path with the aggregate power of all remaining paths. Unlike the Rician $K$-factor, which assumes a deterministic \ac{los} component, $\rho_{\mathrm{dom}}$ takes the strongest path regardless of its propagation mechanism and therefore measures how strongly a single path dominates the received power. Both metrics are computed over all paths and are undefined for links with fewer than two paths.

\paragraph{Angular Spread and Dominant-Path Phase Deviation} \label{sec:metrics_angular_dom}

We evaluate the \ac{rmsas} of the azimuth \acp{aod} $\phi^{\mathrm{D}}_{i}$ over all paths via directional statistics as $\sigma_{\phi^{\mathrm{D}}} = \sqrt{\sum_{i} w_{i} (\Delta\phi^{\mathrm{D}}_{i})^2}$, where $w_{i}$ is the normalized linear power weight of path $i$ and $\Delta\phi^{\mathrm{D}}_{i} \in (-\pi,\pi]$ is the wrapped deviation from the power-weighted circular mean $\bar\phi^{\mathrm{D}}$. The spread is undefined for links with fewer than two paths.

We also evaluate the phase deviation of the dominant path, $|\Delta\vartheta_{\mathrm{dom}}|$, defined as the absolute phase difference, wrapped to $[0, \pi]$, between the strongest path of a test scenario and that of $\mathrm{S_6}$ for the same link. The phase excludes the propagation term $2\pi f\tau$, so it captures the phase added by the interactions along the path. Since phase is circular, it is averaged across seeds via the angle of the mean resultant vector. We compare $\mathrm{S_1}$, $\mathrm{S_4}$, and $\mathrm{S_5}$ with $\mathrm{S_6}$, which separates the full fidelity gap ($\mathrm{S_1}$) from the contributions of the foliage geometry ($\mathrm{S_4}$) and the \ac{hf} materials ($\mathrm{S_5}$).

\paragraph{Channel Model and Wideband Capacity} \label{sec:metrics_capacity}

To isolate the raw propagation characteristics of the physical environment, the \ac{siso} multipath channel is modeled as a complex scalar at each subcarrier index $k = 0,\dots, K - 1$:
\begin{equation}
    \label{eq:channel_model}
    h[k] = \sum_{\ell=1}^{L} \alpha_{\ell} e^{-j 2\pi f_k \tau_{\ell}},
\end{equation}
where $L = \mathrm{NoP}$, $\alpha_{\ell}$ is the complex amplitude of the path $\ell$ with isotropic path gain $g_{\ell} = |\alpha_{\ell}|^{2}$, $\tau_{\ell}$ is its delay. The absolute subcarrier frequency is calculated as $f_k = f_c + \left(k - K/2\right)B_f/K$, with $K = 512$ subcarriers spanning the system bandwidth $B_f$.

The wideband channel gain is $G = \frac{1}{K}\sum_{k} |h[k]|^{2}$, and the received power is $P_{\mathrm{RX}} = \mathrm{EIRP}\cdot G$. Assuming that the \ac{tx} power and the noise power are divided equally among the subcarriers, the wideband capacity in $\unit[]{bit/s/Hz}$ is
\begin{equation}
    \label{eq:capacity}
    C = \frac{1}{K}\sum_{k=0}^{K-1}
        \log_2\!\left(1 + \frac{\mathrm{EIRP}}{P_{\mathrm{noise}}}\left|h[k]\right|^2\right),
\end{equation}
where $\mathrm{EIRP}$ and $P_{\mathrm{noise}}$ are in linear scale.

\paragraph{RMS Doppler Spread} \label{sec:metrics_doppler}

To capture how \ac{rx} mobility broadens the channel spectrum, we compute the \ac{rmsdos} assuming a static \ac{tx} and static scatterers. For an \ac{rx} moving with speed $v$ in the horizontal plane along the unit vector $\hat{\mathbf{v}}$, path $\ell$ undergoes the Doppler shift $f_{\ell} = (v/\lambda)\, \hat{\mathbf{r}}_{\ell}^{\mathsf{T}} \hat{\mathbf{v}}$, where $\hat{\mathbf{r}}_{\ell}$ is the unit vector from the \ac{rx} toward the arrival direction of the path, given by its azimuth and zenith \acp{aoa}. The \ac{rmsdos} is the power-weighted standard deviation of these shifts over all paths, $\sigma_D = \sqrt{\sum_{\ell} w_{\ell} (f_{\ell} - \bar{f})^2}$, where $w_{\ell} = P_{\ell}/\sum_k P_k$ and $\bar{f} = \sum_{\ell} w_{\ell} f_{\ell}$, and is undefined for links with fewer than two paths. Since $\sigma_D$ depends on the direction of motion, we average it over four directions ($0^{\circ}$, $45^{\circ}$, $90^{\circ}$, and $135^{\circ}$). Reversing the motion only flips the sign of every shift and leaves $\sigma_D$ unchanged, so these directions sample the horizontal plane in $45^{\circ}$ steps.

\begin{table*}[t]
\centering
\caption{Average dominant-path power ratio ($\rho_{\mathrm{dom}}$, in dB) across all fidelity scenarios, frequency bands, and regions.}
\label{table:kg_values}
\footnotesize
\resizebox{0.85\linewidth}{!}{%
\begin{tabular}{l c c c c c c c c c c c c}
\toprule
& \multicolumn{6}{c}{$3.5$~GHz} & \multicolumn{6}{c}{$13$~GHz}  \\
 \cmidrule(lr){2-7} \cmidrule(lr){8-13}
Region & $\mathrm{S_1}$ & $\mathrm{S_2}$ & $\mathrm{S_3}$ & $\mathrm{S_4}$ & $\mathrm{S_5}$ & $\mathrm{S_6}$ & $\mathrm{S_1}$ & $\mathrm{S_2}$ & $\mathrm{S_3}$ & $\mathrm{S_4}$ & $\mathrm{S_5}$ & $\mathrm{S_6}$  \\
\midrule
$\mathrm{R_1}$ (Open LoS) & 11.8 & 11.7 & 10.4 & 7.9 & 10.3 & 7.8 & 11.8 & 11.8 & 10.3 & 8.4 & 10.1 & 8.3 \\
$\mathrm{R_2}$ (Foliage) & 9.3 & 9.1 & 9.2 & 8.4 & -3.6 & -0.4 & 8.9 & 8.8 & 8.8 & 8.4 & -3.0 & -1.2 \\
$\mathrm{R_3}$ (NLoS) & 1.7 & 1.1 & 1.8 & 1.3 & 1.9 & 1.2 & 2.0 & 1.6 & 2.1 & 1.9 & 2.3 & 1.9 \\
\midrule
Map-wide & 4.9 & 5.0 & 5.5 & 5.1 & 2.5 & 2.1 & 4.7 & 4.9 & 5.4 & 5.3 & 2.4 & 2.1 \\
\bottomrule
\end{tabular}
}
\vspace{6pt}
\resizebox{0.85\linewidth}{!}{%
\begin{tabular}{l c c c c c c c c c c c c}
\toprule
& \multicolumn{6}{c}{$28$~GHz} & \multicolumn{6}{c}{$60$~GHz}  \\
 \cmidrule(lr){2-7} \cmidrule(lr){8-13}
Region & $\mathrm{S_1}$ & $\mathrm{S_2}$ & $\mathrm{S_3}$ & $\mathrm{S_4}$ & $\mathrm{S_5}$ & $\mathrm{S_6}$ & $\mathrm{S_1}$ & $\mathrm{S_2}$ & $\mathrm{S_3}$ & $\mathrm{S_4}$ & $\mathrm{S_5}$ & $\mathrm{S_6}$  \\
\midrule
$\mathrm{R_1}$ (Open LoS) & 12.1 & 12.0 & 10.5 & 8.7 & 10.3 & 8.7 & 12.4 & 12.3 & 10.9 & 9.1 & 10.7 & 9.1 \\
$\mathrm{R_2}$ (Foliage) & 8.9 & 8.8 & 8.8 & 8.5 & -3.1 & -1.5 & 8.9 & 8.9 & 8.8 & 8.6 & -2.3 & -0.9 \\
$\mathrm{R_3}$ (NLoS) & 2.1 & 2.0 & 2.4 & 2.4 & 2.5 & 2.3 & 2.7 & 2.5 & 3.0 & 2.8 & 3.0 & 2.8 \\
\midrule
Map-wide & 4.8 & 5.0 & 5.5 & 5.5 & 2.5 & 2.3 & 5.2 & 5.4 & 5.9 & 5.9 & 3.1 & 2.7 \\
\bottomrule
\end{tabular}
}
\end{table*}

\paragraph{Chamfer ray tracing (CRT) distance and truncated CRT (T-CRT) distance} \label{sec:metrics_crt}

We adopt the \ac{crt} distance introduced in~\cite{ref_cazzella} to quantify the similarity between the path sets of a test scenario ($\mathcal{A}$) and the $\mathrm{S_6}$ reference ($\mathcal{B}$). Power, taken as the path gain in \unit[]{dB}, and delay are standardized via z-score normalization as $\hat{P}_a = (P_a - \mu_P) / \sigma_P$ and $\hat{\tau}_a = (\tau_a - \mu_\tau) / \sigma_\tau$. Here, the means $\mu_P$, $\mu_\tau$ and standard deviations $\sigma_P$, $\sigma_\tau$ are pooled over all scenarios, links, and seeds of a region at a given frequency. All scenario comparisons, therefore, share a single scale, and a uniform power shift between scenarios remains visible in the distance. Departure and arrival directions are represented by Cartesian unit vectors $\mathbf{u}^{\mathrm{D}}_{a}$ and $\mathbf{u}^{\mathrm{A}}_{a}$, each built from the azimuth and zenith angles, so that both terms capture the 3D angular separation. The distance between paths $a \in \mathcal{A}$ and $b \in \mathcal{B}$ is
\begin{equation}
\begin{aligned}
    d(a,b) &= |\hat{P}_a - \hat{P}_b| + |\hat{\tau}_a - \hat{\tau}_b| \\
    &\quad + \big(1 - \mathbf{u}^{\mathrm{D}}_{a} \cdot \mathbf{u}^{\mathrm{D}}_{b}\big)
    + \big(1 - \mathbf{u}^{\mathrm{A}}_{a} \cdot \mathbf{u}^{\mathrm{A}}_{b}\big),
\end{aligned}
\end{equation}
with uniform weights as in~\cite{ref_cazzella}. The \ac{crt} is the bidirectional Chamfer distance:
\begin{equation}
\scalebox{0.92}{$\displaystyle
    \mathrm{CRT}(\mathcal{A},\mathcal{B}) = \frac{1}{2|\mathcal{A}|}\sum_{a\in\mathcal{A}}\min_{b\in\mathcal{B}} d(a,b) + \frac{1}{2|\mathcal{B}|}\sum_{b\in\mathcal{B}}\min_{a\in\mathcal{A}} d(a,b).
$}
\end{equation}

Since \ac{rt} simulations generate on the order of $10^4$ paths per link, computing the full pairwise distance matrix for every comparison is computationally expensive. The \ac{crt} is therefore evaluated on the $512$ strongest paths of each set, which retain a median of at least $99.6\%$ of the total received power and include nearly all detectable paths. However, since the \ac{crt} assigns equal weight to every path, its value depends on the number of retained paths and does not converge as more low-power paths are included. To remove this dependence on the path cap, we introduce the truncated \ac{crt} (T-CRT), which applies the same computation to the \ac{efnop} subsets of $\mathcal{A}$ and $\mathcal{B}$, with the standardization statistics pooled over these subsets. T-\ac{crt} thus compares only the paths that an \ac{rx} could detect. If neither subset contains a path, both scenarios predict outage and T-\ac{crt} is zero. If only one subset is empty, T-\ac{crt} is set to the largest value observed in the region and frequency band, which ranges from $5.9$ to $6.2$ in $\mathrm{R_2}$, from $2.9$ to $5.7$ in $\mathrm{R_3}$, and from $6.5$ to $6.8$ map-wide, while no such mismatch occurs in $\mathrm{R_1}$.

\paragraph{Statistical Comparison Tools} \label{sec:metrics_stats}

Beyond the mean and median, we use two complementary tools to evaluate shifts in metric distributions across fidelity scenarios. First, the standardized effect size of a scenario with respect to the reference is quantified by Cohen's $d = (\bar{X}_{b} - \bar{X}_{a}) / s_{\mathrm{pooled}}$, where $\bar{X}_{a}$ and $\bar{X}_{b}$ are the sample means of a metric in the two scenarios, computed over the links at which the metric is defined in both, and $s_{\mathrm{pooled}}$ is their pooled standard deviation. A positive $d$ thus indicates that the metric increases with fidelity, and $\mathrm{S}_b = \mathrm{S_6}$ unless stated otherwise. Following the conventional thresholds of~\cite{cohen1988statistical}, we treat $|d|<0.2$ as negligible, $0.2 \leq |d|< 0.5$ as small, $0.5 \leq |d| < 0.8$ as medium, and $|d| \geq 0.8$ as large. Second, empirical \acp{cdf} are used to compare the full distributions.

\section{Results} \label{sec:results}

\subsection{Propagation Mechanism Distribution} \label{sec:res_prop_mechanism}

Fig.~\ref{fig:prop_mech} visualizes the percentage of links whose strongest (dominant) path is \ac{los}, reflection, diffraction, or scattering at $\unit[3.5]{GHz}$ and $\unit[60]{GHz}$. A path with several interaction types is labeled diffraction if it contains one, and scattering otherwise, if it contains a diffuse reflection, since these interactions typically dominate its loss. For every region, scenario, and mechanism, the shares at $\unit[13]{GHz}$ and $\unit[28]{GHz}$ lie between those at $\unit[3.5]{GHz}$ and $\unit[60]{GHz}$.

In the open \ac{los} region $\mathrm{R_1}$, the \ac{los} path dominates $78.4\%$ of the links in all scenarios and bands, and the fidelity steps only redistribute the remaining links between reflection and diffraction. The building materials ($\mathrm{S_1}\to\mathrm{S_2}$) and the street-level objects ($\mathrm{S_1}\to\mathrm{S_3}$) leave the shares unchanged, whereas the \ac{hf} materials ($\mathrm{S_3}\to\mathrm{S_4}$, $\mathrm{S_5}\to\mathrm{S_6}$) and the foliage ($\mathrm{S_3}\to\mathrm{S_5}$) move links from reflection to diffraction at $\unit[3.5]{GHz}$ and $\unit[60]{GHz}$. At $\unit[3.5]{GHz}$, the reflection and diffraction shares change from $15.7\%$ and $5.9\%$ in $\mathrm{S_1}$ to $10.8\%$ each in $\mathrm{S_6}$.

In $\mathrm{R_2}$, the \ac{los} path dominates all links in the scenarios without foliage ($\mathrm{S_1}$ to $\mathrm{S_4}$). Introducing the foliage ($\mathrm{S_3}\to\mathrm{S_5}$) reduces this share to $28.8\%$ in every band, and the \ac{hf} materials of the full scene ($\mathrm{S_5}\to\mathrm{S_6}$) leave it unchanged but redistribute the \ac{nlos} links. Diffraction rises from $10.8\%$ to $25.2\%$ at $\unit[3.5]{GHz}$, from $3.6\%$ to $17.1\%$ at $\unit[13]{GHz}$, from $3.6\%$ to $13.5\%$ at $\unit[28]{GHz}$, and from $1.8\%$ to $9.0\%$ at $\unit[60]{GHz}$, while scattering falls from $30.6\%$ to $20.7\%$ at $\unit[3.5]{GHz}$ and from $37.8\%$ to $33.3\%$ at $\unit[60]{GHz}$. In $\mathrm{S_6}$, the diffraction share decreases with frequency, from $25.2\%$ at $\unit[3.5]{GHz}$ to $9.0\%$ at $\unit[60]{GHz}$, consistent with the higher diffraction loss at shorter wavelengths, and these links shift mainly to scattering, which rises from $20.7\%$ to $33.3\%$.

\begin{figure*}[!t]
    \centering
    % --- Row 1: 3.5 GHz ---
    \subfloat[\hspace*{-11mm}]{\label{fig:rms_ds_3p5_r1}%
        \includegraphics[height=4.5cm]{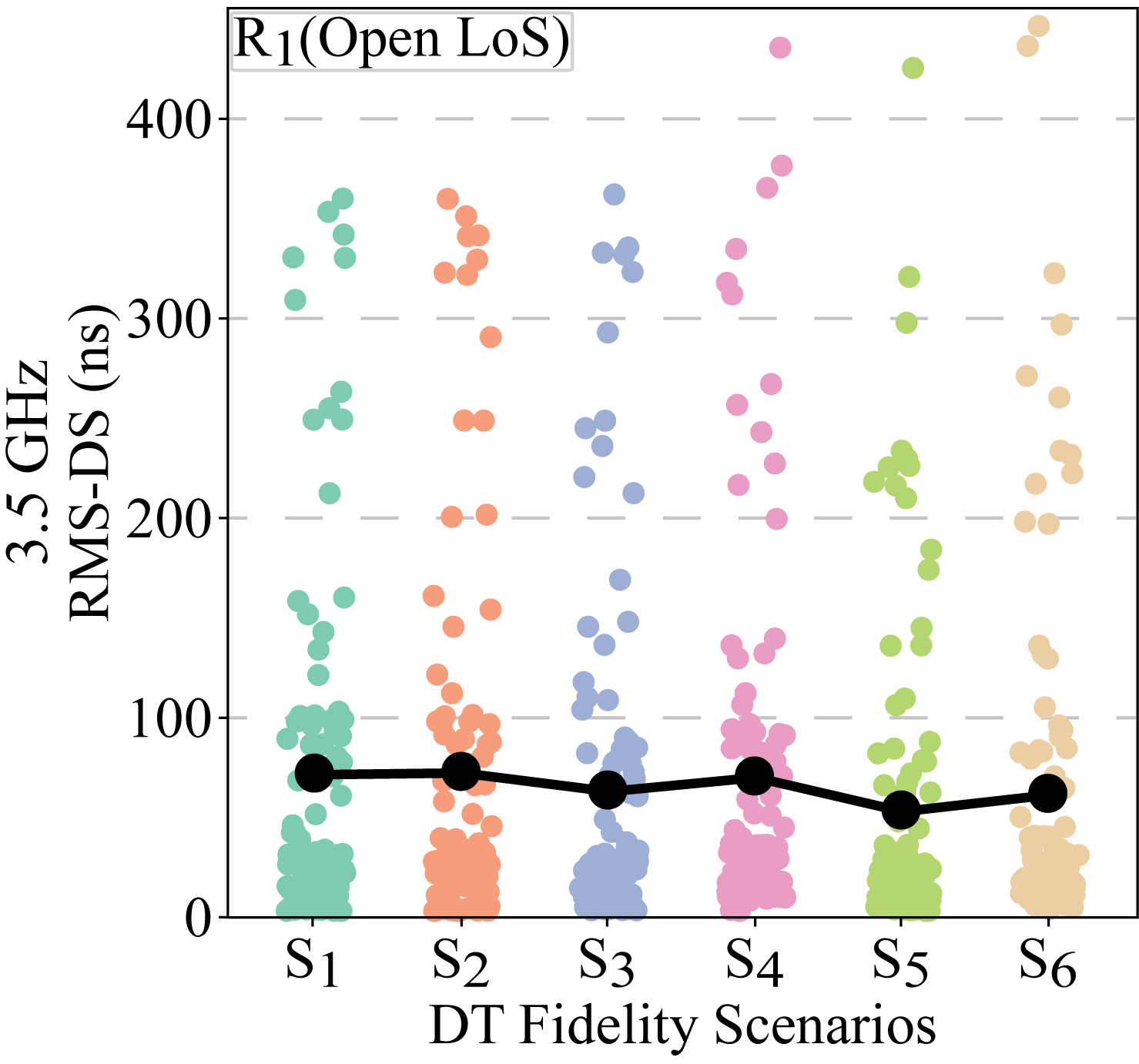}%
    }\hspace{-5mm}%
    \subfloat[\hspace*{-11mm}]{\label{fig:rms_ds_3p5_r2}%
        \includegraphics[height=4.5cm]{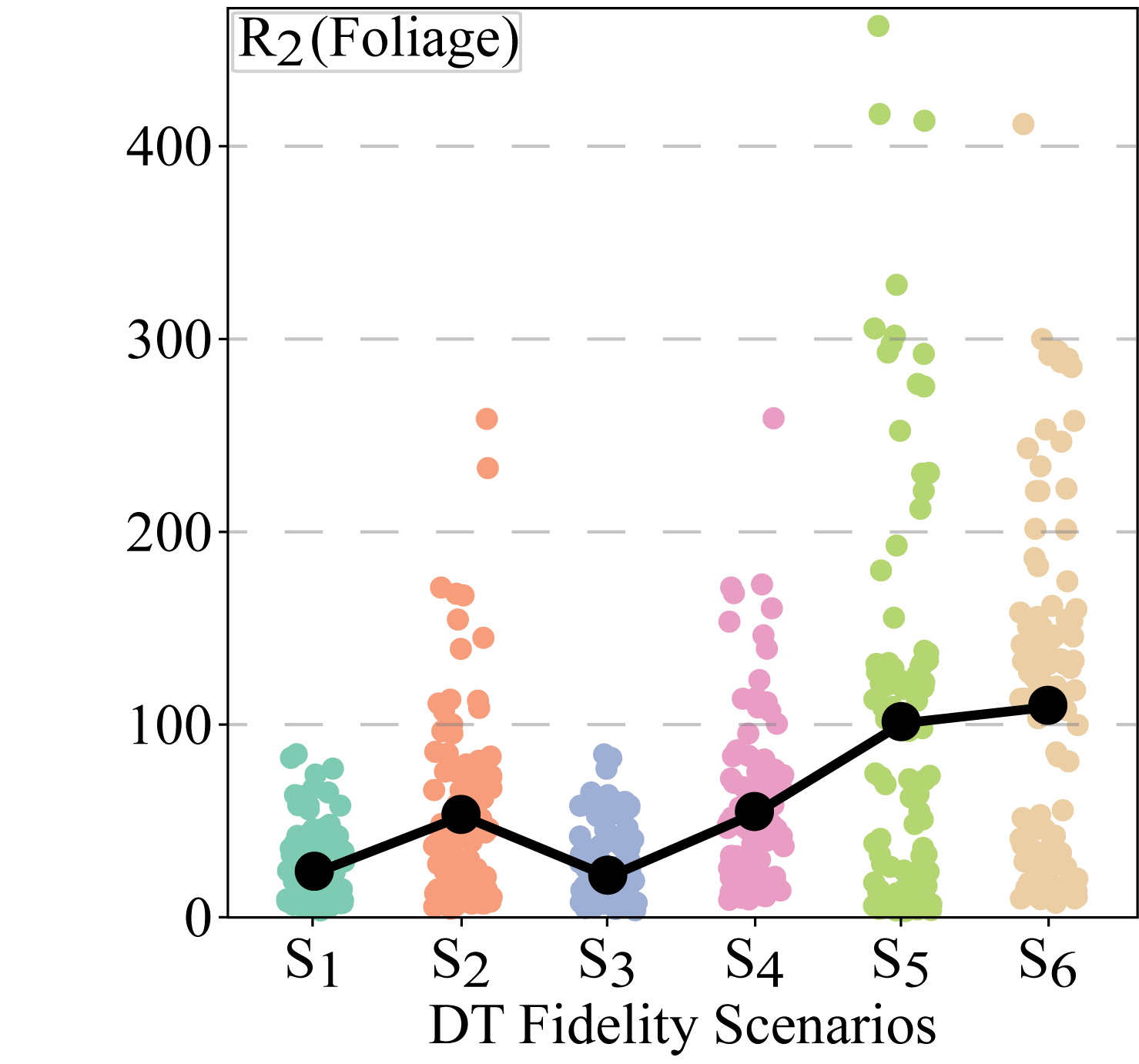}%
    }\hspace{-5mm}%
    \subfloat[\hspace*{-11mm}]{\label{fig:rms_ds_3p5_r3}%
        \includegraphics[height=4.5cm]{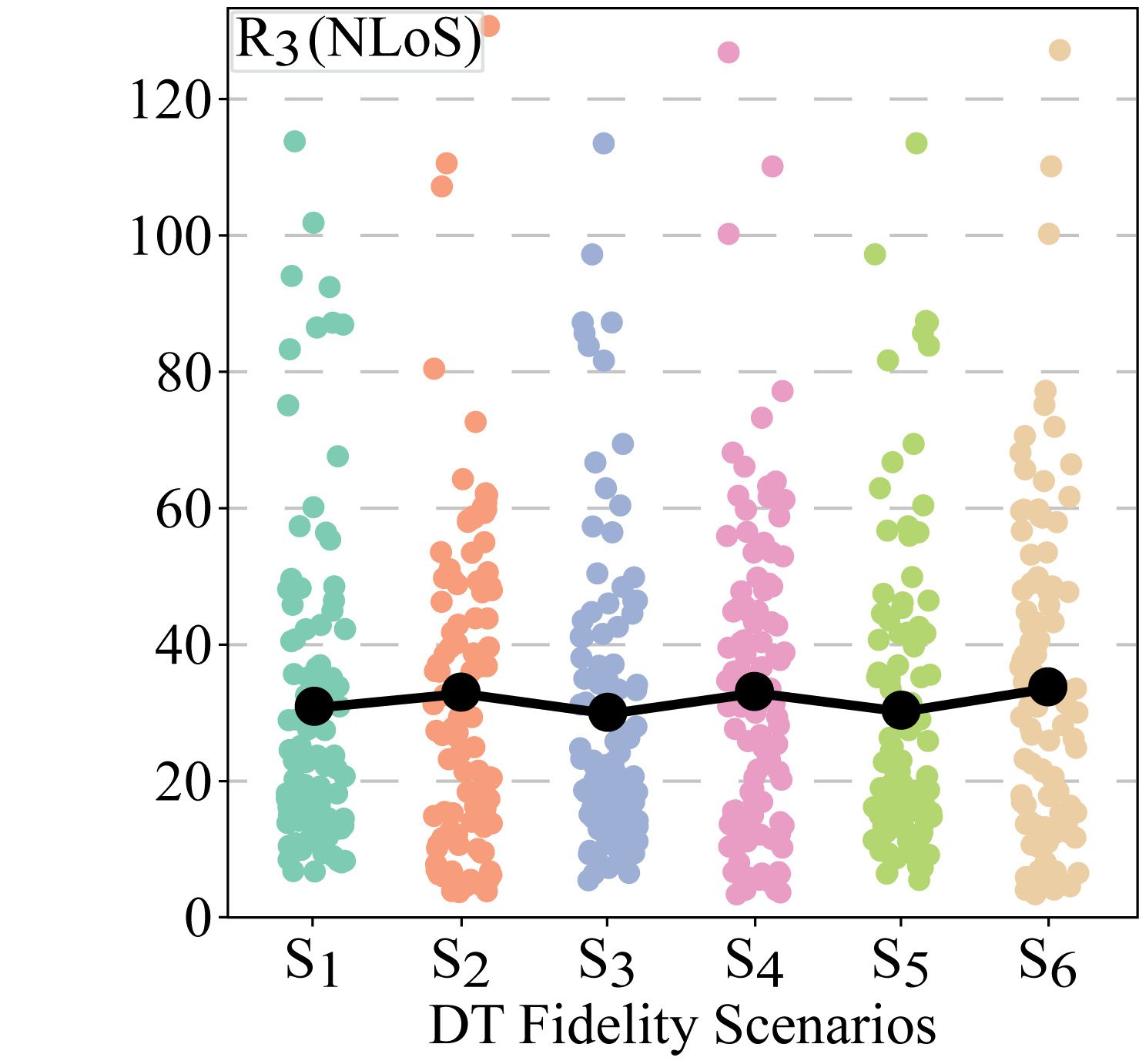}%
    }\hspace{-5mm}%
    \subfloat[\hspace*{-11mm}]{\label{fig:rms_ds_3p5_mapwide}%
        \includegraphics[height=4.5cm]{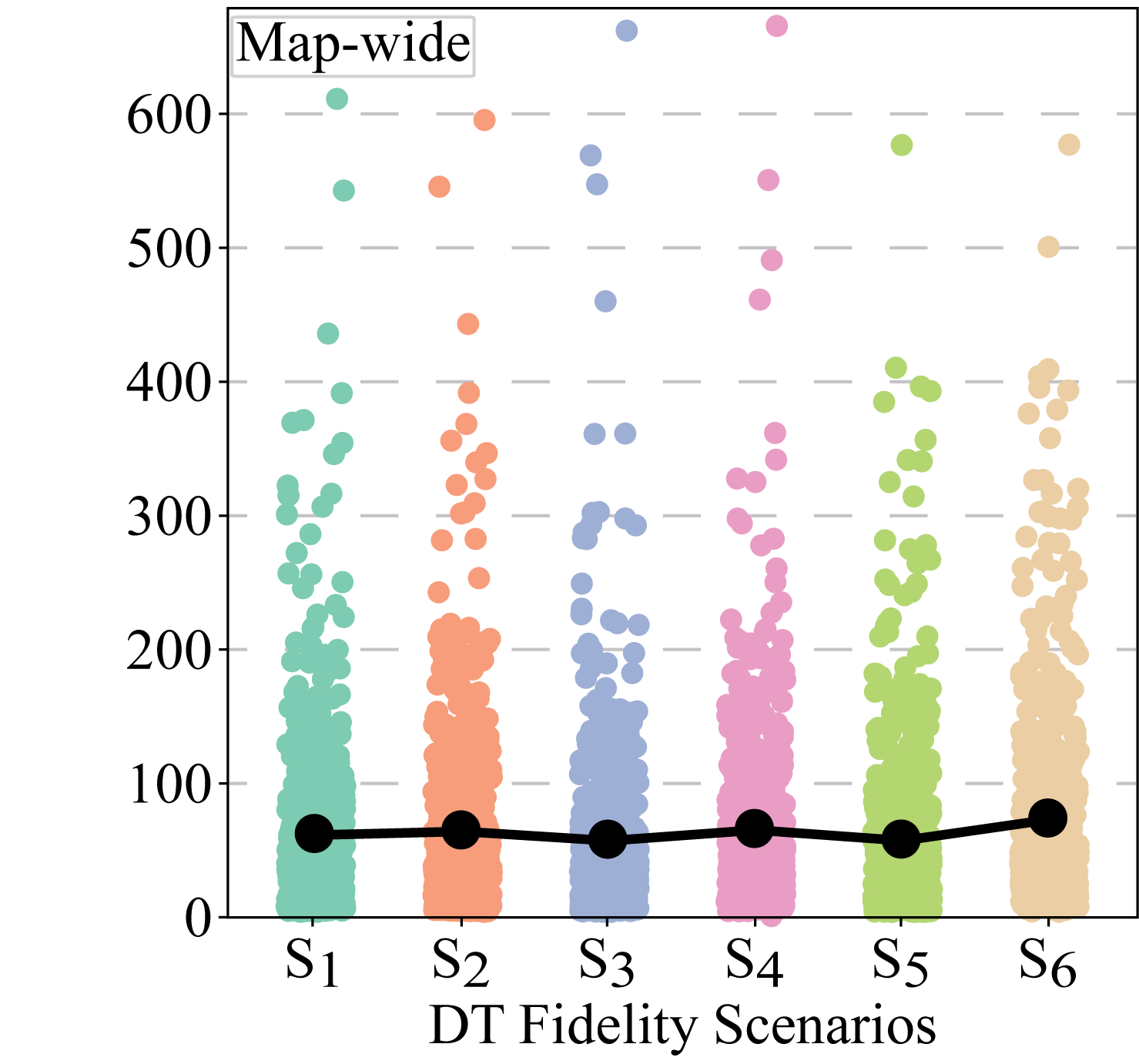}%
    } \\ \vspace{-3.5mm}%
    
    % --- Row 2: 60 GHz ---
    \hspace{0mm}% <--- ADJUST THIS SPACE to align bottom-left with top-left
    \subfloat[\hspace*{-11mm}]{\label{fig:rms_ds_60_r1}%
        \includegraphics[height=4.5cm]{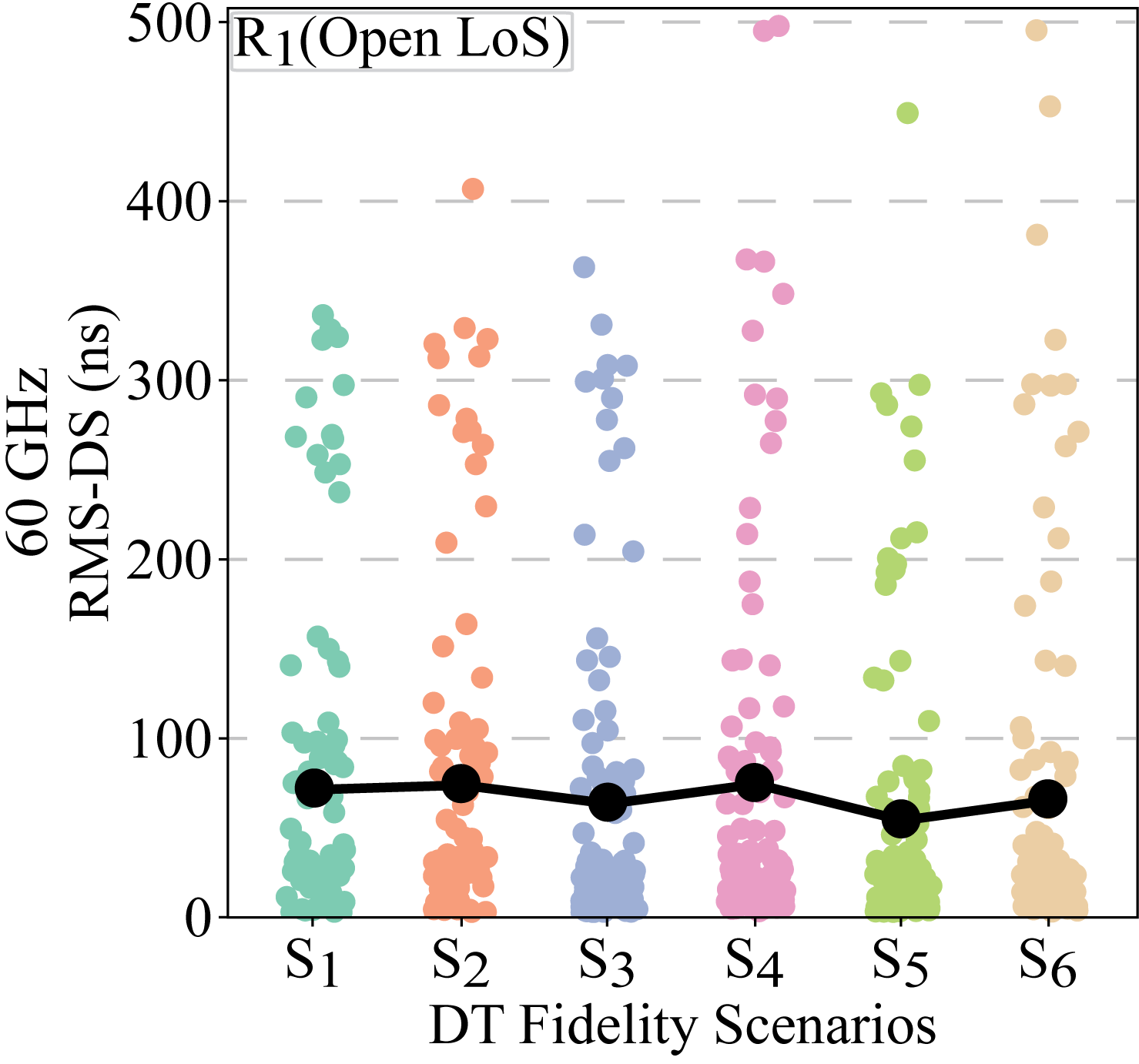}%
    }\hspace{-5mm}%
    \subfloat[\hspace*{-11mm}]{\label{fig:rms_ds_60_r2}%
        \includegraphics[height=4.5cm]{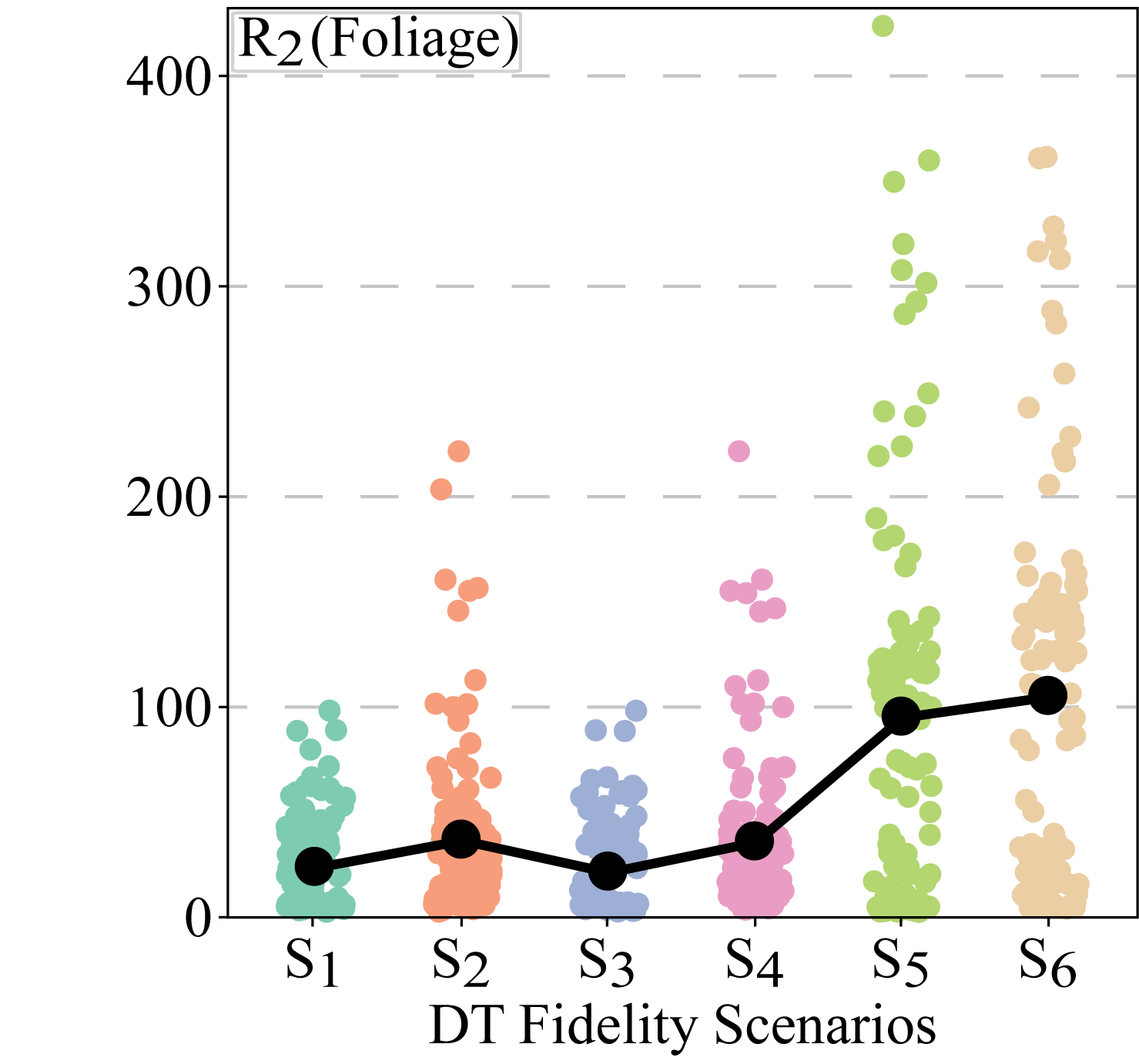}%
    }\hspace{-5mm}%
    \subfloat[\hspace*{-11mm}]{\label{fig:rms_ds_60_r3}%
        \includegraphics[height=4.5cm]{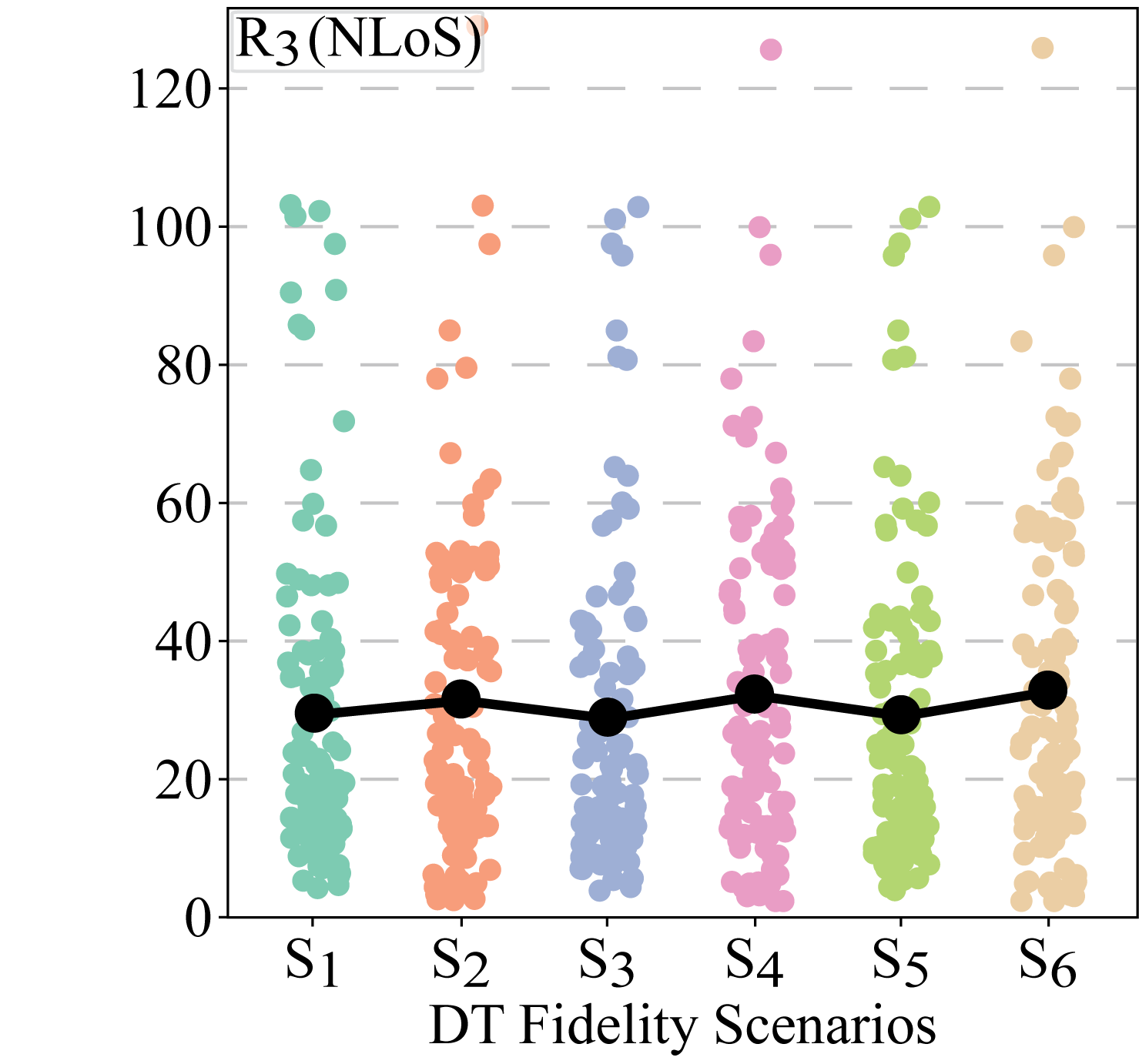}%
    }\hspace{-5mm}%
    \subfloat[\hspace*{-11mm}]{\label{fig:rms_ds_60_mapwide}%
        \includegraphics[height=4.5cm]{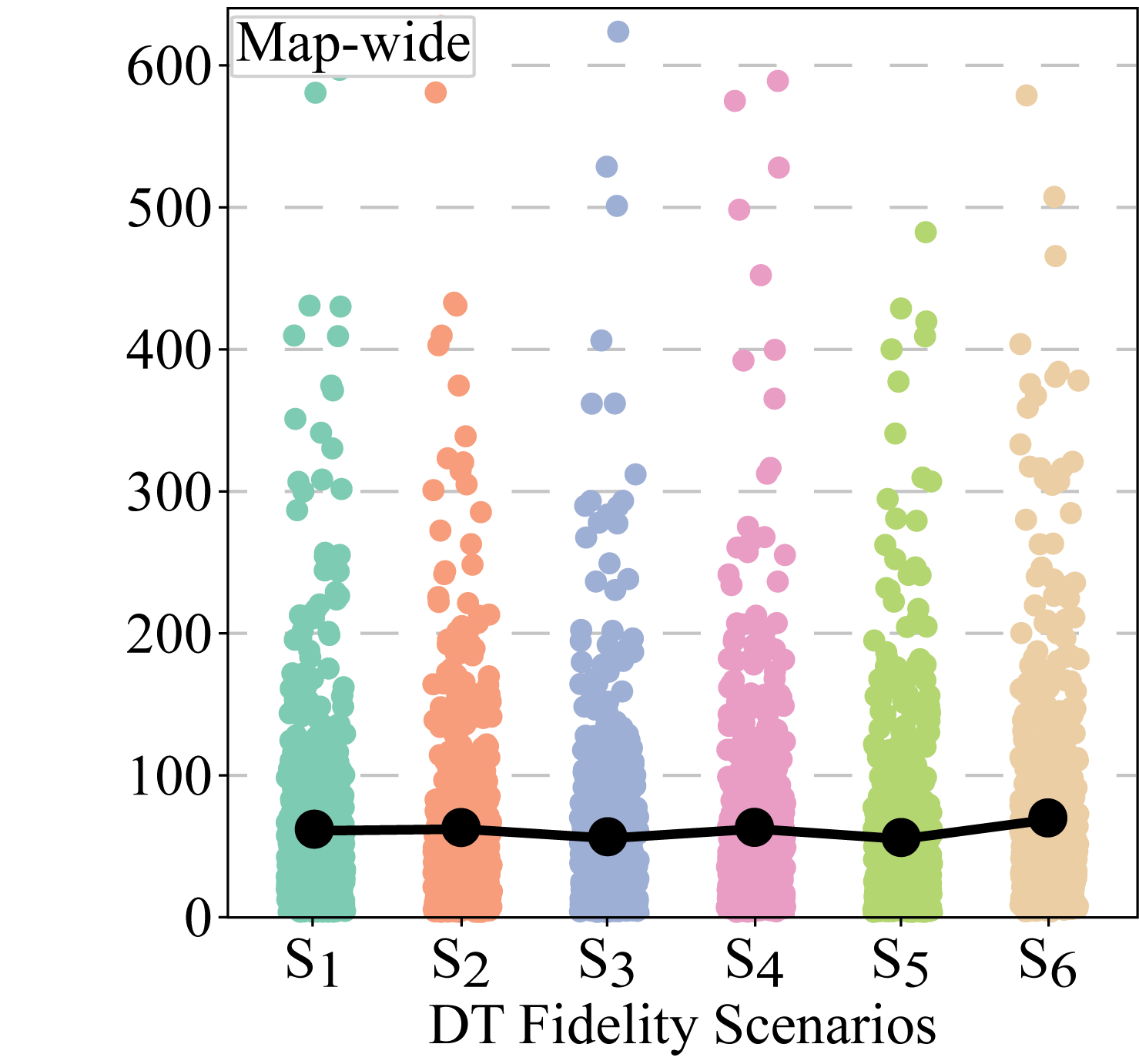}%
    }%
    \caption{Distributions of the RMS delay spread (RMS-DS) across the six \ac{dt} fidelity scenarios at $\unit[3.5]{GHz}$ for (a) $\mathrm{R_1}$, (b) $\mathrm{R_2}$, (c) $\mathrm{R_3}$, (d) map-wide; and at $\unit[60]{GHz}$ for (e) $\mathrm{R_1}$, (f) $\mathrm{R_2}$, (g) $\mathrm{R_3}$, (h) map-wide. Colored scatter points represent individual per-link \ac{rmsds} evaluations, while the solid black lines and markers indicate the mean \ac{rmsds} values.}
    \label{fig:rms_ds}
\end{figure*}

Region 3 ($\mathrm{R_3}$) shows how the effect of material fidelity varies with frequency in a reflection-dominated \ac{nlos} corner. Here, the \ac{los} share remains at $31.7\%$. The mechanism mix changes at every material step, while the scenarios with the same material assignment remain nearly identical regardless of the street-level objects and foliage. Since $\mathrm{S_1}\to\mathrm{S_2}$, which changes only the building materials, already produces the full shift, the building materials govern the mechanism mix in $\mathrm{R_3}$. At $\unit[3.5]{GHz}$, this step shifts links from reflection ($55.8\%$ to $46.2\%$) to diffraction ($5.8\%$ to $15.4\%$), with constant scattering share at $6.7\%$. At $\unit[60]{GHz}$, reflection decreases from $55.8\%$ to $48.1\%$ and diffraction rises from $0\%$ to $7.7\%$, with scattering constant at $12.5\%$. At the intermediate bands, the gain in diffraction is also drawn from scattering, which falls from $12.5\%$ to $6.7\%$ at $\unit[13]{GHz}$.

Map-wide, the addition of foliage dominates the change in the mechanism mix. Adding foliage ($\mathrm{S_3}\to\mathrm{S_5}$) reduces the \ac{los} share from $61.1\%$ to $48.1\%$ at $\unit[3.5]{GHz}$ and raises the scattering share from $18.9\%$ to $30.6\%$ at $\unit[60]{GHz}$, whereas the building materials ($\mathrm{S_1}\to\mathrm{S_2}$) and street-level objects ($\mathrm{S_1}\to\mathrm{S_3}$) change each share by less than $2\%$. A buildings-only \ac{dt} ($\mathrm{S_1}$) thus overestimates the \ac{los} share ($62.6\%$ against $48.1\%$ in $\mathrm{S_6}$ at $\unit[3.5]{GHz}$) and underestimates the scattering share ($17.6\%$ against $28.6\%$ at $\unit[60]{GHz}$).

\subsection{Total and Effective Number of Paths} \label{sec:res_path_count}

We study the impact of radio material assignment, the absence of non-building objects, and foliage on the \ac{nop} and \ac{efnop}. Table~\ref{table:mean_nop_effnop_counts} summarizes both metrics averaged over the links of each region. The \ac{nop} ranges from thousands to tens of thousands of paths, whereas the \ac{efnop} stays between $2.7$ and $59.8$, so only a small fraction of the solver output exceeds the detection threshold.

Adding street-level objects ($\mathrm{S_1}\to\mathrm{S_3}$) reduces the \ac{nop} by $24\%$ in $\mathrm{R_1}$, $73\%$ in $\mathrm{R_3}$, and $28\%$ map-wide in every band, as the objects block part of the paths that reach the \ac{rx} in the buildings-only scene. In scenarios without foliage, the \ac{hf} materials also reduce the \ac{nop}, consistent with their lower scattering coefficients compared with concrete, which reduce the number of scattering paths that dominate the \ac{nop}. When buildings are the only objects ($\mathrm{S_1}\to\mathrm{S_2}$), the reduction remains below $3.9\%$ map-wide in all bands and reaches $5.5\%$ at $\unit[3.5]{GHz}$ and $4.8\%$ at $\unit[60]{GHz}$ in $\mathrm{R_3}$. With street-level objects present ($\mathrm{S_3}\to\mathrm{S_4}$), the same refinement removes $14.6\%$ of the paths in $\mathrm{R_1}$ and $26.0\%$ in $\mathrm{R_3}$ at $\unit[3.5]{GHz}$, and $11.8\%$ and $22.5\%$ at $\unit[60]{GHz}$. In $\mathrm{R_2}$, which contains few street-level objects, the reduction ranges from $1.1\%$ to $1.7\%$ across the bands.

The \ac{hf} materials of the full scene ($\mathrm{S_5}\to\mathrm{S_6}$) reverse this trend, consistent with the higher scattering coefficients of leaves and trunks compared with concrete. At $\unit[3.5]{GHz}$, the \ac{nop} increases by $39.6\%$ in $\mathrm{R_1}$, $25.6\%$ in $\mathrm{R_2}$, and $50.5\%$ map-wide, and the increase in $\mathrm{R_2}$ persists at higher bands, with $20.9\%$ at $\unit[13]{GHz}$ and $21.4\%$ at $\unit[60]{GHz}$. In $\mathrm{R_3}$, which contains little foliage, the \ac{nop} instead decreases by $2.2\%$ to $6.9\%$.

\begin{figure*}[!t]
    \centering
    % --- Row 1: 3.5 GHz ---
    \subfloat[\hspace*{-11mm}]{\label{fig:aod_3p5_r1}%
        \includegraphics[height=4.5cm]{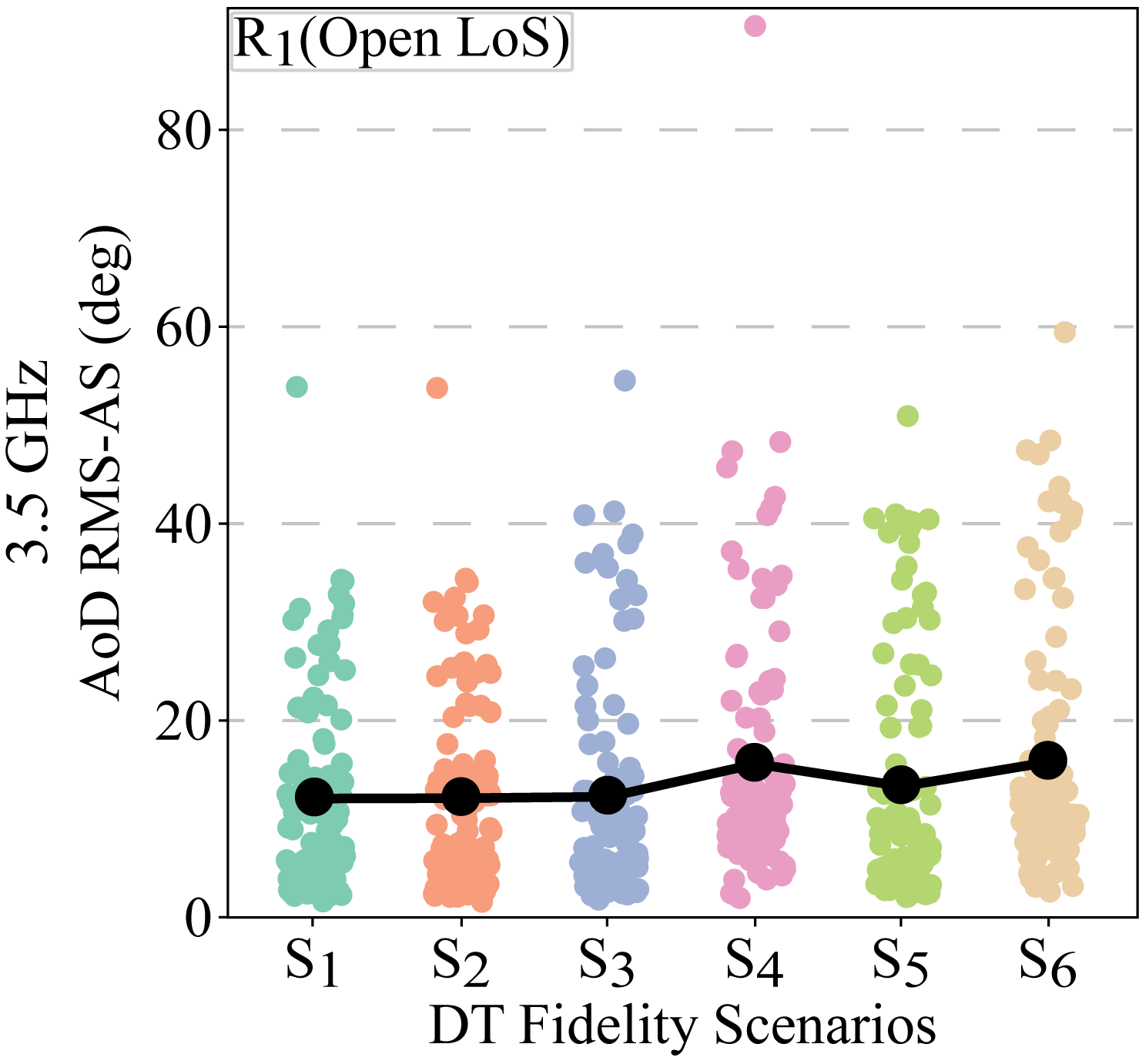}%
    }\hspace{-5mm}%
    \subfloat[\hspace*{-11mm}]{\label{fig:aod_ds_3p5_r2}%
        \includegraphics[height=4.5cm]{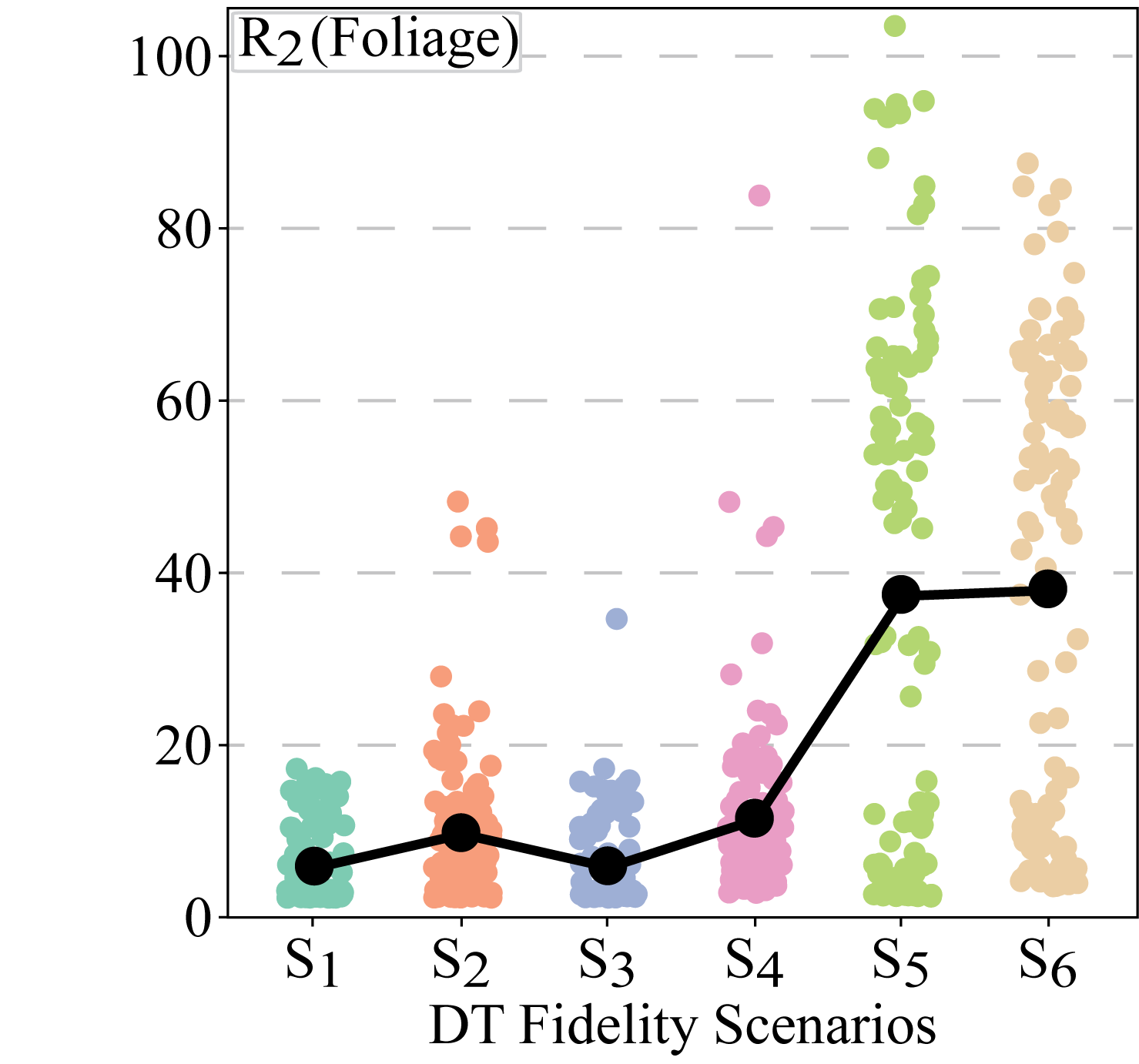}%
    }\hspace{-5mm}%
    \subfloat[\hspace*{-11mm}]{\label{fig:aod_ds_3p5_r3}%
        \includegraphics[height=4.5cm]{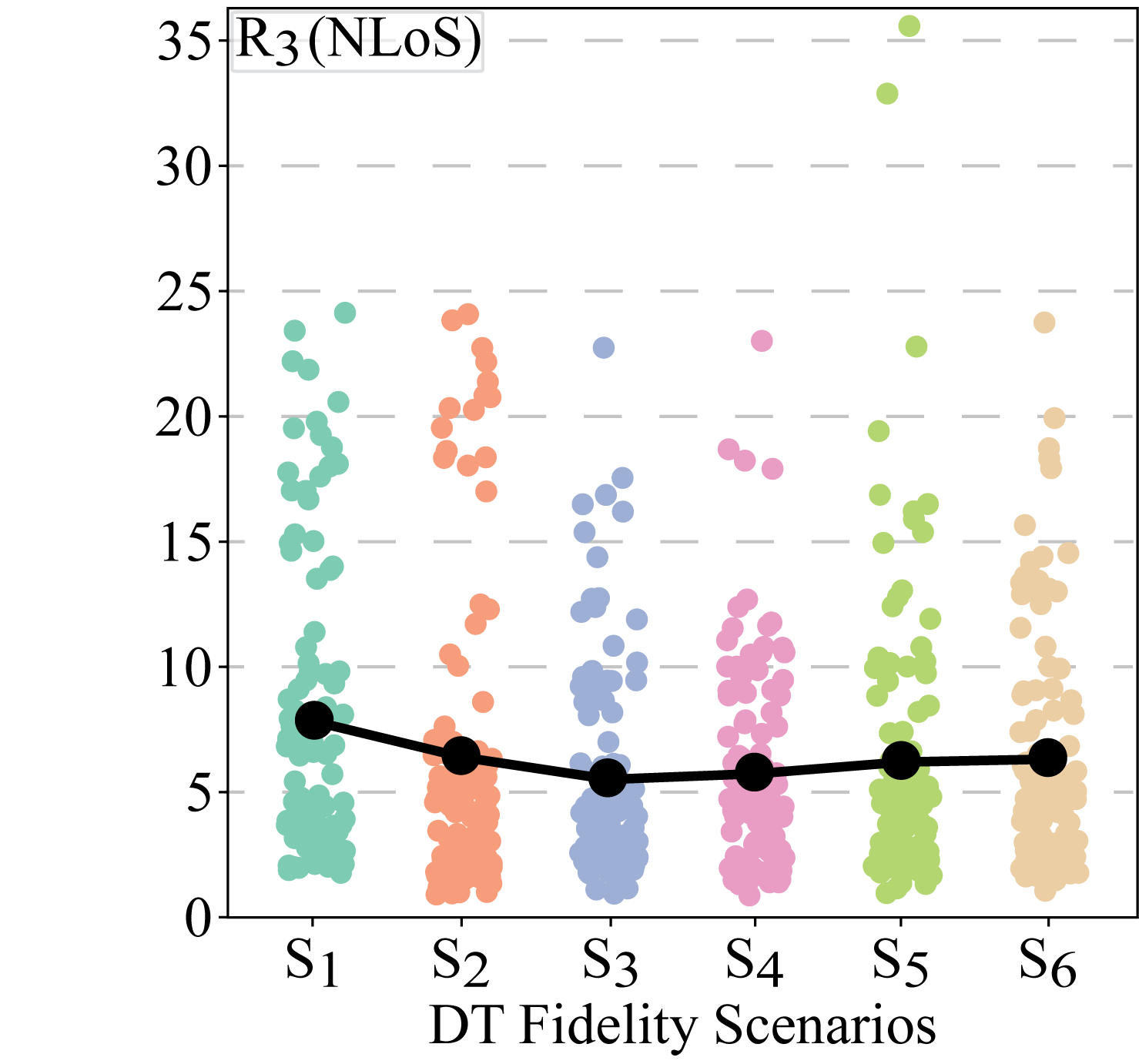}%
    }\hspace{-5mm}%
    \subfloat[\hspace*{-11mm}]{\label{fig:aod_ds_3p5_mapwide}%
        \includegraphics[height=4.5cm]{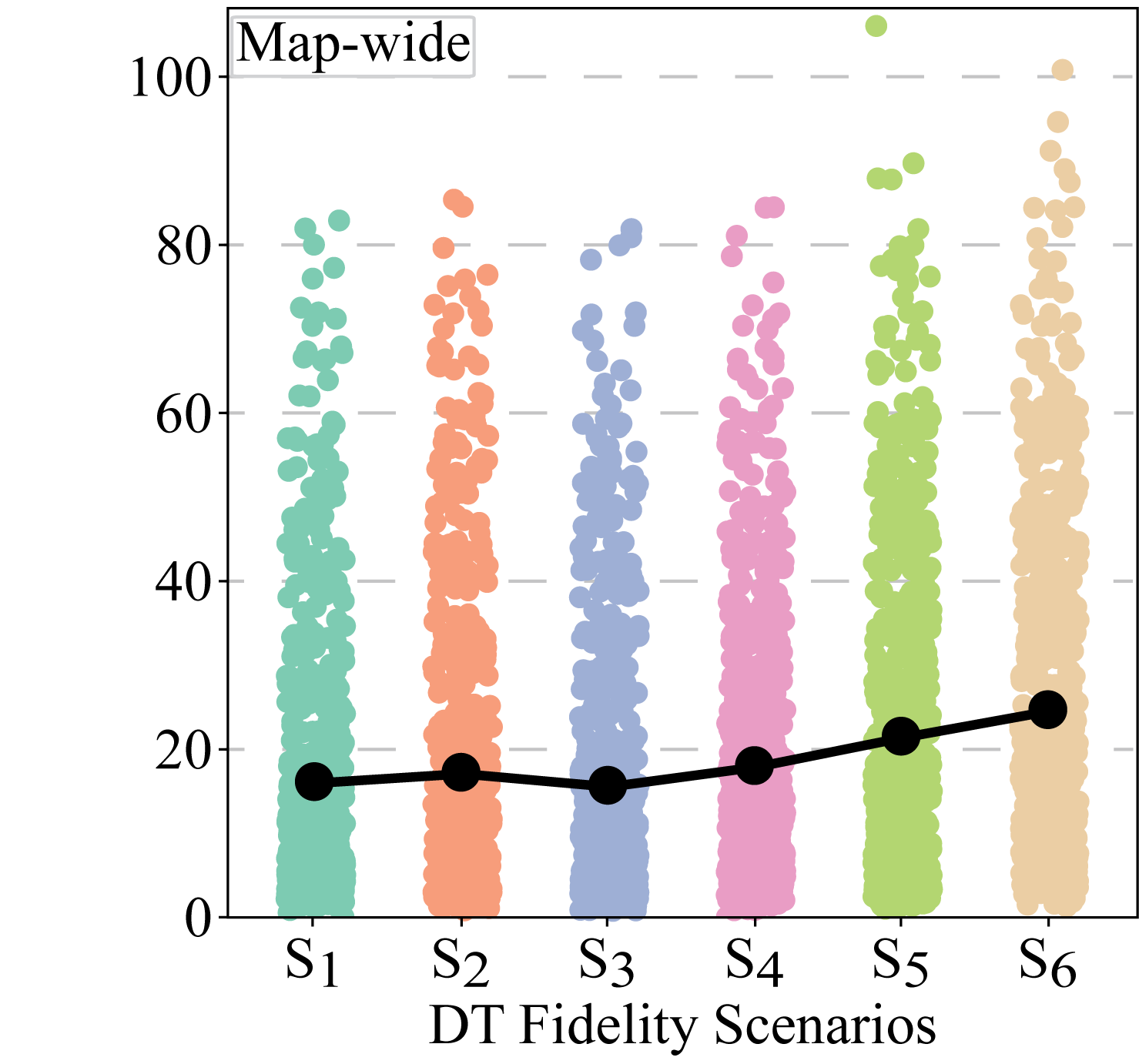}%
    } \\ \vspace{-3.5mm}%
    
    % --- Row 2: 60 GHz ---
    \hspace{0mm}% <--- ADJUST THIS SPACE to align bottom-left with top-left
    \subfloat[\hspace*{-11mm}]{\label{fig:aod_ds_60_r1}%
        \includegraphics[height=4.5cm]{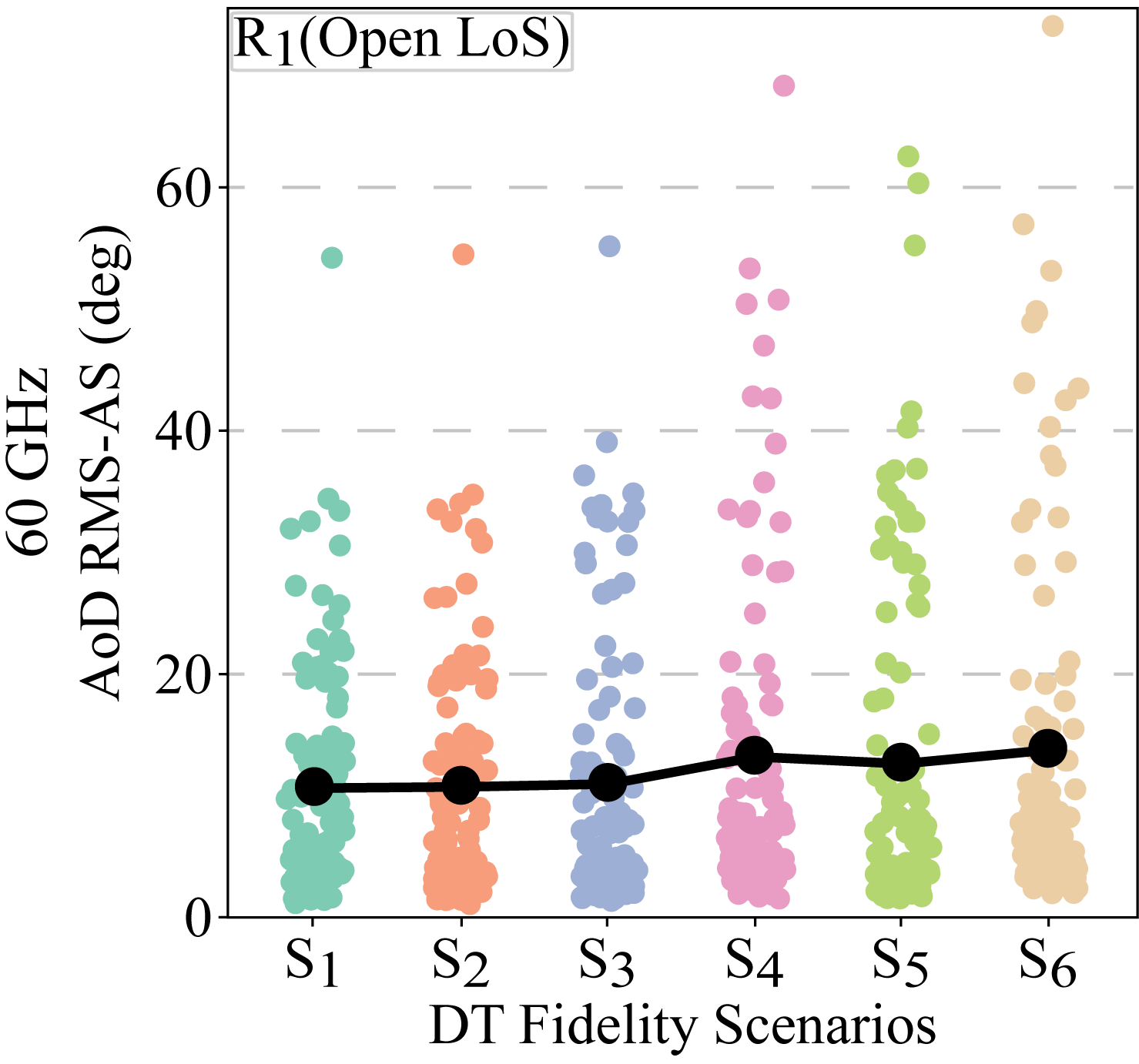}%
    }\hspace{-5mm}%
    \subfloat[\hspace*{-11mm}]{\label{fig:aod_ds_60_r2}%
        \includegraphics[height=4.5cm]{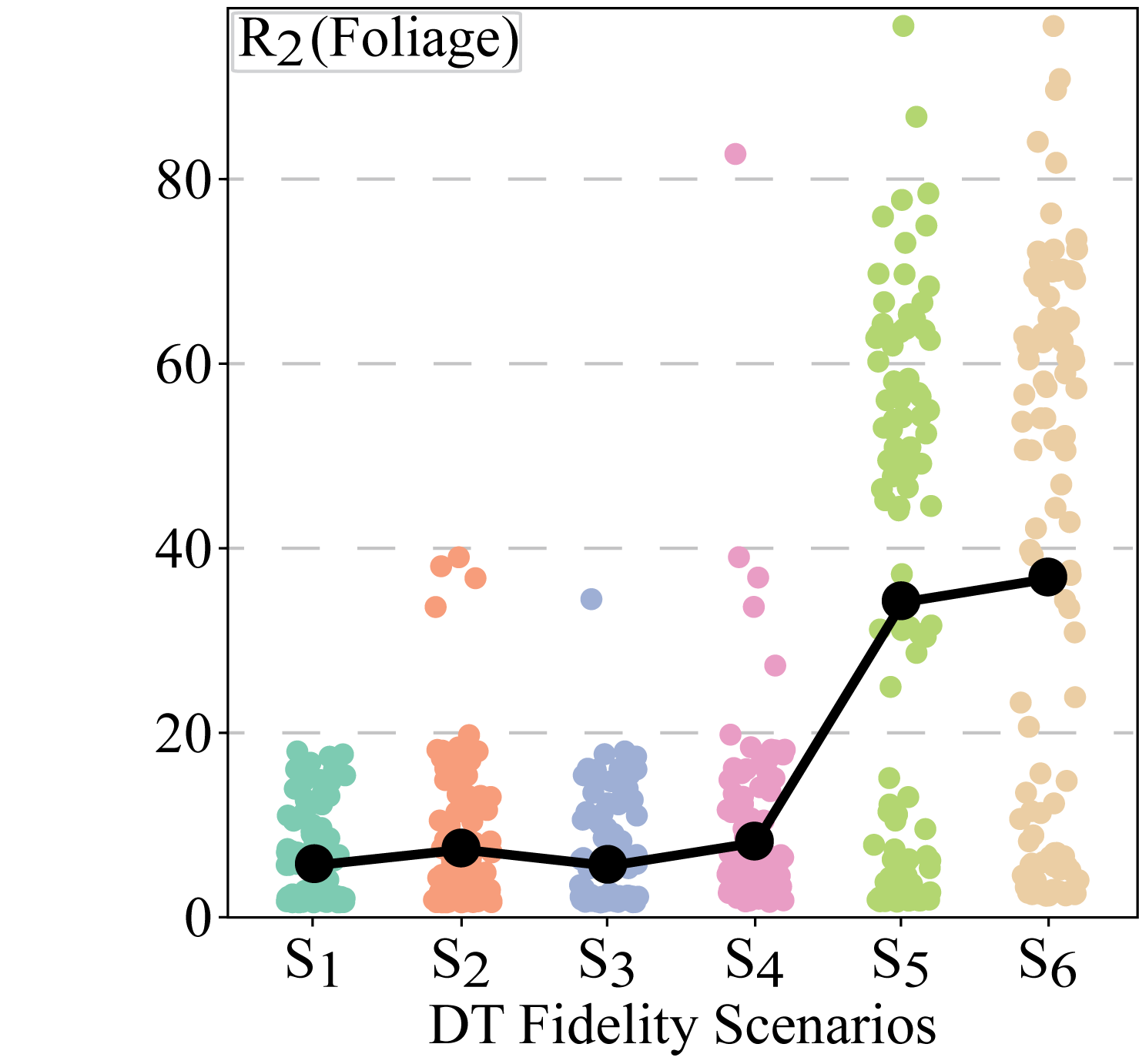}%
    }\hspace{-5mm}%
    \subfloat[\hspace*{-11mm}]{\label{fig:aod_ds_60_r3}%
        \includegraphics[height=4.5cm]{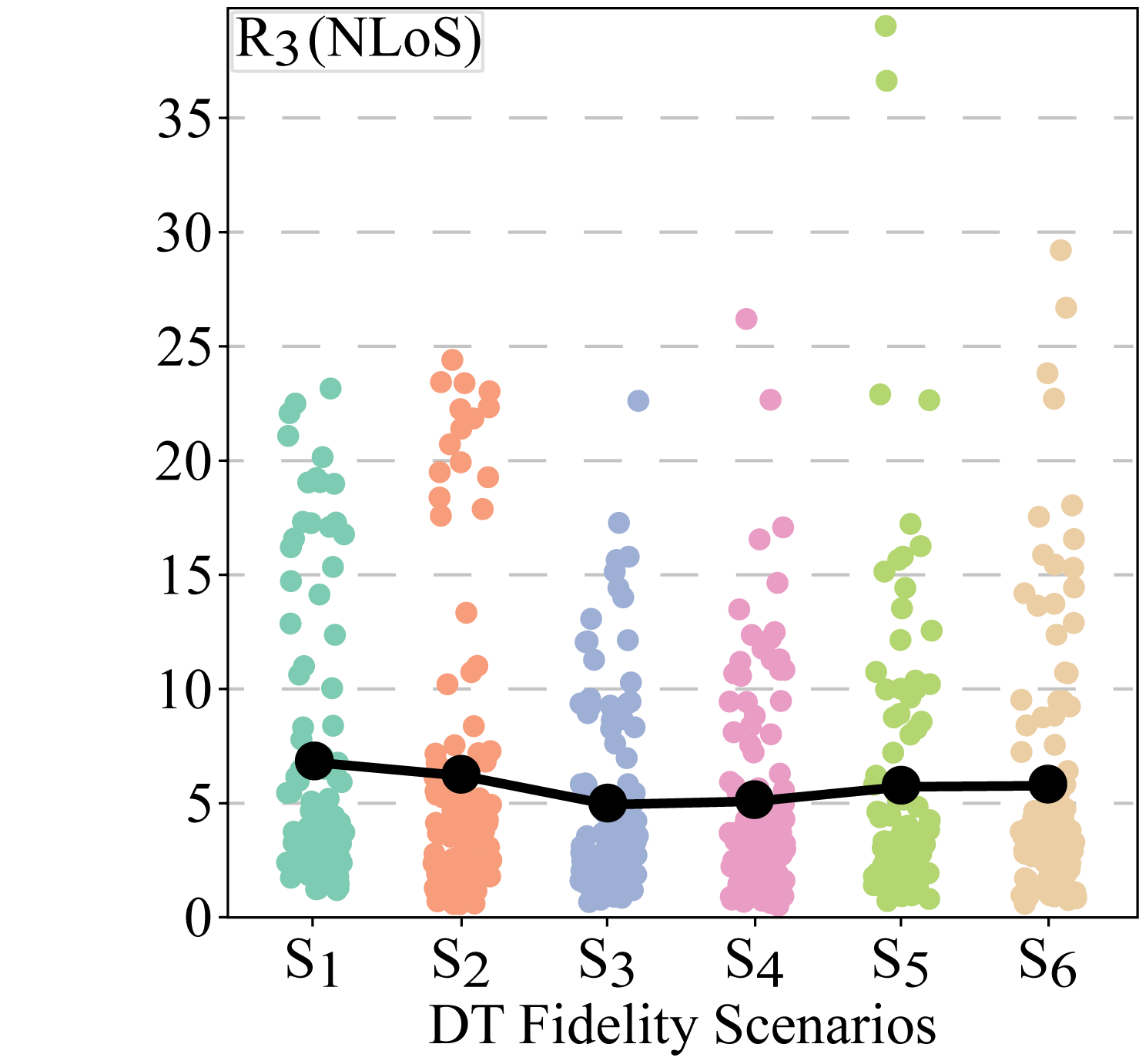}%
    }\hspace{-5mm}%
    \subfloat[\hspace*{-11  mm}]{\label{fig:aod_ds_60_mapwide}%
        \includegraphics[height=4.5cm]{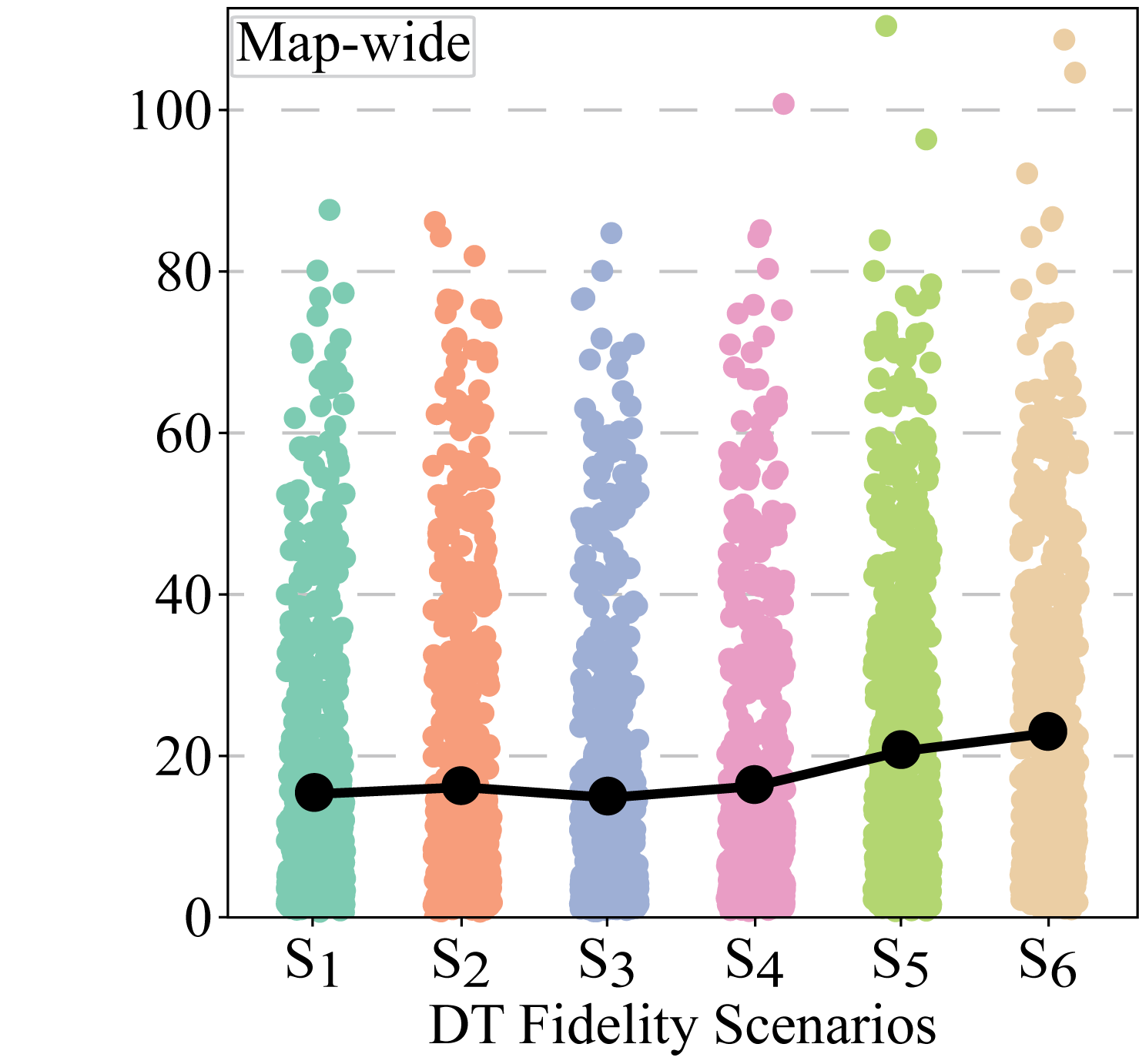}%
    }%
    \caption{Distributions of the \ac{aod} RMS angular spread (RMS-AS) across the six \ac{dt} fidelity scenarios at $\unit[3.5]{GHz}$ for (a) $\mathrm{R_1}$, (b) $\mathrm{R_2}$, (c) $\mathrm{R_3}$, (d) map-wide; and at $\unit[60]{GHz}$ for (e) $\mathrm{R_1}$, (f) $\mathrm{R_2}$, (g) $\mathrm{R_3}$, (h) map-wide. Colored scatter points represent individual per-link \ac{rmsas} evaluations, while the solid black lines and markers indicate the mean \ac{rmsas} values.}
    \label{fig:rms_as}
\end{figure*}

The \ac{efnop} does not follow these changes in the \ac{nop}. Map-wide, every material refinement increases the \ac{efnop} in every band. At $\unit[3.5]{GHz}$, it rises from $13.3$ in $\mathrm{S_1}$ to $14.1$ in $\mathrm{S_2}$ and from $14.2$ in $\mathrm{S_3}$ to $16.5$ in $\mathrm{S_4}$, and at $\unit[28]{GHz}$ from $5.2$ in $\mathrm{S_3}$ to $5.9$ in $\mathrm{S_4}$. Since map-wide averaging conceals local effects, the regions are examined separately. In the reflection-dominated $\mathrm{R_3}$, the \ac{hf} materials nearly double the \ac{efnop} at $\unit[3.5]{GHz}$, from $12.5$ to $22.8$ for $\mathrm{S_1}\to\mathrm{S_2}$, from $12.2$ to $22.8$ for $\mathrm{S_3}\to\mathrm{S_4}$, and from $11.9$ to $22.8$ for $\mathrm{S_5}\to\mathrm{S_6}$, so the building materials support detectable paths that the concrete assignment does not produce. This effect is region-specific. In $\mathrm{R_1}$, the $\mathrm{S_3}\to\mathrm{S_4}$ refinement decreases the \ac{efnop} from $59.8$ to $52.2$ at $\unit[3.5]{GHz}$ and from $30.5$ to $28.3$ at $\unit[13]{GHz}$, whereas it increases it at $\unit[28]{GHz}$ and $\unit[60]{GHz}$.

In $\mathrm{R_2}$, the increase in \ac{nop} caused by the \ac{hf} materials in $\mathrm{S_6}$ does not increase the \ac{efnop}. At $\unit[3.5]{GHz}$, the \ac{efnop} remains nearly unchanged from $\mathrm{S_5}$ to $\mathrm{S_6}$ ($9.7$ to $9.5$), and at higher bands it increases only slightly, from $5.1$ to $5.4$ at $\unit[13]{GHz}$ and from $2.7$ to $3.1$ at $\unit[28]{GHz}$. The additional paths generated by the foliage thus carry negligible power and fall below the detection threshold.

The material-driven gain in \ac{efnop} decreases with frequency. The $\mathrm{S_1}\to\mathrm{S_2}$ refinement adds $10.3$ effective paths in $\mathrm{R_3}$ at $\unit[3.5]{GHz}$, $5.5$ at $\unit[13]{GHz}$, $3.1$ at $\unit[28]{GHz}$, and $2.6$ at $\unit[60]{GHz}$, as higher reflection and diffraction losses push the additional paths below the threshold. While absolute path counts depend heavily on detection thresholds and are poor indicators of channel sparsity \cite{mmwave_sparse}, the relative \ac{efnop} trends capture the macro-level propagation changes induced by geometric and material fidelity. Evaluating the actual impact of \ac{dt} fidelity requires transitioning from ray statistics to channel-level properties.

\subsection{Temporal Dispersion and Multipath Richness} \label{sec:res_delay_dom}

To understand how geometric and material fidelity redistributes energy within the channel, we analyze the \ac{rmsds} and the \ac{dpr} $\rho_{\mathrm{dom}}$. While the path count defines the multipath structure, the \ac{rmsds} quantifies the temporal spread of the received power, and $\rho_{\mathrm{dom}}$ measures the power of the dominant path relative to all remaining paths. Fig.~\ref{fig:rms_ds} shows the \ac{rmsds} distributions at the  $\unit[3.5]{GHz}$ and  $\unit[60]{GHz}$, and Table~\ref{table:kg_values} provides the mean $\rho_{\mathrm{dom}}$ across all configurations. The \ac{rmsds} distributions exhibit heavy upper tails. At $\unit[3.5]{GHz}$, the mean \ac{rmsds} in $\mathrm{S_1}$ is $\unit[71.5]{ns}$ in $\mathrm{R_1}$ against a median of $\unit[31.0]{ns}$, and $\unit[23.1]{ns}$ in $\mathrm{R_2}$ against a median of $\unit[9.7]{ns}$.

Map-wide, $\rho_{\mathrm{dom}}$ at $\unit[3.5]{GHz}$ remains between $\unit[4.9]{dB}$ and $\unit[5.5]{dB}$ in the scenarios without foliage ($\mathrm{S_1}$ to $\mathrm{S_4}$) and drops to $\unit[2.5]{dB}$ when foliage is added. The map-wide response of the \ac{rmsds} to the \ac{hf} materials grows with the scene geometry. At $\unit[3.5]{GHz}$, the mean \ac{rmsds} increases by $4.4\%$ in buildings-only scenarios ($\mathrm{S_1}\to\mathrm{S_2}$), by $14.0\%$ with street-level objects ($\mathrm{S_3}\to\mathrm{S_4}$), and by $27.4\%$ with foliage ($\mathrm{S_5}\to\mathrm{S_6}$), although the corresponding effect sizes remain small ($d \leq 0.21$). Since the map-wide statistics combine regions with opposing behavior, the regions are examined separately.

\begin{figure*}[!t]
    \centering
    % --- Row 1: 3.5 GHz ---
    \subfloat[\hspace*{-8mm}]{\label{fig:path_3p5_r1}%
        \includegraphics[height=4.5cm]{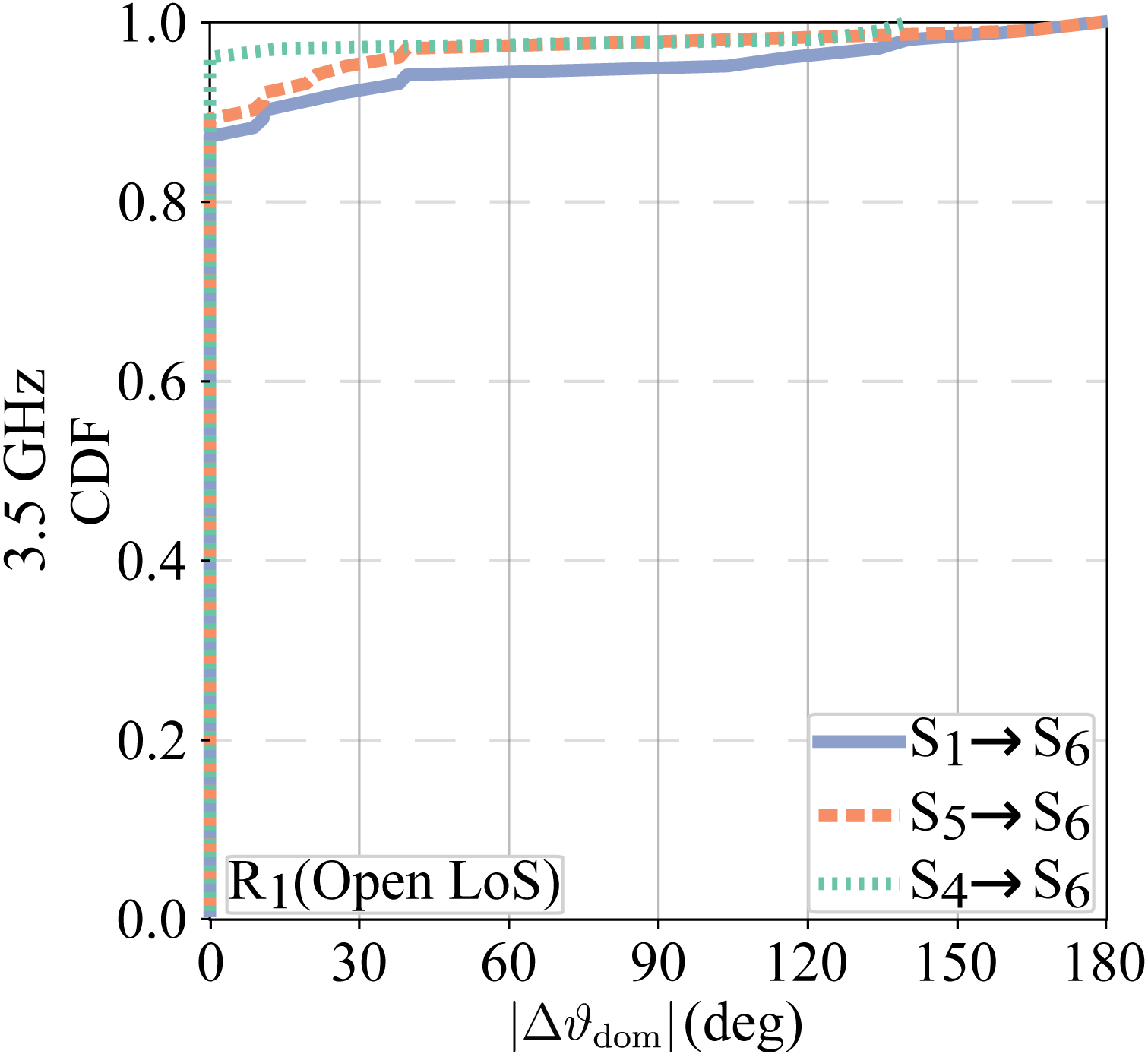}%
    }\hspace{-6mm}%
    \subfloat[\hspace*{-8mm}]{\label{fig:path_3p5_r2}%
        \includegraphics[height=4.5cm]{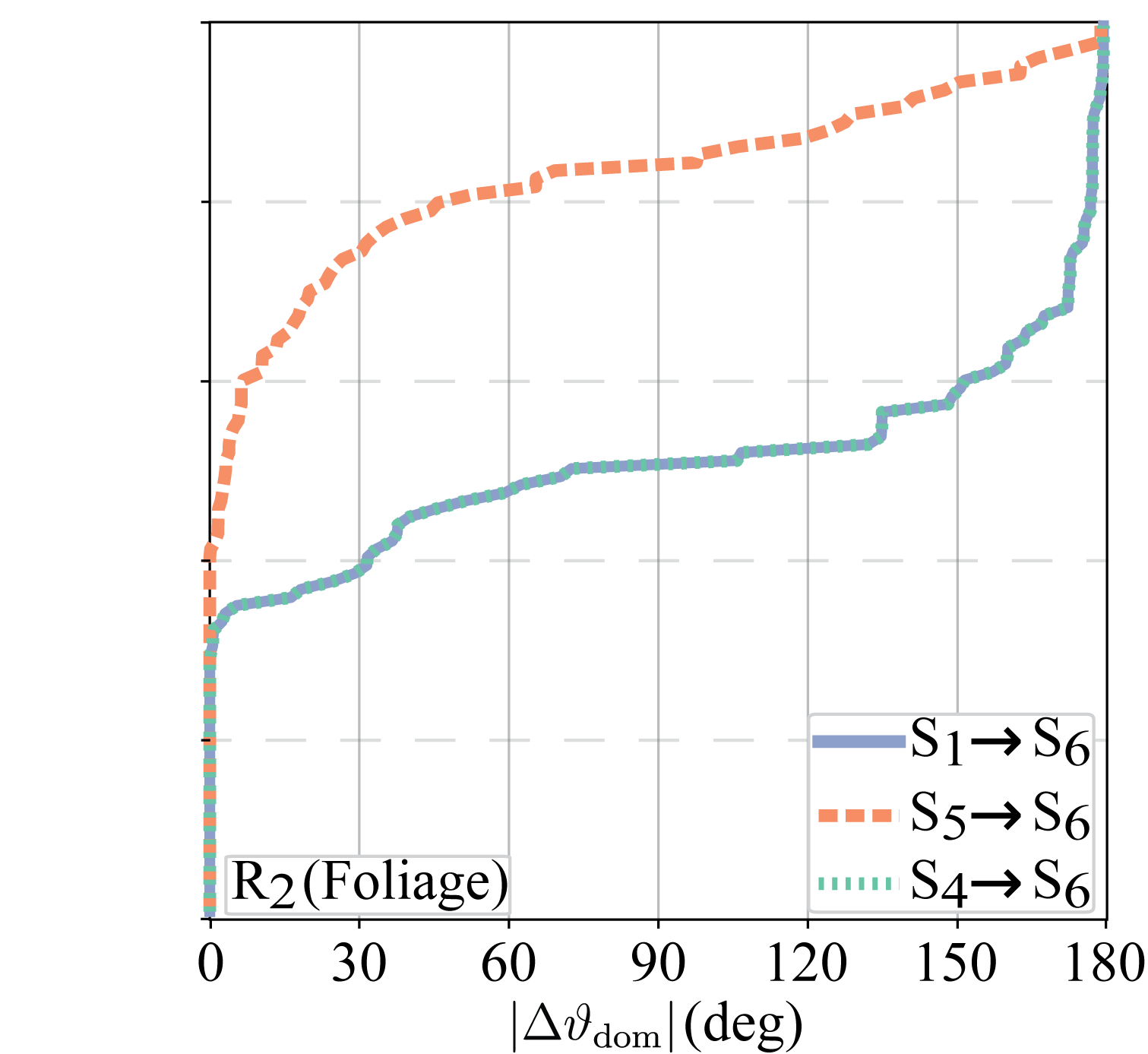}%
    }\hspace{-6mm}%
    \subfloat[\hspace*{-8mm}]{\label{fig:path_3p5_r3}%
        \includegraphics[height=4.5cm]{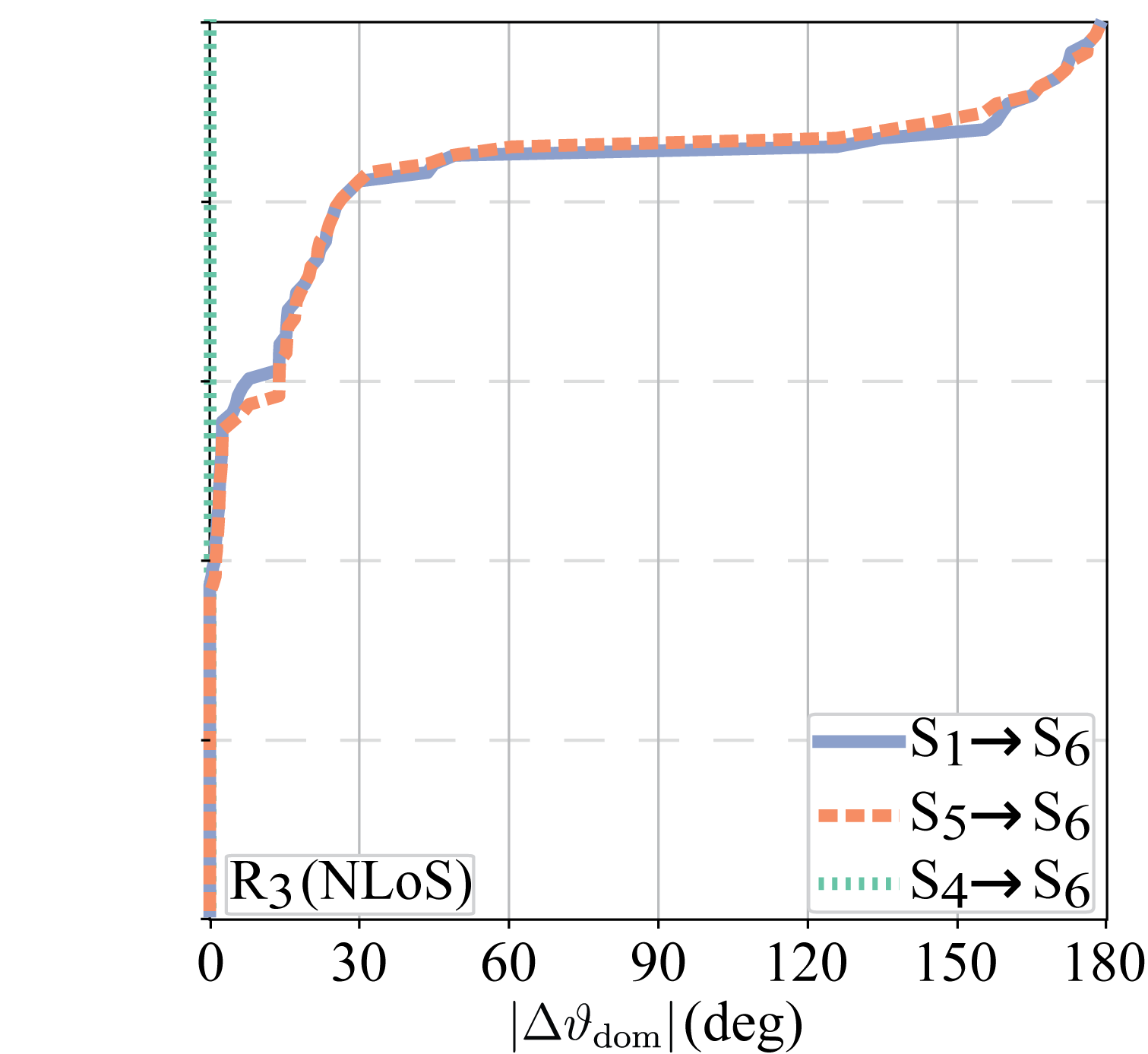}%
    }\hspace{-6mm}%
    \subfloat[\hspace*{-8mm}]{\label{fig:path_3p5_mapwide}%
        \includegraphics[height=4.5cm]{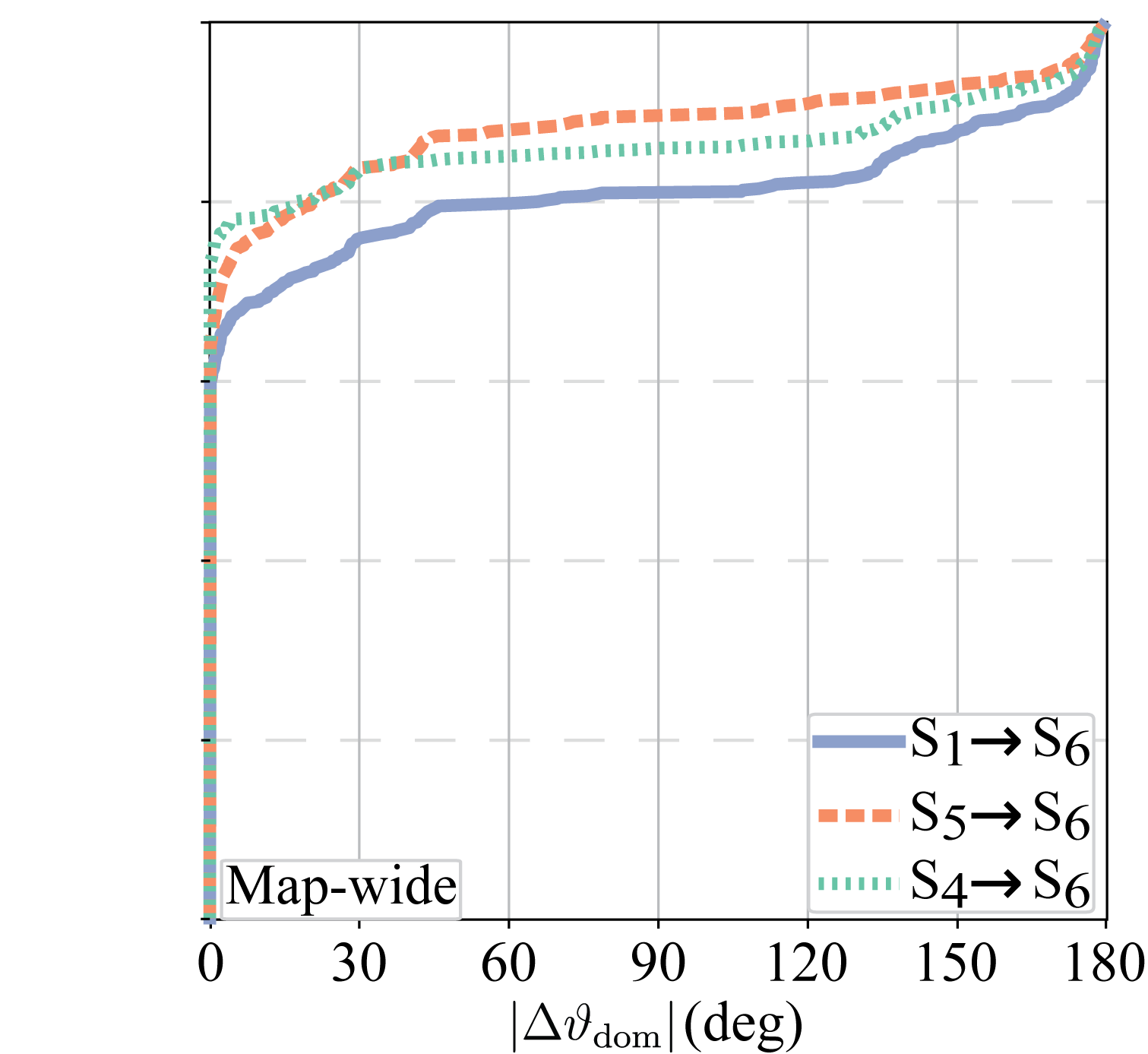}%
    } \\ \vspace{-3.5mm}%
    
    % --- Row 2: 60 GHz ---
    \hspace{0mm}% <--- ADJUST THIS SPACE to align bottom-left with top-left
    \subfloat[\hspace*{-8mm}]{\label{fig:path_60_r1}%
        \includegraphics[height=4.5cm]{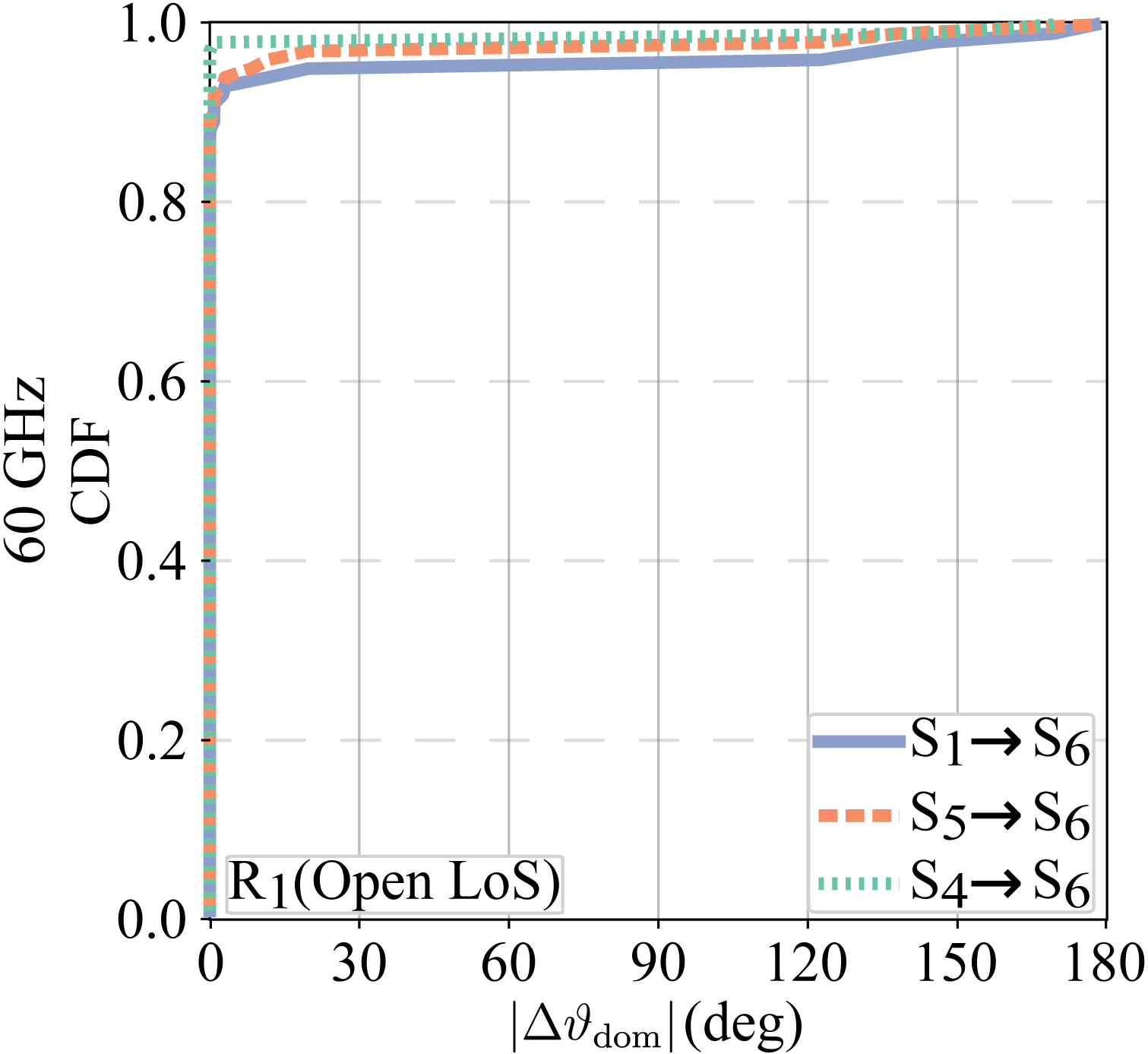}%
    }\hspace{-6mm}%
    \subfloat[\hspace*{-8mm}]{\label{fig:path_60_r2}%
        \includegraphics[height=4.5cm]{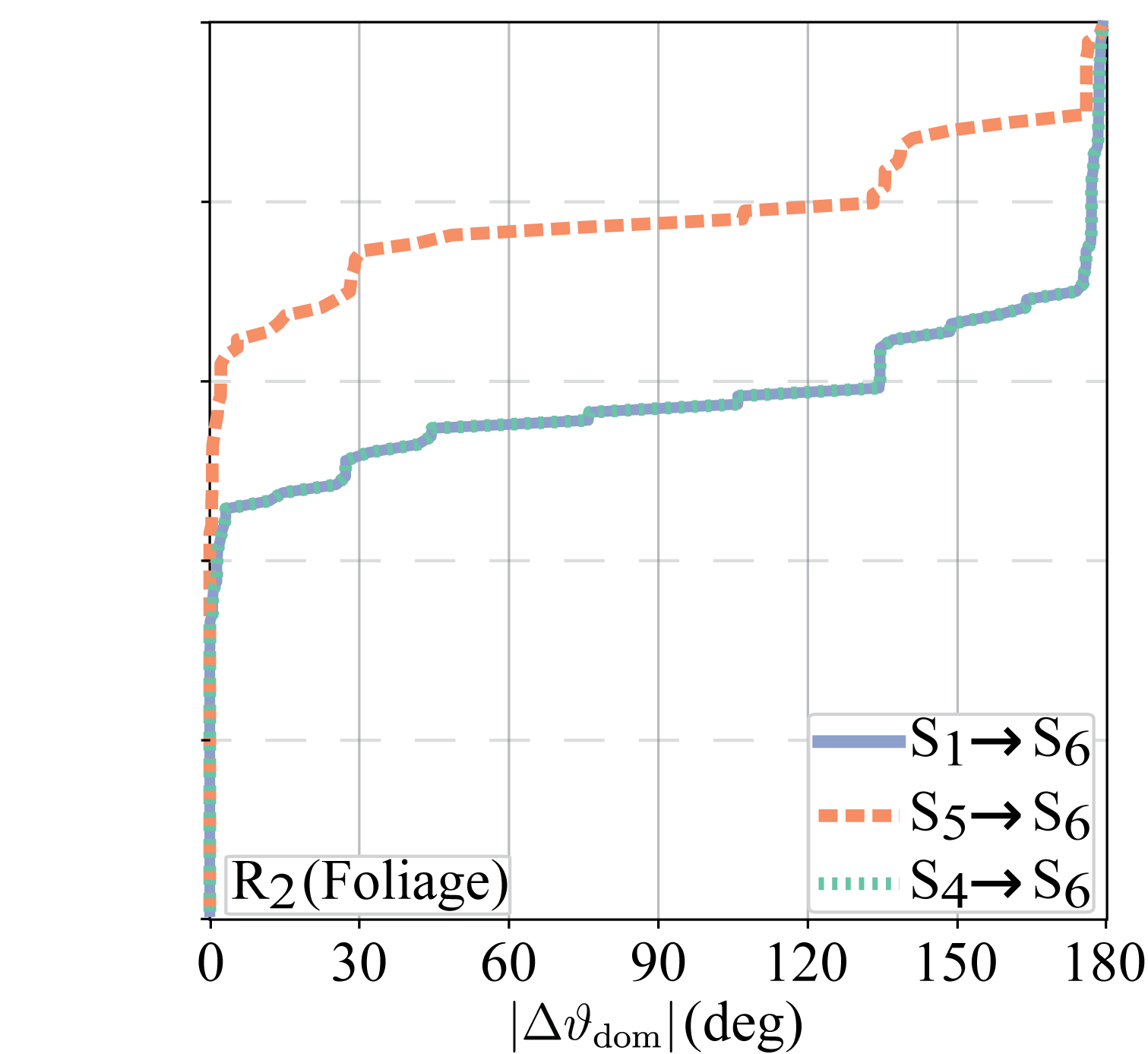}%
    }\hspace{-6mm}%
    \subfloat[\hspace*{-8mm}]{\label{fig:path_60_r3}%
        \includegraphics[height=4.5cm]{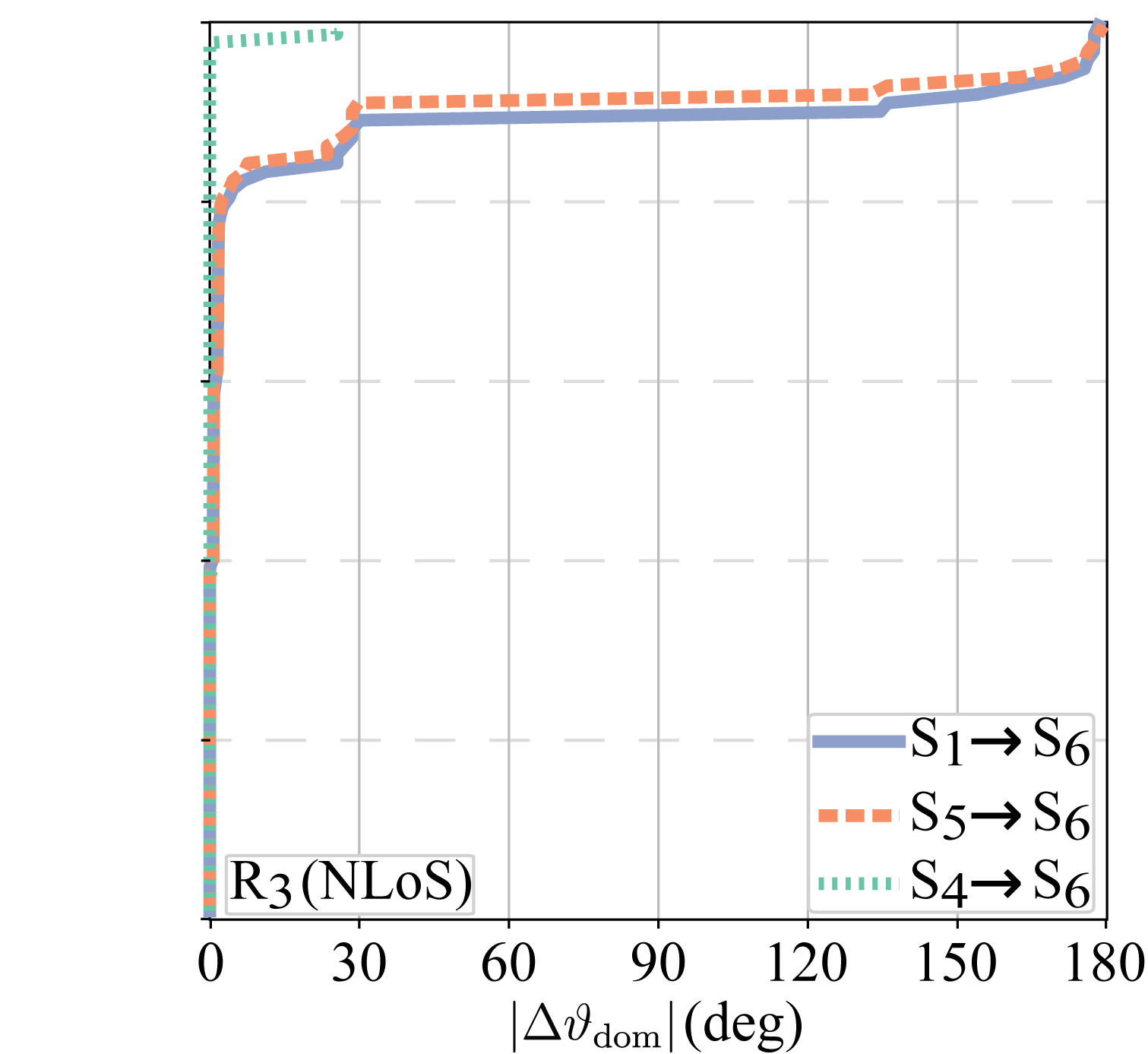}%
    }\hspace{-6mm}%
    \subfloat[\hspace*{-8mm}]{\label{fig:path_60_mapwide}%
        \includegraphics[height=4.5cm]{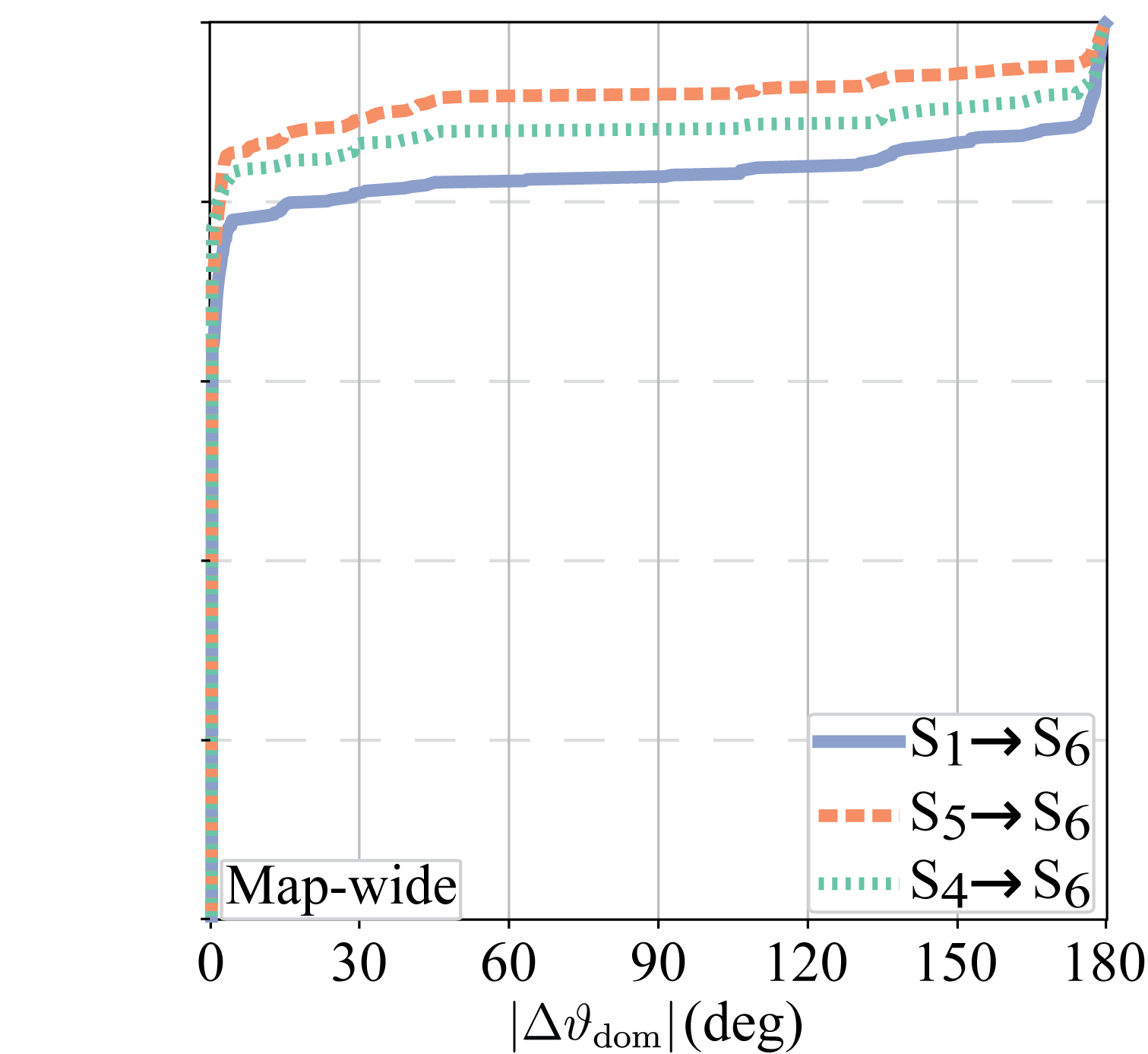}%
    }%
    \caption{Cumulative distribution function (CDF) of the dominant-path phase deviation magnitude ($|\Delta\vartheta_{\mathrm{dom}}|$) across the targeted fidelity upgrades at $\unit[3.5]{GHz}$ for (a) $\mathrm{R_1}$, (b) $\mathrm{R_2}$, (c) $\mathrm{R_3}$, (d) map-wide and at $\unit[60]{GHz}$ for (e) $\mathrm{R_1}$, (f) $\mathrm{R_2}$, (g) $\mathrm{R_3}$, (h) map-wide. The plotted curves compare $|\Delta\vartheta_{\mathrm{dom}}|$ for $\mathrm{S_1} \to \mathrm{S_6}$ to evaluate the overall fidelity gap, $\mathrm{S_4} \to \mathrm{S_6}$ to isolate the effect of foliage geometry, and $\mathrm{S_5} \to \mathrm{S_6}$ to isolate the effect of high-fidelity materials.}
    \label{fig:dom_path_cdf}
\end{figure*}

In $\mathrm{R_2}$, the \ac{los} path dominates the channel in the scenarios without foliage. At $\unit[3.5]{GHz}$, adding the foliage ($\mathrm{S_3}\to\mathrm{S_5}$) lowers $\rho_{\mathrm{dom}}$ from $\unit[9.2]{dB}$ to $\unit[-3.6]{dB}$ ($d=-1.11$), so that the dominant path no longer exceeds the combined power of the remaining paths. With foliage, the \ac{rmsds} becomes nearly independent of frequency, with a mean of $\unit[100.7]{ns}$, $\unit[99.6]{ns}$, $\unit[98.6]{ns}$, and $\unit[94.9]{ns}$ in $\mathrm{S_5}$ from $\unit[3.5]{GHz}$ to $\unit[60]{GHz}$, and it masks the material effect. Without foliage, the \ac{hf} materials ($\mathrm{S_1}\to\mathrm{S_2}$) increase the mean \ac{rmsds} from $\unit[23.1]{ns}$ to $\unit[52.6]{ns}$ at $\unit[3.5]{GHz}$, whereas the \ac{hf} materials of the full scene ($\mathrm{S_5}\to\mathrm{S_6}$) increase it only from $\unit[100.7]{ns}$ to $\unit[109.2]{ns}$. The two fidelity choices also respond differently to frequency. The foliage effect remains constant across the bands ($d$ between $1.09$ and $1.11$), although at \ac{mmwave} frequencies part of the foliage-induced dispersion is carried by paths below the detection threshold, whereas the material effect without foliage halves from $d=0.81$ at $\unit[3.5]{GHz}$ to $d=0.39$ at $\unit[60]{GHz}$.

In the open \ac{los} region $\mathrm{R_1}$, adding the foliage leaves $\rho_{\mathrm{dom}}$ unchanged, from $\unit[7.9]{dB}$ in $\mathrm{S_4}$ to $\unit[7.8]{dB}$ in $\mathrm{S_6}$ at $\unit[3.5]{GHz}$ ($d=0.00$). Instead, $\rho_{\mathrm{dom}}$ is lowered by the street-level objects ($\mathrm{S_1}\to\mathrm{S_3}$, $d=-0.24$) and further by the \ac{hf} materials of the buildings and street-level objects. The latter reduction ($\mathrm{S_3}\to\mathrm{S_4}$) weakens with frequency, from $\unit[2.5]{dB}$ at $\unit[3.5]{GHz}$ ($d=-0.43$) to $\unit[2.0]{dB}$ at $\unit[13]{GHz}$ ($d=-0.32$), and remains near $\unit[1.8]{dB}$ at $\unit[28]{GHz}$ and $\unit[60]{GHz}$.

In the reflection-dominated $\mathrm{R_3}$, both metrics alternate with the material assignment. At $\unit[3.5]{GHz}$, the concrete scenarios ($\mathrm{S_1}$, $\mathrm{S_3}$, $\mathrm{S_5}$) yield an average $\rho_{\mathrm{dom}}$ of $\unit[1.8]{dB}$, which decreases to $\unit[1.2]{dB}$ with the \ac{hf} materials ($\mathrm{S_2}$, $\mathrm{S_4}$, $\mathrm{S_6}$), while the mean \ac{rmsds} increases from $\unit[30.2]{ns}$ to $\unit[33.1]{ns}$. This is consistent with the shift from reflection to diffraction in Section~\ref{sec:res_prop_mechanism}, which moves power from the strongest specular paths to later arrivals. The effect sizes of the material steps remain negligible, with $|d| \leq 0.09$ for $\rho_{\mathrm{dom}}$ and $d \leq 0.16$ for the \ac{rmsds}, because the change is concentrated in the center of the distributions. The medians shift considerably, from $\unit[5.2]{dB}$ to $\unit[2.1]{dB}$ for $\rho_{\mathrm{dom}}$ and from $\unit[22.3]{ns}$ to $\unit[28.6]{ns}$ for the \ac{rmsds} in $\mathrm{S_1}\to\mathrm{S_2}$.

Across frequency, $\rho_{\mathrm{dom}}$ in $\mathrm{S_6}$ rises slightly map-wide, from $\unit[2.1]{dB}$ at $\unit[3.5]{GHz}$ to $\unit[2.7]{dB}$ at $\unit[60]{GHz}$, while it remains negative in $\mathrm{R_2}$, between $\unit[-1.5]{dB}$ and $\unit[-0.4]{dB}$. The upper tail of the \ac{rmsds} depends on the region. In $\mathrm{S_6}$, the $\nth{95}$ percentile in $\mathrm{R_1}$ grows from $\unit[259.1]{ns}$ at $\unit[3.5]{GHz}$ to $\unit[297.8]{ns}$ at $\unit[60]{GHz}$, whereas it changes by less than $7\%$ map-wide and in $\mathrm{R_2}$ and $\mathrm{R_3}$.

\begin{figure*}[!t]
    \centering
    % --- Row 1: 3.5 GHz ---
    \subfloat[\hspace*{-11mm}]{\label{fig:capacity_3p5_r1}%
        \includegraphics[height=4.5cm]{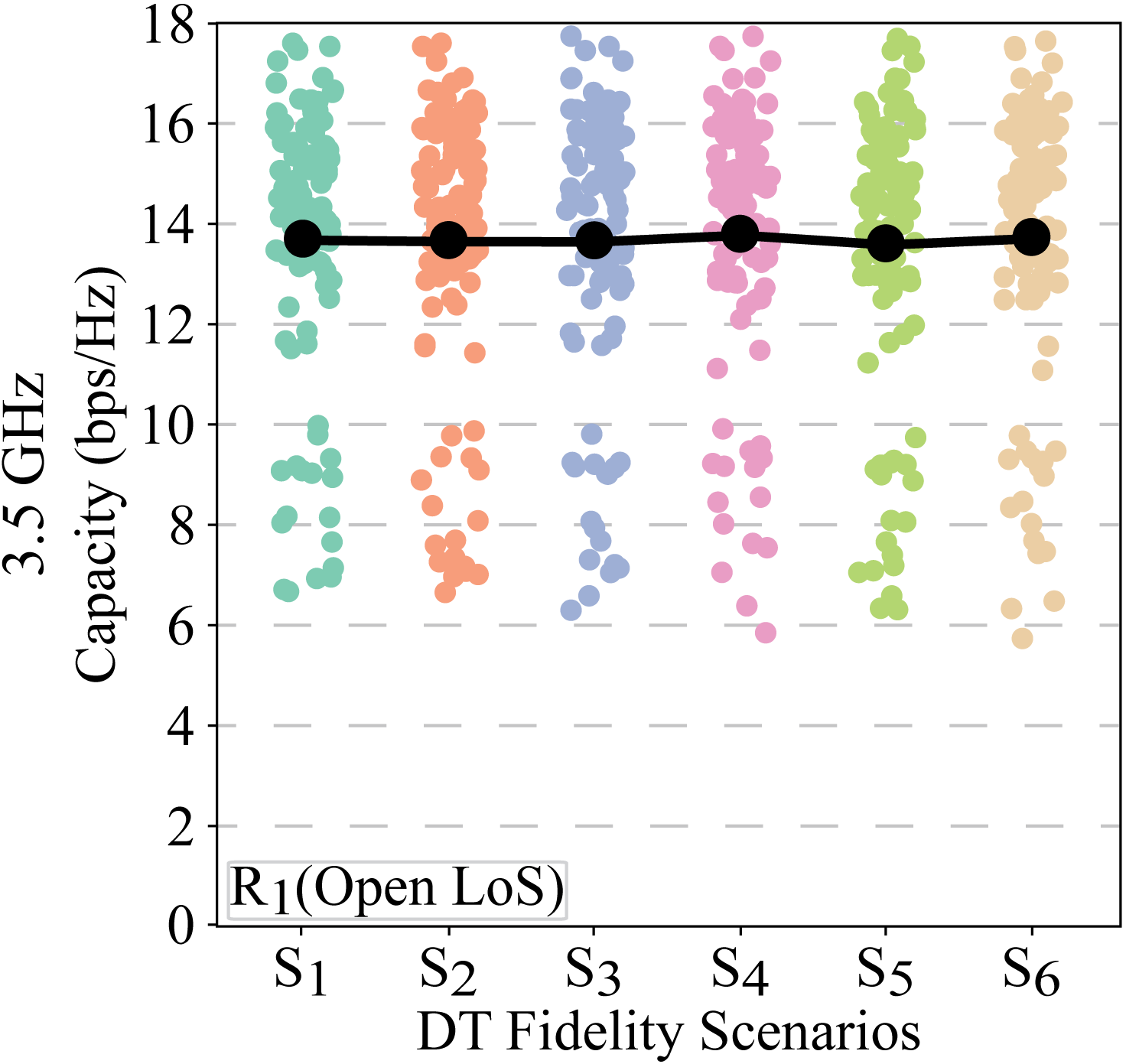}%
    }\hspace{-5mm}%
    \subfloat[\hspace*{-11mm}]{\label{fig:capacity_3p5_r2}%
        \includegraphics[height=4.5cm]{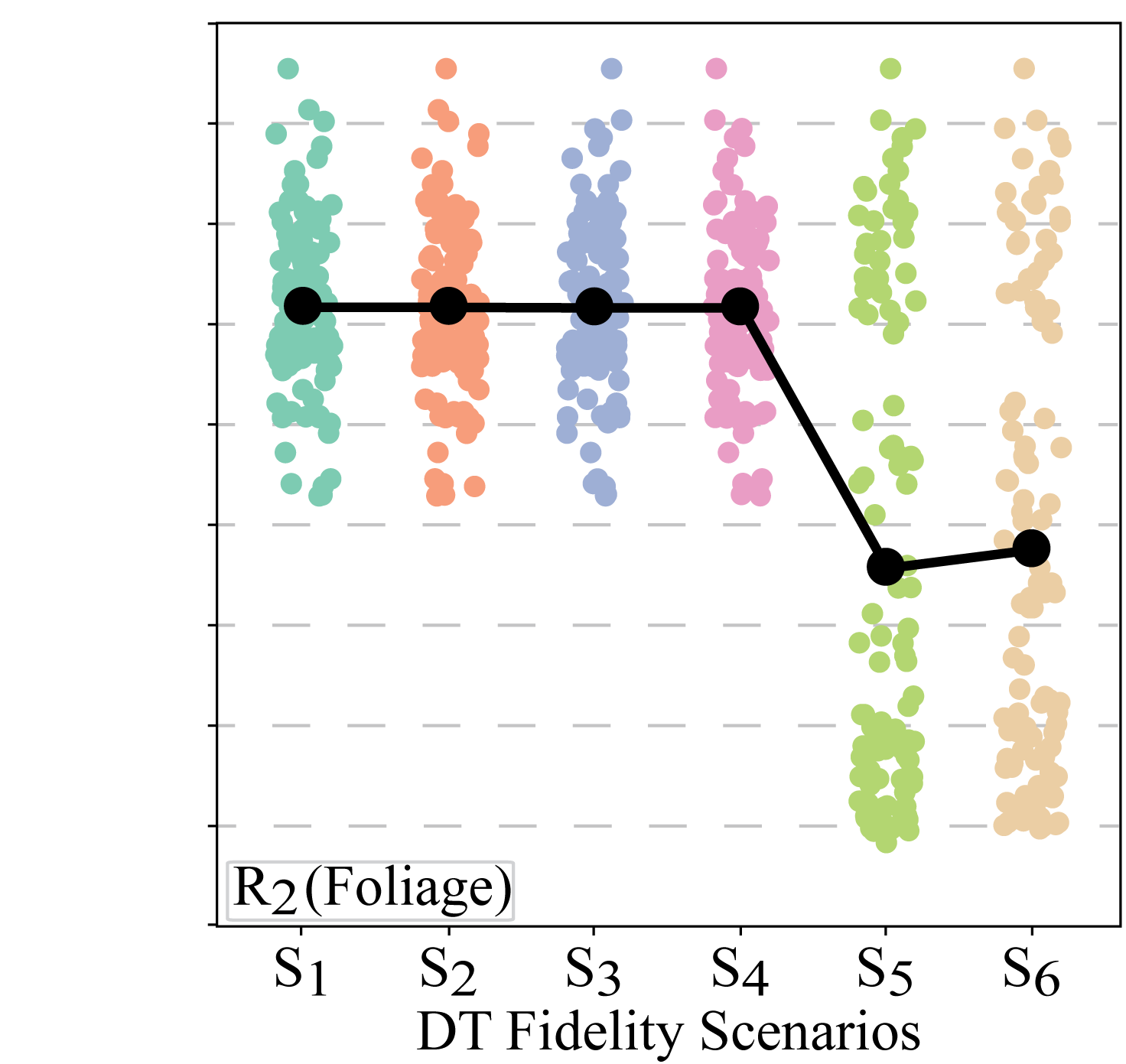}%
    }\hspace{-5mm}%
    \subfloat[\hspace*{-11mm}]{\label{fig:capacity_3p5_r3}%
        \includegraphics[height=4.5cm]{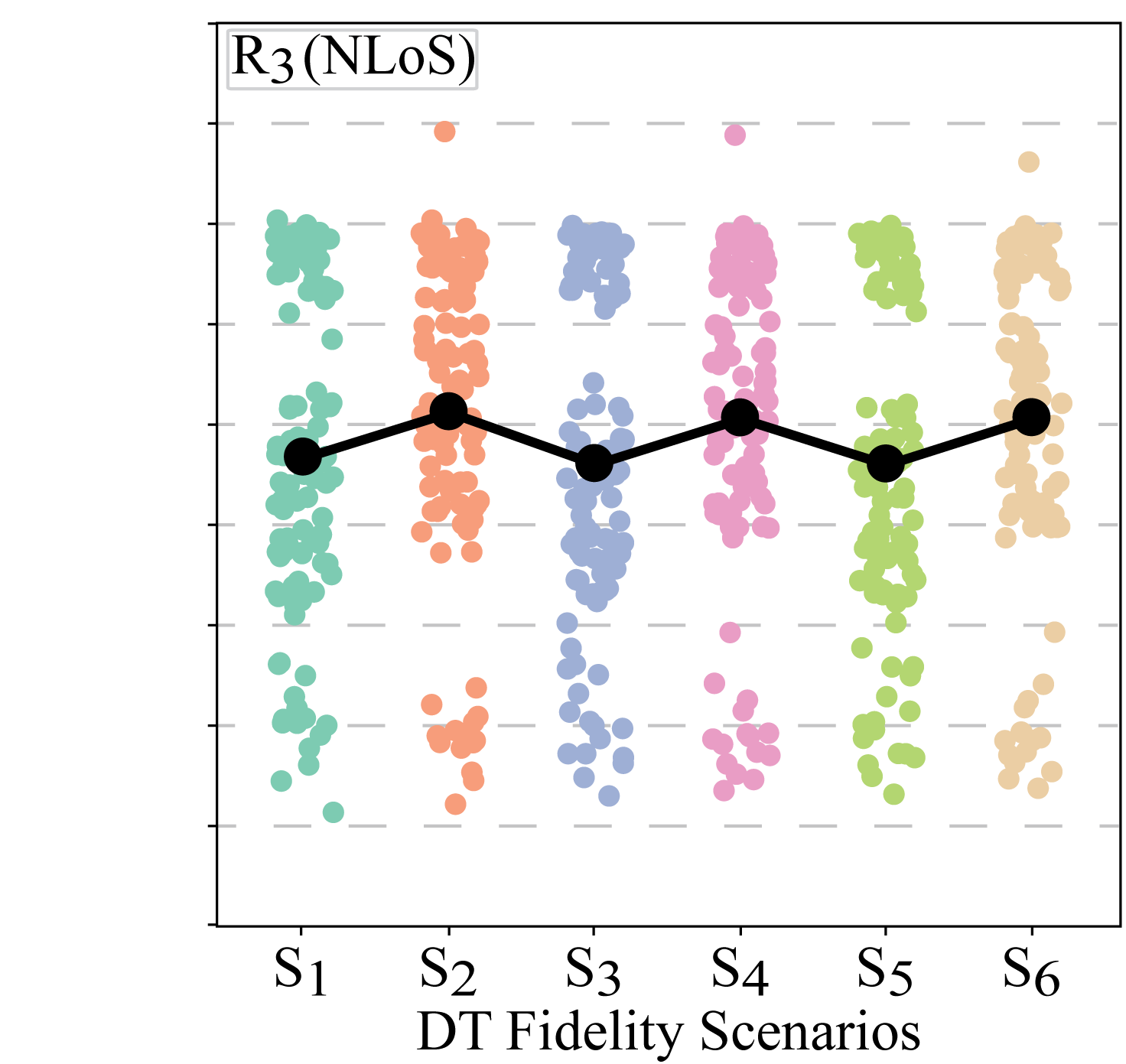}%
    }\hspace{-5mm}%
    \subfloat[\hspace*{-11mm}]{\label{fig:capacity_3p5_mapwide}%
        \includegraphics[height=4.5cm]{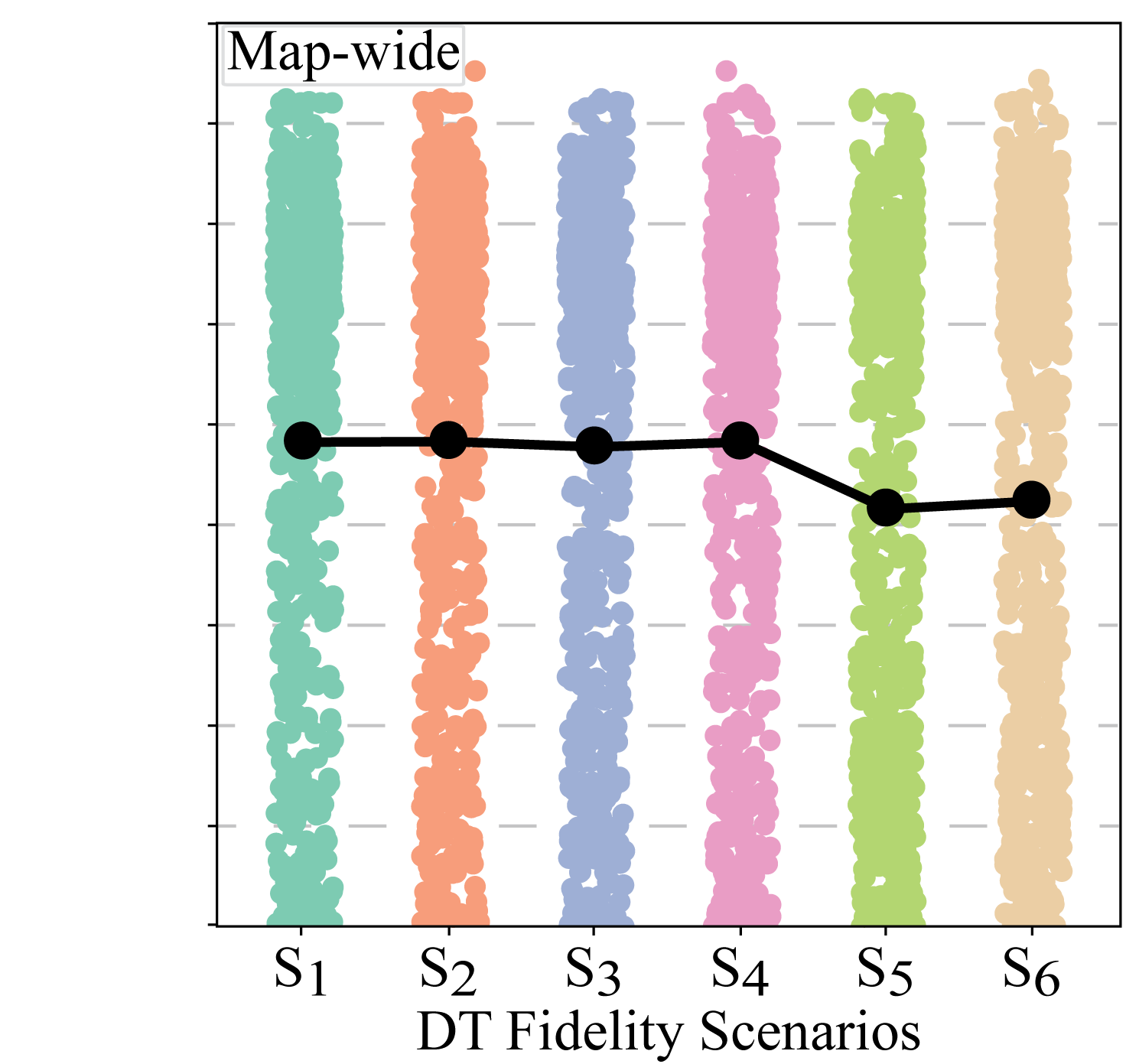}%
    } \\ \vspace{-3.5mm}%
    
    % --- Row 2: 60 GHz ---
    \hspace{0mm}% <--- ADJUST THIS SPACE to align bottom-left with top-left
    \subfloat[\hspace*{-11mm}]{\label{fig:capacity_60_r1}%
        \includegraphics[height=4.5cm]{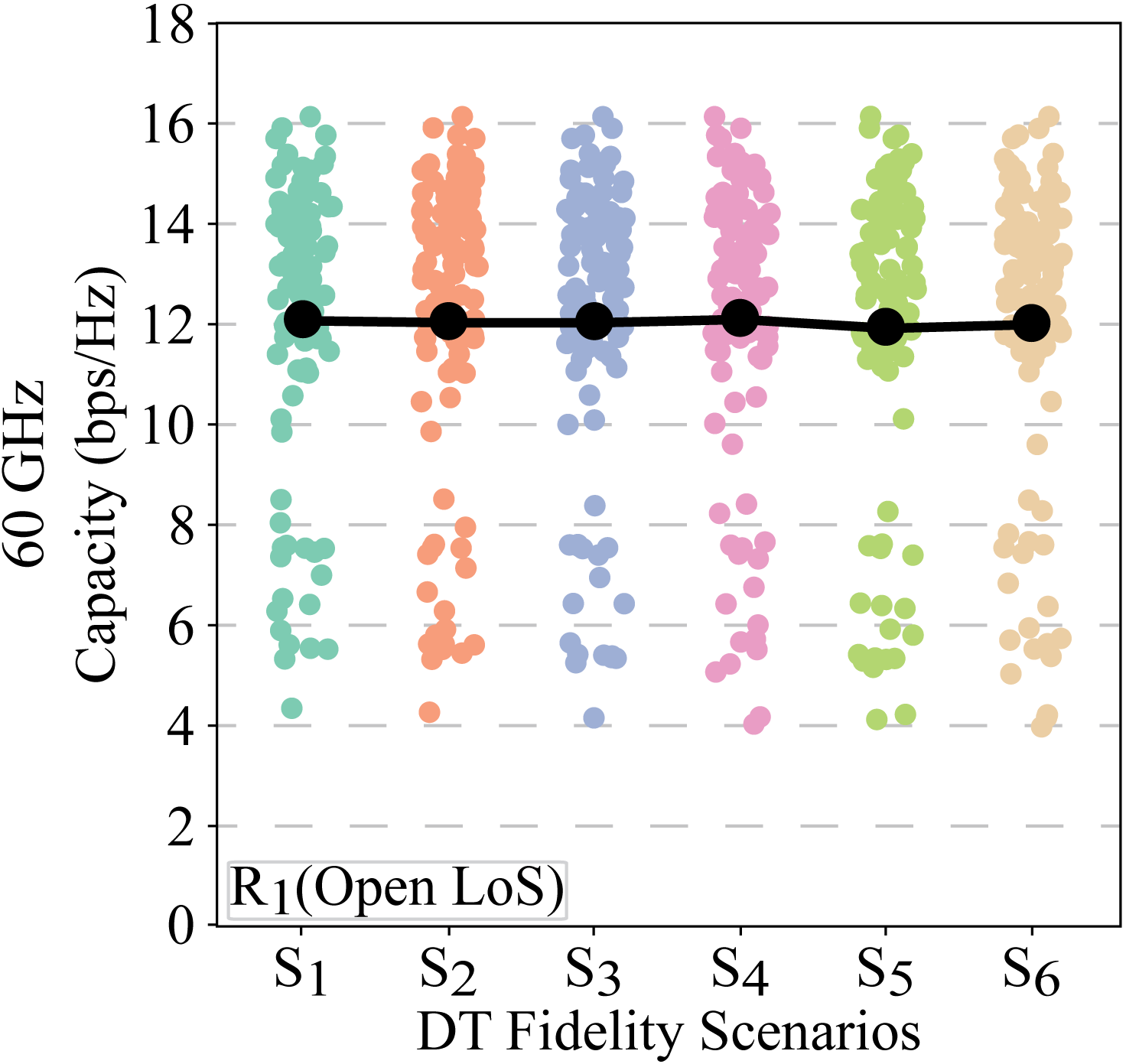}%
    }\hspace{-5mm}%
    \subfloat[\hspace*{-11mm}]{\label{fig:capacity_60_r2}%
        \includegraphics[height=4.5cm]{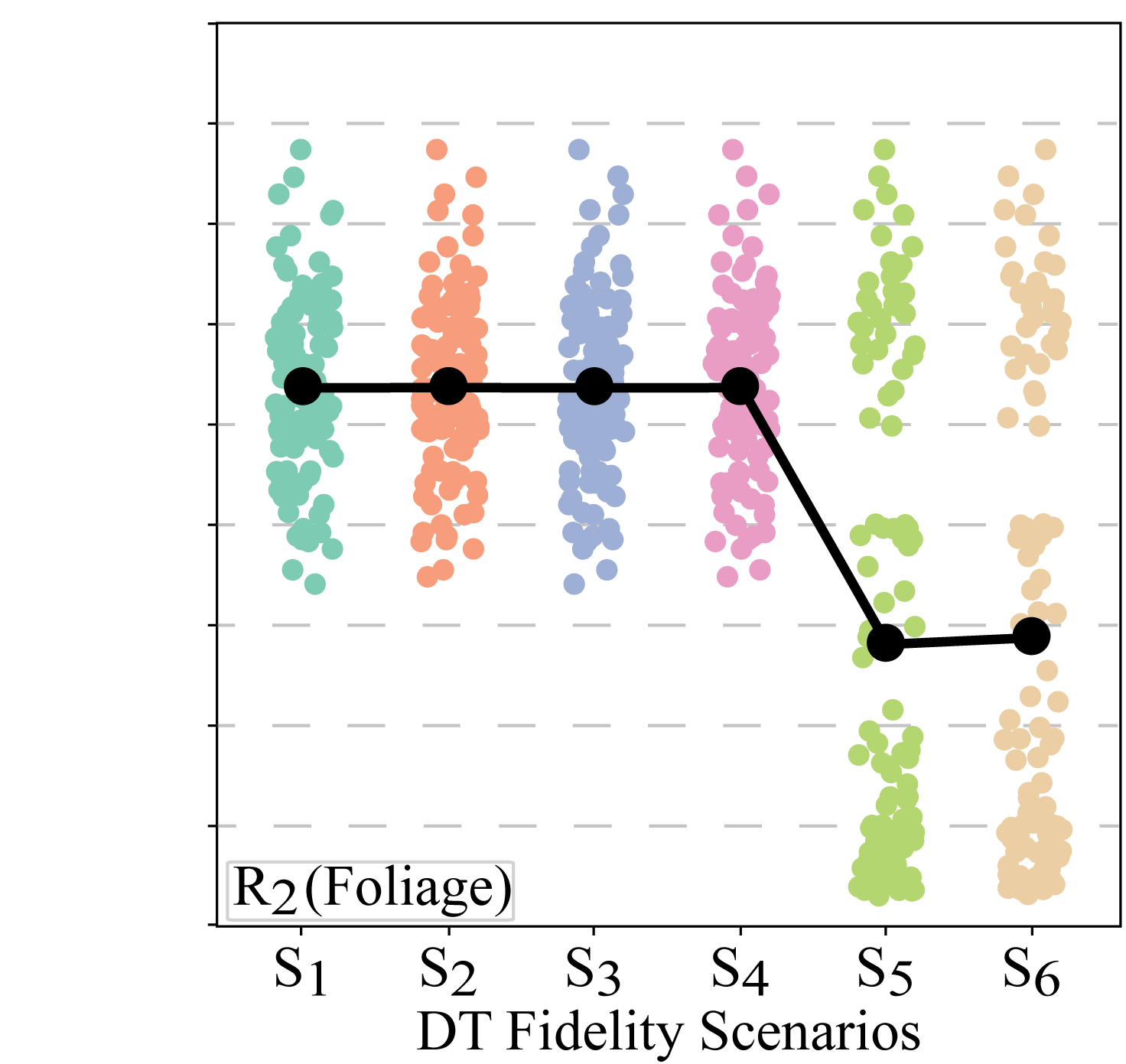}%
    }\hspace{-5mm}%
    \subfloat[\hspace*{-11mm}]{\label{fig:capacity_60_r3}%
        \includegraphics[height=4.5cm]{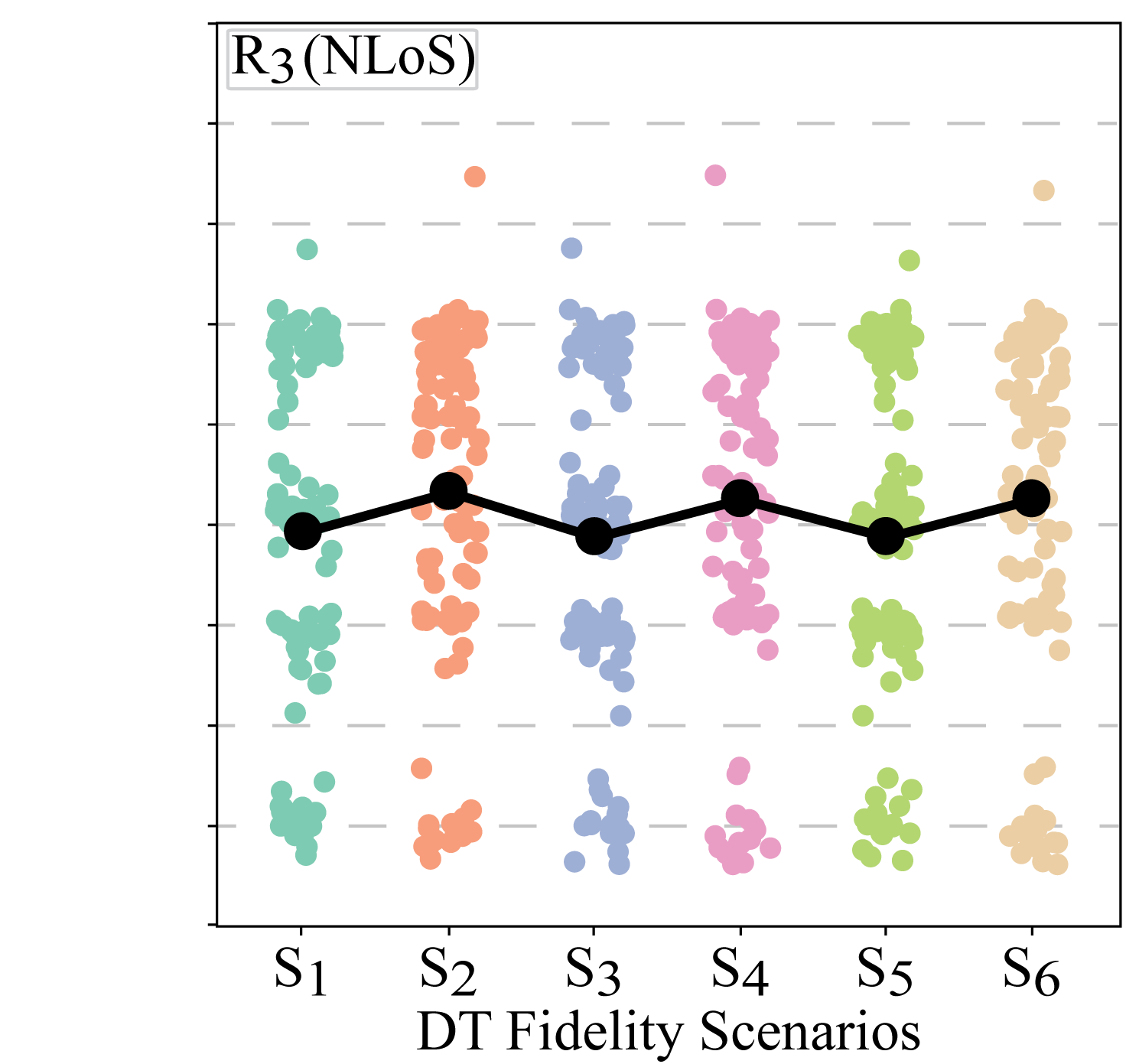}%
    }\hspace{-5mm}%
    \subfloat[\hspace*{-11mm}]{\label{fig:capacity_60_mapwide}%
        \includegraphics[height=4.5cm]{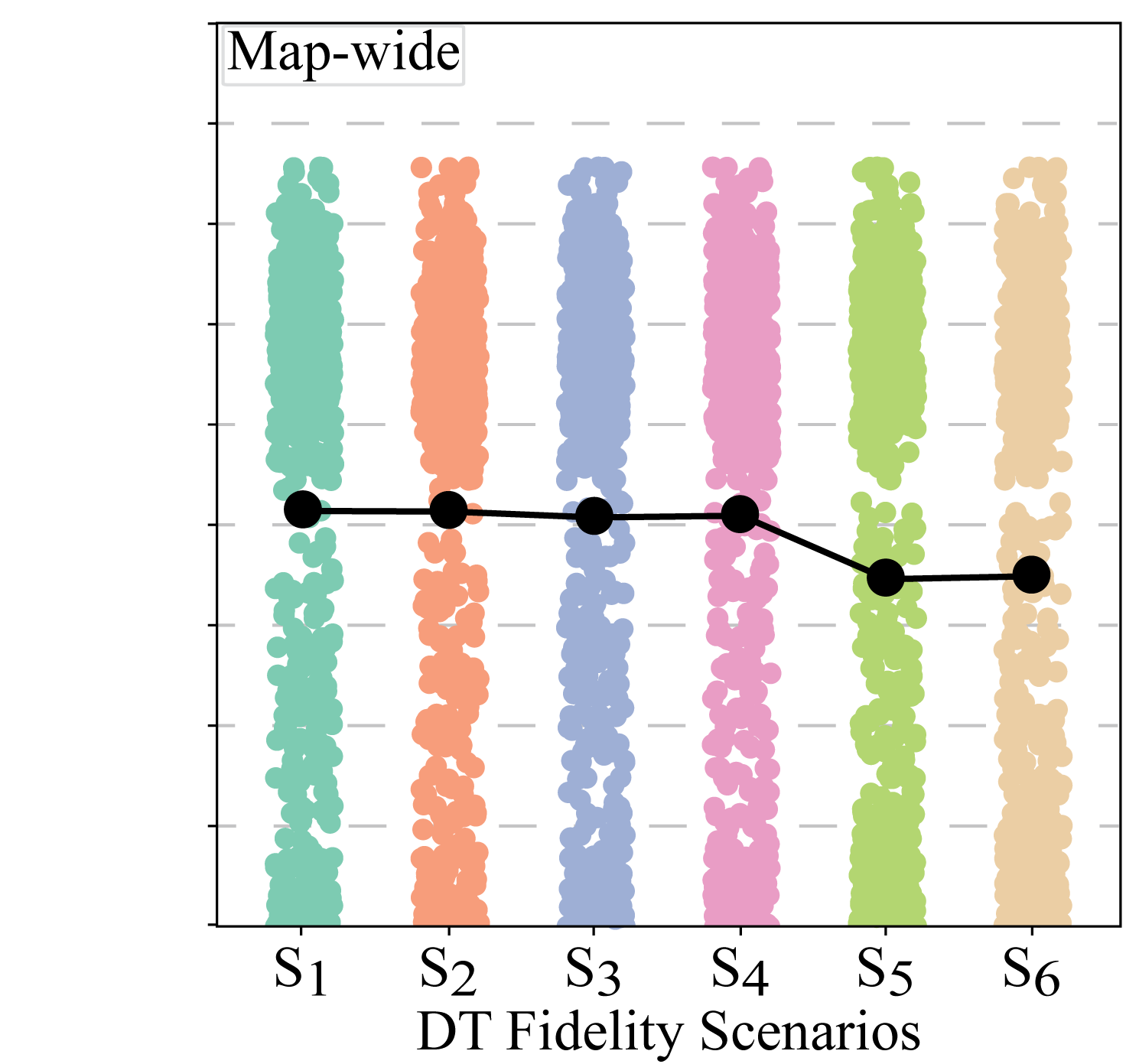}%
    }%
    \caption{Distributions of the SISO link capacity across the six \ac{dt} fidelity scenarios at $\unit[3.5]{GHz}$ for (a) $\mathrm{R_1}$, (b) $\mathrm{R_2}$, (c) $\mathrm{R_3}$, (d) map-wide and at $\unit[60]{GHz}$ for (e) $\mathrm{R_1}$, (f) $\mathrm{R_2}$, (g) $\mathrm{R_3}$, (h) map-wide. Colored scatter points represent individual per-link wideband capacity values, while the solid black lines and markers indicate the mean capacity values.}
    \label{fig:capacity_violin}
\end{figure*}

\subsection{Angular Dispersion} \label{sec:res_angular_dispersion}

To evaluate how \ac{dt} fidelity affects the physical redistribution of transmitted energy across the angular domain, we analyze the \ac{aod} \ac{rmsas}. Fig.~\ref{fig:rms_as} demonstrates the \ac{rmsas} distributions at the $\unit[3.5]{GHz}$ and $\unit[60]{GHz}$ boundaries, and the trends at $\unit[13]{GHz}$ and $\unit[28]{GHz}$ are consistent with them.

Map-wide, the mean \ac{rmsas} decreases slightly when non-building objects are added and increases with every material refinement and with foliage. At $\unit[3.5]{GHz}$, it changes from $16.0^{\circ}$ in $\mathrm{S_1}$ to $15.5^{\circ}$ in $\mathrm{S_3}$ and reaches $24.5^{\circ}$ in $\mathrm{S_6}$ ($d=0.45$ for $\mathrm{S_1}\to\mathrm{S_6}$). As in the delay domain, the regions reveal the effects underlying this aggregate trend.

Foliage dominates the angular spread in $\mathrm{R_2}$. Without foliage ($\mathrm{S_1}$ to $\mathrm{S_4}$), the mean \ac{rmsas} at $\unit[3.5]{GHz}$ is at most $11.3^{\circ}$ (in $\mathrm{S_4}$), and it falls to $5.6^{\circ}$ in $\mathrm{S_3}$ at $\unit[60]{GHz}$. Adding the foliage ($\mathrm{S_3}\to\mathrm{S_5}$) raises it to $37.3^{\circ}$ at $\unit[3.5]{GHz}$ and $34.1^{\circ}$ at $\unit[60]{GHz}$, with $d=1.43$ to $1.44$ in every band, and the $\nth{95}$ percentile reaches $90.5^{\circ}$ at $\unit[3.5]{GHz}$. A \ac{dt} without foliage thus substantially underestimates the angular spread in this region. The \ac{hf} materials also widen the spread without foliage, but this effect weakens with frequency, from $d=0.54$ at $\unit[3.5]{GHz}$ to $d=0.26$ at $\unit[60]{GHz}$ for $\mathrm{S_1}\to\mathrm{S_2}$, and it vanishes once foliage is present ($\mathrm{S_5}\to\mathrm{S_6}$, $d \leq 0.09$). In $\mathrm{S_6}$, the mean \ac{rmsas} decreases only slightly with frequency, from $38.0^{\circ}$ at $\unit[3.5]{GHz}$ to $36.7^{\circ}$ at $\unit[60]{GHz}$.

In $\mathrm{R_1}$, where the \ac{los} path is unobstructed, the mean \ac{rmsas} remains between $10.6^{\circ}$ and $15.8^{\circ}$ in all configurations. The street-level objects themselves leave it nearly unchanged ($\mathrm{S_1}\to\mathrm{S_3}$, $d \leq 0.05$), whereas the \ac{hf} material assignments widen it. At $\unit[3.5]{GHz}$, the mean \ac{rmsas} increases from $12.3^{\circ}$ to $15.6^{\circ}$ for $\mathrm{S_3}\to\mathrm{S_4}$ ($d=0.27$) and from $13.3^{\circ}$ to $15.8^{\circ}$ for $\mathrm{S_5}\to\mathrm{S_6}$ ($d=0.20$). Both effects weaken with frequency, to $d=0.18$ and $d=0.08$ at $\unit[60]{GHz}$, respectively.

In the reflection-dominated $\mathrm{R_3}$, the angular spread instead decreases with fidelity, although it remains between $4.9^{\circ}$ and $7.8^{\circ}$ in all configurations. At $\unit[3.5]{GHz}$, the mean \ac{rmsas} of $7.8^{\circ}$ in $\mathrm{S_1}$ decreases to $6.4^{\circ}$ with the \ac{hf} building materials ($\mathrm{S_1}\to\mathrm{S_2}$, $d=-0.23$) and to $5.5^{\circ}$ with the street-level objects ($\mathrm{S_1}\to\mathrm{S_3}$, $d=-0.44$). Only the latter effect persists at higher bands ($d=-0.35$ at $\unit[60]{GHz}$), whereas the material effect becomes negligible above $\unit[3.5]{GHz}$ ($|d| \leq 0.10$), and the foliage slightly widens the spread ($\mathrm{S_3}\to\mathrm{S_5}$, $d=0.13$ at $\unit[3.5]{GHz}$).
 
\subsection{Dominant-Path Phase Deviation} \label{sec:res_dom_p_phase}

We analyze the dominant-path phase deviation $|\Delta\vartheta_{\mathrm{dom}}|$ to evaluate how \ac{dt} approximations distort the phase of the channel. Fig.~\ref{fig:dom_path_cdf} shows its \ac{cdf} relative to $\mathrm{S_6}$ for the full fidelity gap ($\mathrm{S_1}\to\mathrm{S_6}$), the foliage ($\mathrm{S_4}\to\mathrm{S_6}$), and the \ac{hf} materials ($\mathrm{S_5}\to\mathrm{S_6}$). Each curve thus shows the phase error caused by the corresponding simplification. Since the phase excludes the propagation term, a dominant \ac{los} path has zero deviation in both scenarios, which explains the large shares of links at $0^{\circ}$. Accordingly, in the open \ac{los} region $\mathrm{R_1}$, all three simplifications leave the dominant-path phase nearly unchanged. For $\mathrm{S_1}\to\mathrm{S_6}$, about $87\%$ of the links show no deviation, and at least $92.2\%$ remain within $30^{\circ}$ in every band.

In $\mathrm{R_2}$, the phase error is caused almost entirely by the missing foliage. The $\mathrm{S_1}\to\mathrm{S_6}$ and $\mathrm{S_4}\to\mathrm{S_6}$ curves are identical, and at $\unit[3.5]{GHz}$ only $38.7\%$ of the links remain within $30^{\circ}$. These deviations arise because the foliage replaces the dominant \ac{los} path with a reflected, diffracted, or scattered path in $71.2\%$ of the links, so the compared dominant paths are physically different. The concrete assignment of $\mathrm{S_5}$ causes a much smaller error, as $\mathrm{S_5}\to\mathrm{S_6}$ keeps $73.9\%$ of the links within $30^{\circ}$ at $\unit[3.5]{GHz}$. Most of the remaining material-induced deviation occurs in links whose dominant path is scattered in either scenario. Without these links, the share within $30^{\circ}$ rises to $96.9\%$.

\begin{figure*}[!t]
    \centering

    \includegraphics[width=0.6\textwidth]{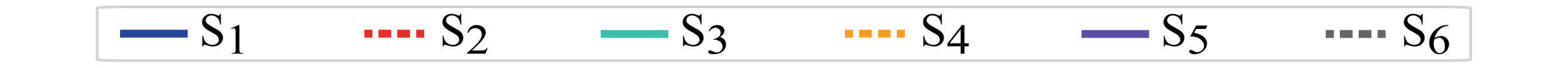}\\[-3mm]
    
    % --- Row 1: 3.5 GHz ---
    \subfloat[\hspace*{-11mm}]{\label{fig:doppler_3p5_r1}%
        \includegraphics[height=4.2cm]{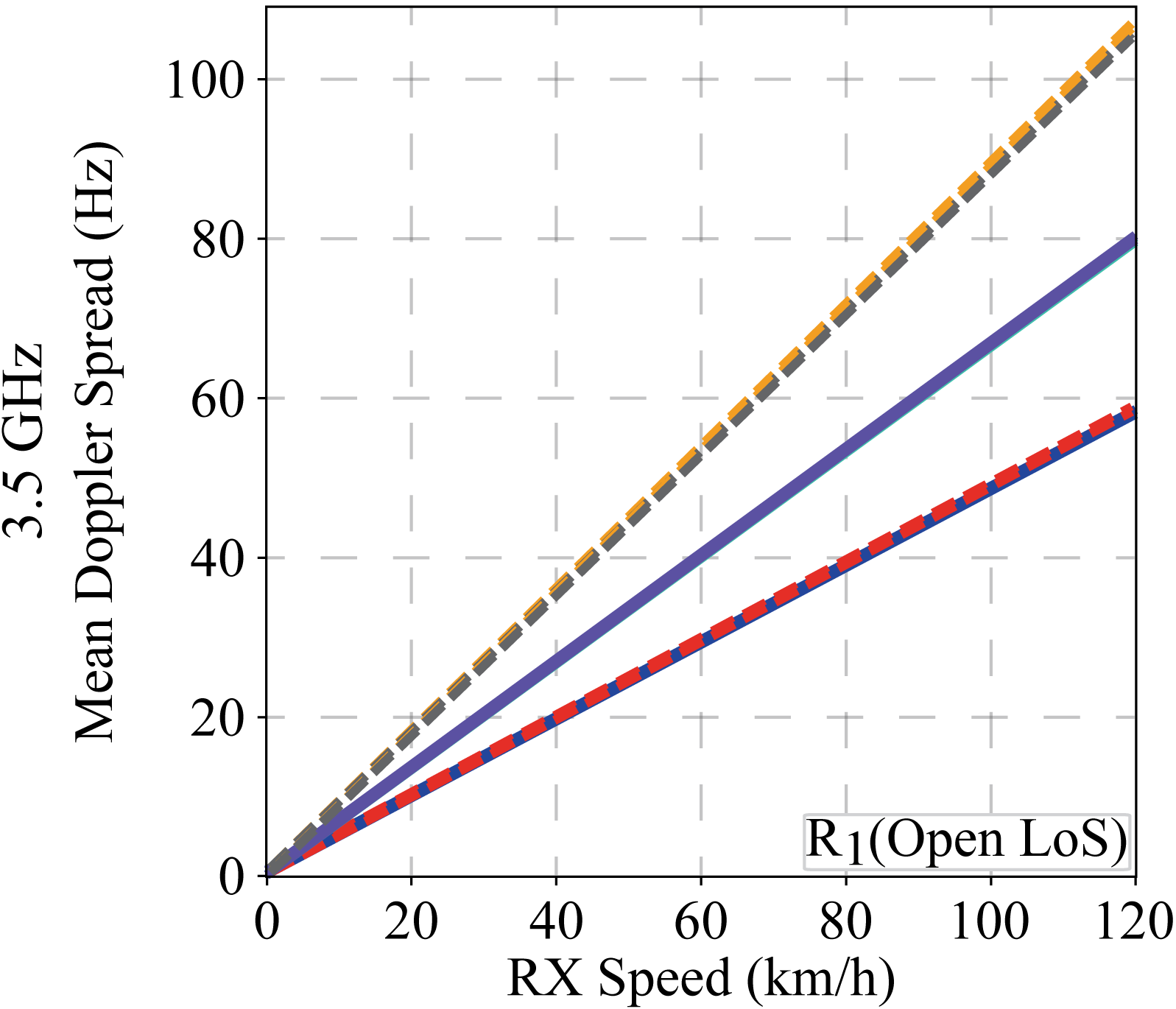}%
    }\hspace{-6mm}%
    \subfloat[\hspace*{-11mm}]{\label{fig:doppler_3p5_r2}%
        \includegraphics[height=4.2cm]{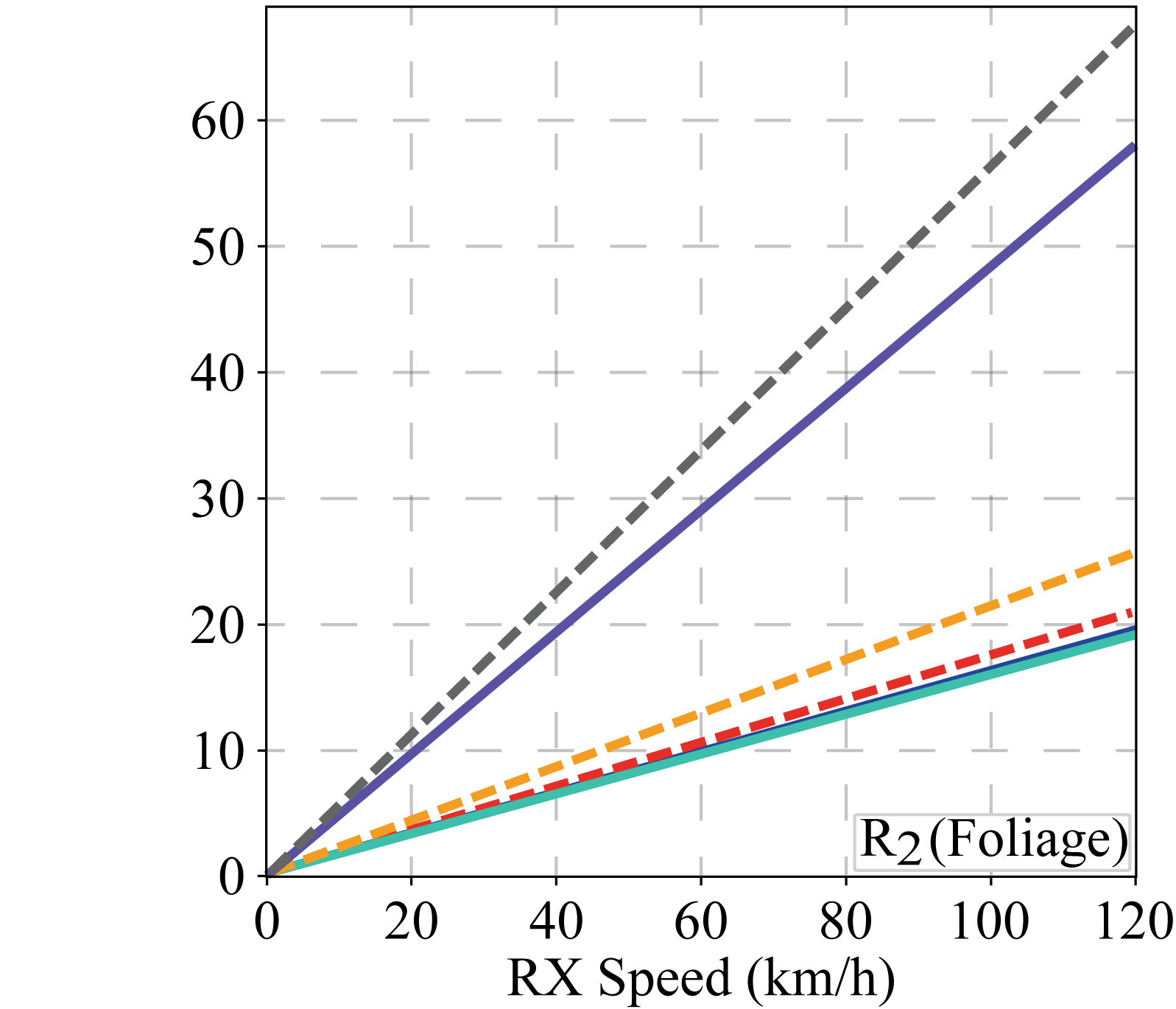}%
    }\hspace{-6mm}%
    \subfloat[\hspace*{-11mm}]{\label{fig:doppler_3p5_r3}%
        \includegraphics[height=4.2cm]{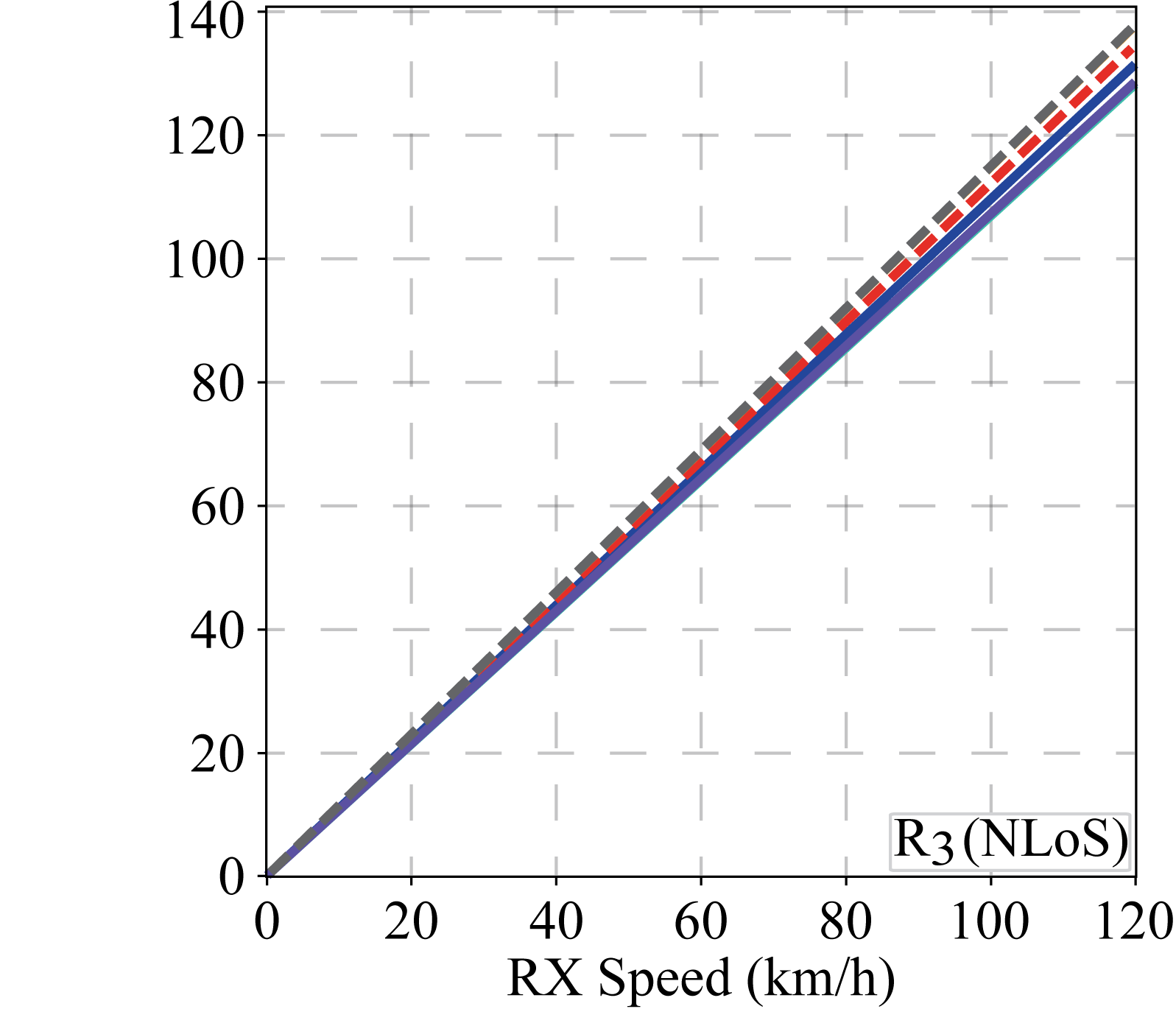}%
    }\hspace{-6mm}%
    \subfloat[\hspace*{-11mm}]{\label{fig:doppler_3p5_mapwide}%
        \includegraphics[height=4.2cm]{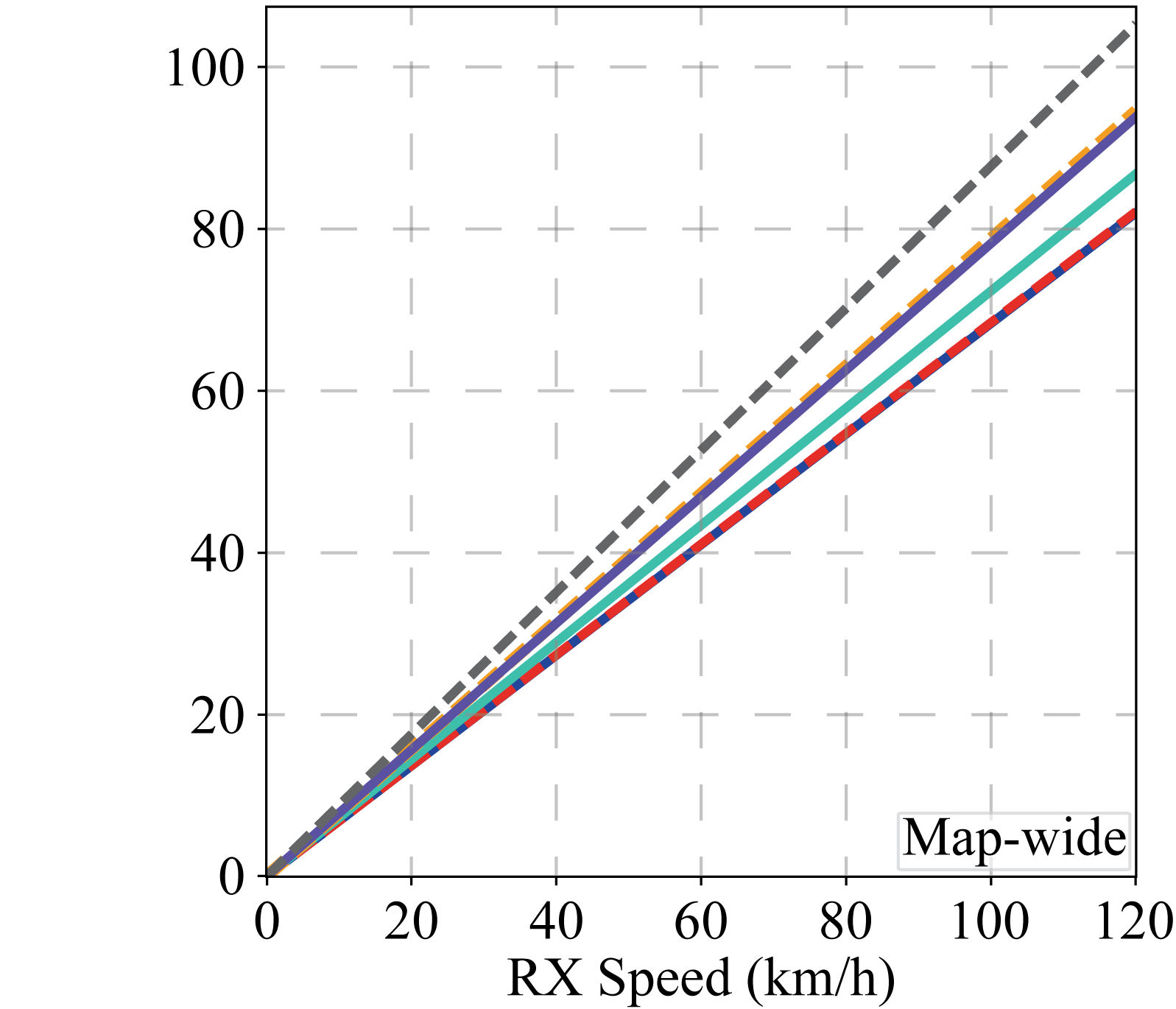}%
    } \\ \vspace{-3.5mm}%
    
    % --- Row 2: 60 GHz ---
    \hspace{0mm}% <--- ADJUST THIS SPACE to align bottom-left with top-left
    \subfloat[\hspace*{-11mm}]{\label{fig:doppler_60_r1}%
        \includegraphics[height=4.2cm]{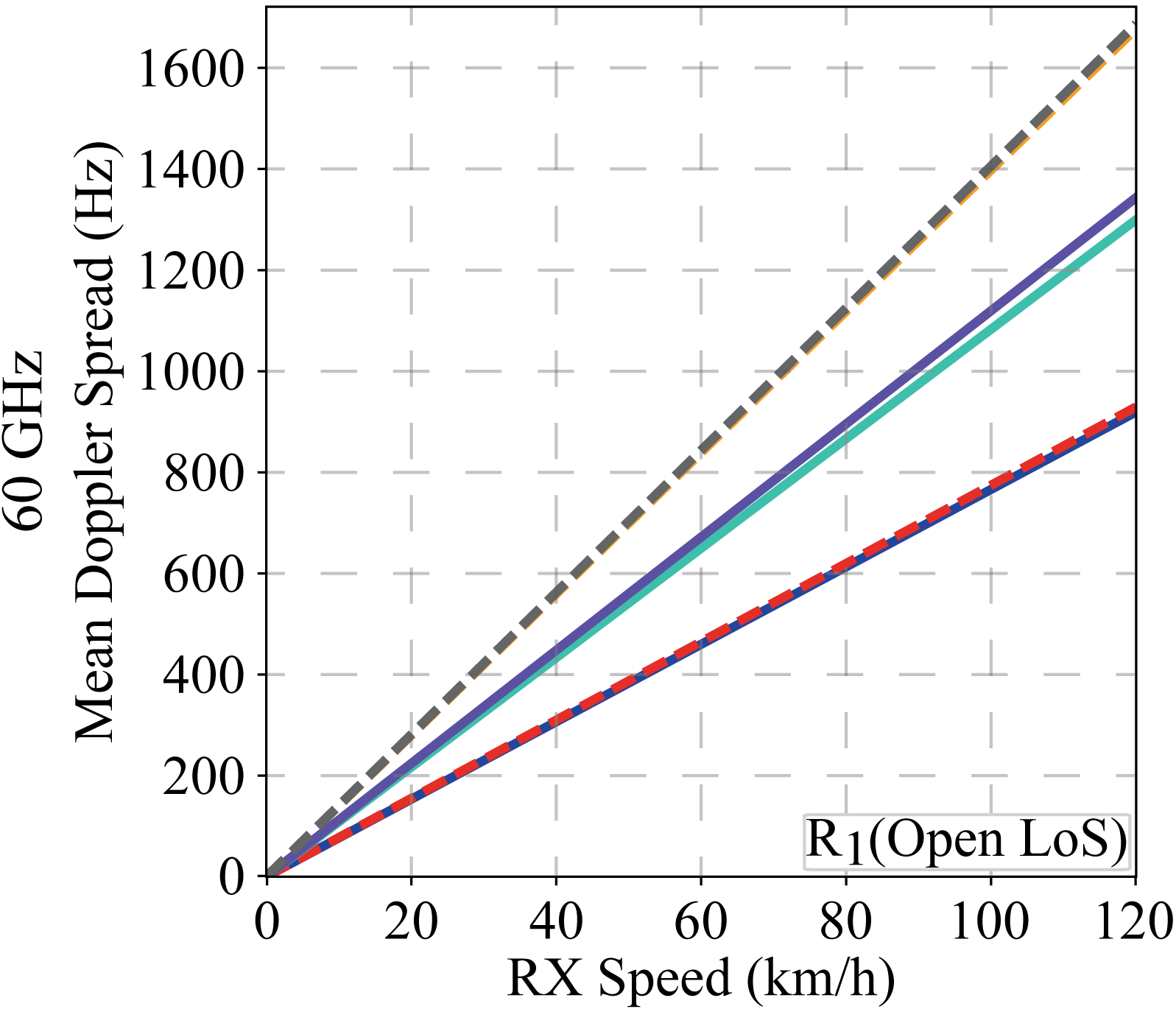}%
    }\hspace{-6mm}%
    \subfloat[\hspace*{-11mm}]{\label{fig:doppler_60_r2}%
        \includegraphics[height=4.2cm]{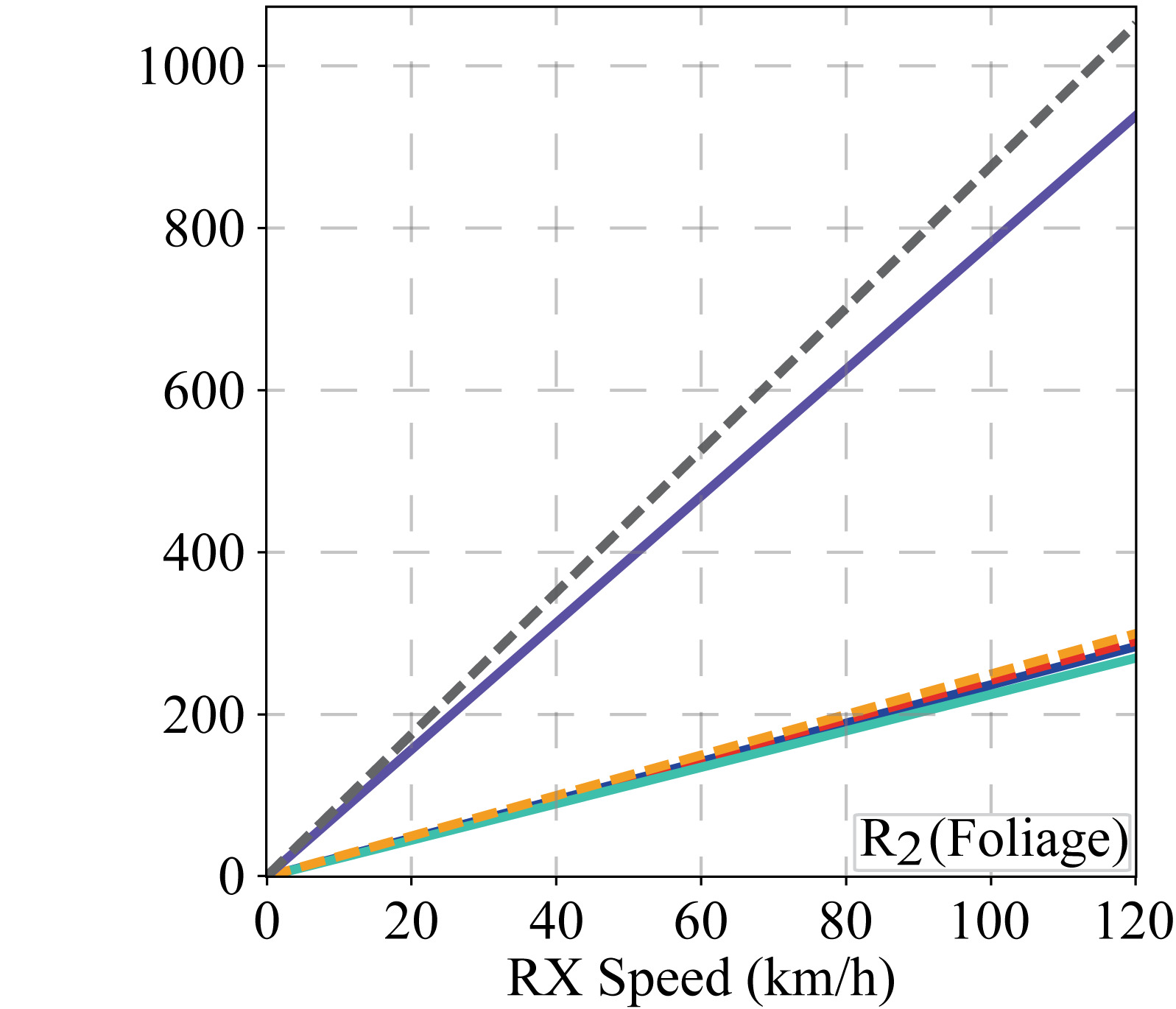}%
    }\hspace{-6mm}%
    \subfloat[\hspace*{-11mm}]{\label{fig:doppler_60_r3}%
        \includegraphics[height=4.2cm]{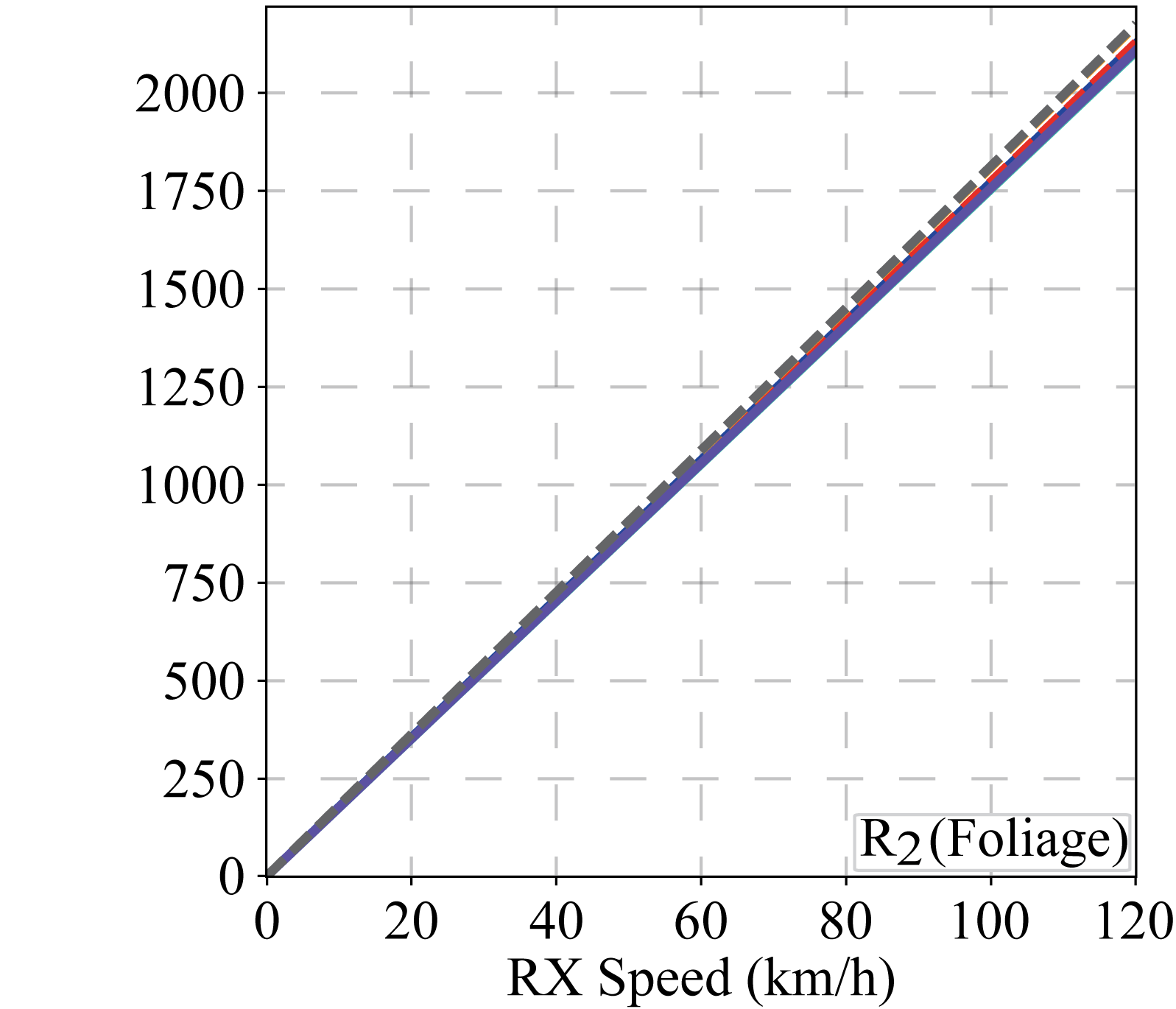}%
    }\hspace{-6mm}%
    \subfloat[\hspace*{-11mm}]{\label{fig:doppler_60_mapwide}%
        \includegraphics[height=4.2cm]{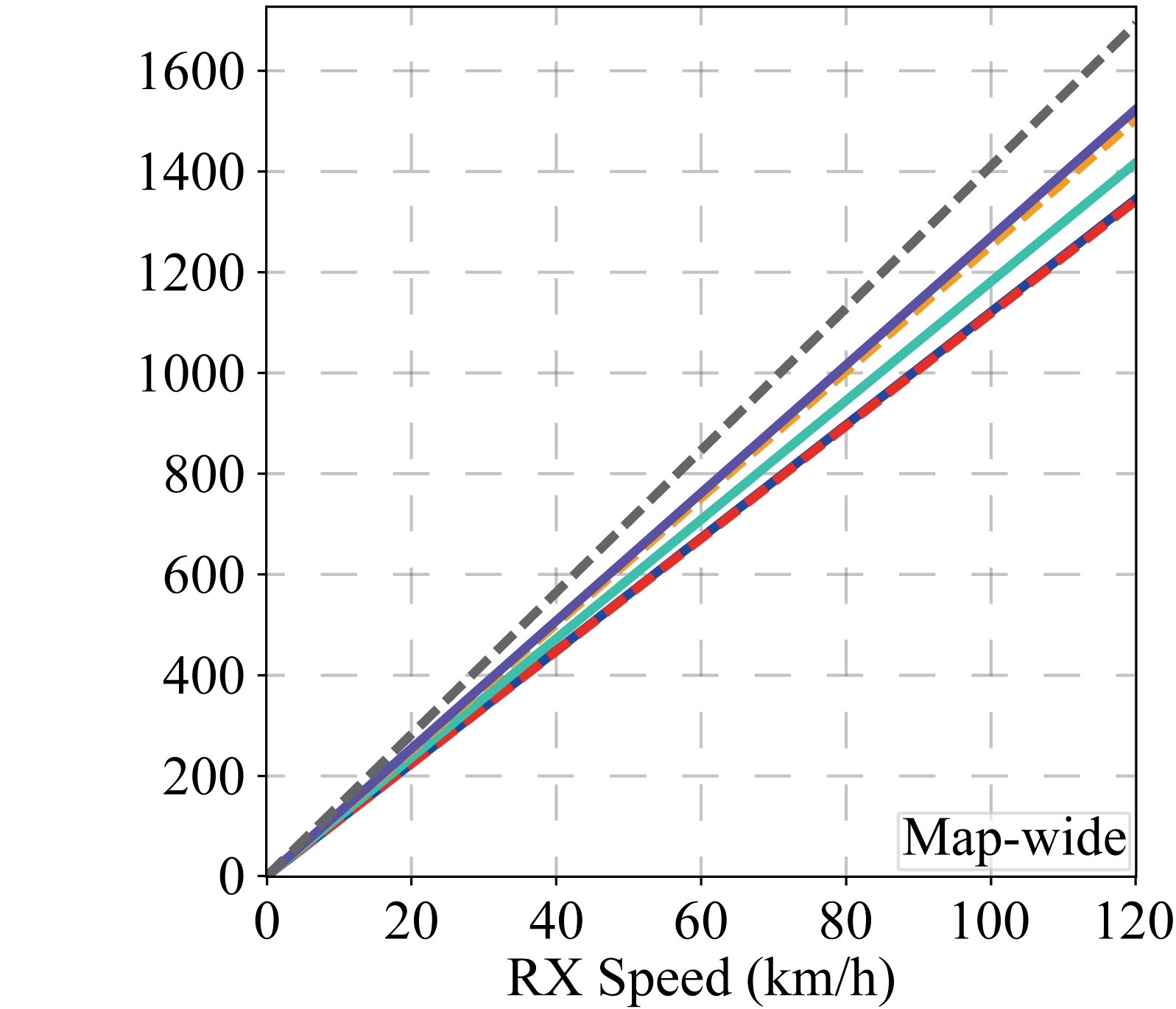}%
    }%
    \caption{Mean RMS Doppler spread versus \ac{rx} speed across the six \ac{dt} fidelity scenarios at $\unit[3.5]{GHz}$ for (a) $\mathrm{R_1}$, (b) $\mathrm{R_2}$, (c) $\mathrm{R_3}$, (d) map-wide and at $\unit[60]{GHz}$ for (e) $\mathrm{R_1}$, (f) $\mathrm{R_2}$, (g) $\mathrm{R_3}$, (h) map-wide.}
    \label{fig:doppler}
\end{figure*}

In the \ac{nlos} region $\mathrm{R_3}$, the materials govern the phase error instead. The foliage changes the dominant-path phase by less than $0.5^{\circ}$ in all links at $\unit[3.5]{GHz}$ and $\unit[13]{GHz}$ and in $98.1\%$ of the links at $\unit[28]{GHz}$ and $\unit[60]{GHz}$, whereas the $\mathrm{S_5}\to\mathrm{S_6}$ curve nearly coincides with the full $\mathrm{S_1}\to\mathrm{S_6}$ curve in every band. Within $30^{\circ}$, the material error retains $81.7\%$ of the links at $\unit[3.5]{GHz}$ and $91.3\%$ at $\unit[60]{GHz}$, with a median deviation below $2.3^{\circ}$, as the concrete assignment changes the reflection coefficients of the dominant reflected paths.

Map-wide, both simplifications contribute similarly. At $\unit[3.5]{GHz}$, the foliage and the materials individually keep $83.8\%$ and $84.0\%$ of the links within $30^{\circ}$, respectively, compared with $76.2\%$ for the full fidelity gap, and these shares increase to $86.5\%$, $89.3\%$, and $81.0\%$ at $\unit[60]{GHz}$. Accurate dominant-path phases therefore require both the foliage geometry and the material assignment.

\subsection{SISO Link Capacity} 
\label{sec:res_cap}

Fig.~\ref{fig:capacity_violin} depicts the capacity distributions across \ac{dt} fidelity scenarios. Map-wide, adding the foliage ($\mathrm{S_3}\to\mathrm{S_5}$) reduces the mean capacity by $12.9\%$ at $\unit[3.5]{GHz}$ and by $15.1\%$ at $\unit[60]{GHz}$, while the street-level objects and the material refinements change it by less than $2\%$. Although the foliage effect is consistent across bands, its effect size remains small ($d=-0.24$ to $-0.25$), as many links are not blocked by vegetation.

In $\mathrm{R_2}$, the scenarios without foliage ($\mathrm{S_1}$ to $\mathrm{S_4}$) retain the unobstructed \ac{los} path and yield nearly identical capacities. Adding the foliage ($\mathrm{S_3}\to\mathrm{S_5}$) reduces the mean capacity by $42.1\%$ at $\unit[3.5]{GHz}$, and this reduction grows with frequency to $47.6\%$ at $\unit[60]{GHz}$, with $|d| \geq 1.35$ in every band. Assigning the \ac{hf} materials to the full scene ($\mathrm{S_5}\to\mathrm{S_6}$), which refines the materials of the buildings, street-level objects, and foliage together, increases the mean capacity by only $5.2\%$ at $\unit[3.5]{GHz}$ and $2.4\%$ at $\unit[60]{GHz}$. Relative to the reference, a \ac{dt} without foliage ($\mathrm{S_4}$) therefore overestimates the mean capacity and yields $1.64$ to $1.87$ times the mean capacity of $\mathrm{S_6}$, from $\unit[3.5]{GHz}$ to $\unit[60]{GHz}$. The foliage adds paths and widens the angular spread, but these additional paths are too weak to replace the blocked \ac{los} path.

In the open \ac{los} region $\mathrm{R_1}$, the capacity is nearly insensitive to fidelity. Adding the street-level objects ($\mathrm{S_1}\to\mathrm{S_3}$) changes the mean capacity by $-0.2\%$ at $\unit[3.5]{GHz}$, and the \ac{hf} materials of the buildings and street-level objects ($\mathrm{S_3}\to\mathrm{S_4}$) increase it by $1.0\%$ at $\unit[3.5]{GHz}$ and $0.5\%$ at $\unit[60]{GHz}$, with $|d| \leq 0.05$ for all steps. The street-level geometry and materials thus add paths without attenuating the dominant \ac{los} path.

In the reflection-dominated $\mathrm{R_3}$, the materials govern the capacity instead. Every material refinement ($\mathrm{S_1}\to\mathrm{S_2}$, $\mathrm{S_3}\to\mathrm{S_4}$, $\mathrm{S_5}\to\mathrm{S_6}$) increases the mean capacity by $8.0\%$ to $10.2\%$ across all bands ($d=0.20$ to $0.28$), from $9.3$ to $\unit[10.2]{bit/s/Hz}$ for $\mathrm{S_1}\to\mathrm{S_2}$ at $\unit[3.5]{GHz}$, whereas the street-level objects and the foliage change it by less than $2\%$. This is consistent with the larger \ac{efnop} of the \ac{hf} scenarios in this region (Section~\ref{sec:res_path_count}).
\begin{figure*}[!t]
    \centering
    \includegraphics[width=0.6\textwidth]{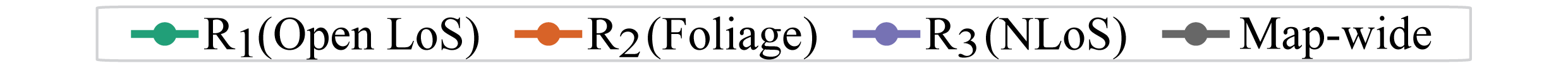}\\[-3mm]
    % --- Row 1: 3.5 GHz ---
    \subfloat[\hspace*{-8mm}]{\label{fig:crt_3p5}%
        \includegraphics[height=4.5cm]{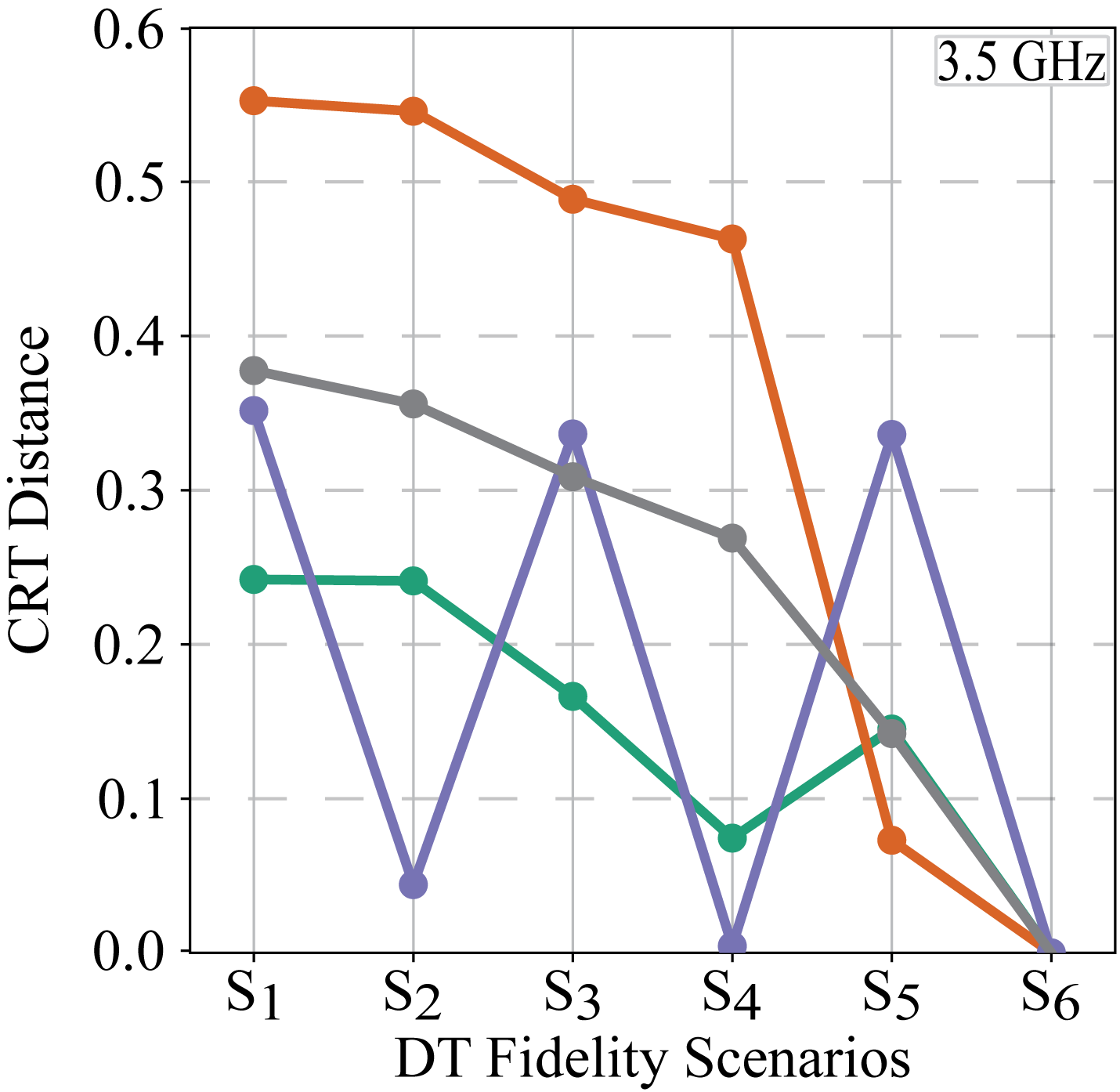}%
    }\hspace{-5mm}%
    \subfloat[\hspace*{-8mm}]{\label{fig:crt_13}%
        \includegraphics[height=4.5cm]{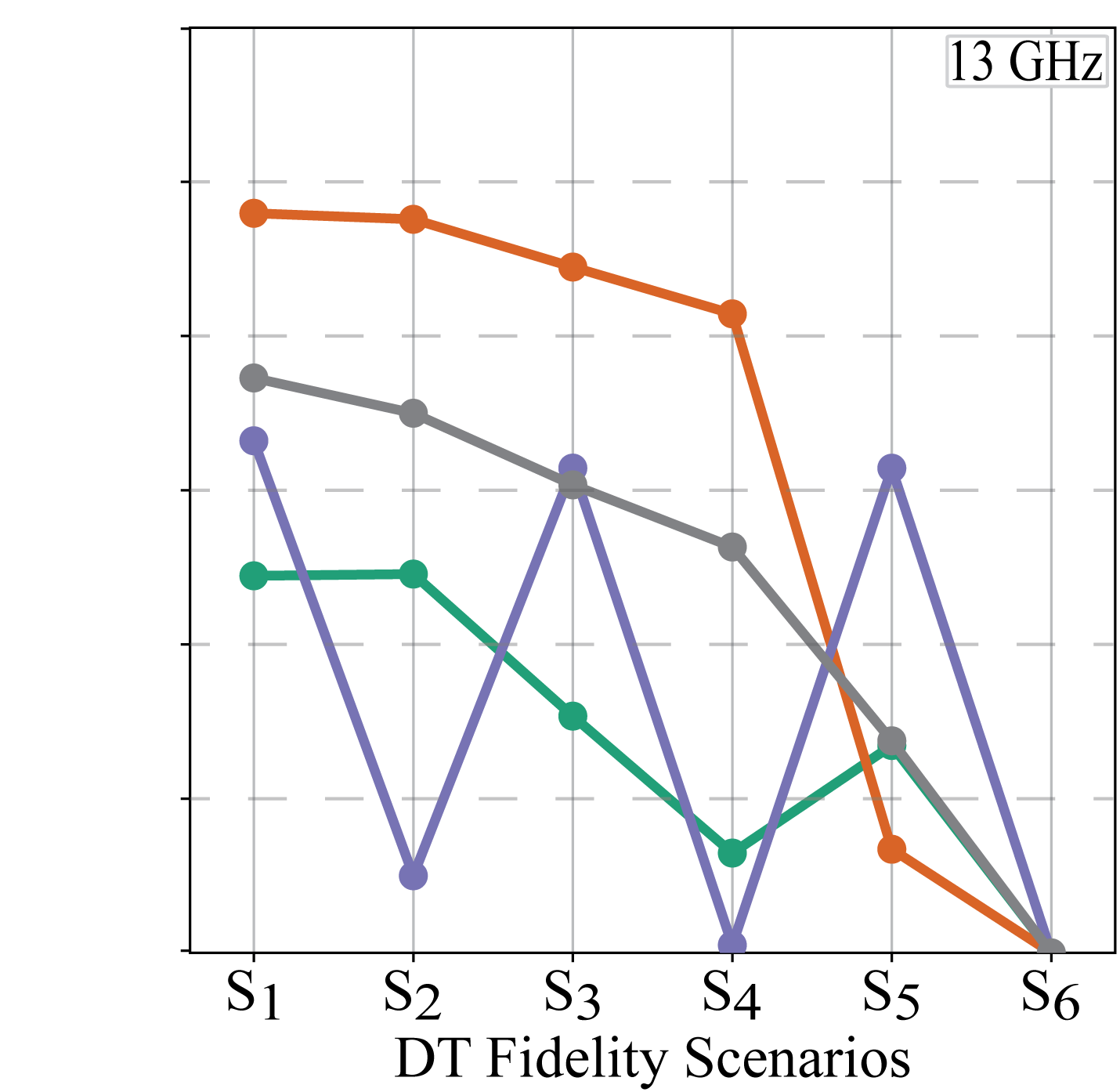}%
    }\hspace{-5mm}%
    \subfloat[\hspace*{-8mm}]{\label{fig:crt_28}%
        \includegraphics[height=4.5cm]{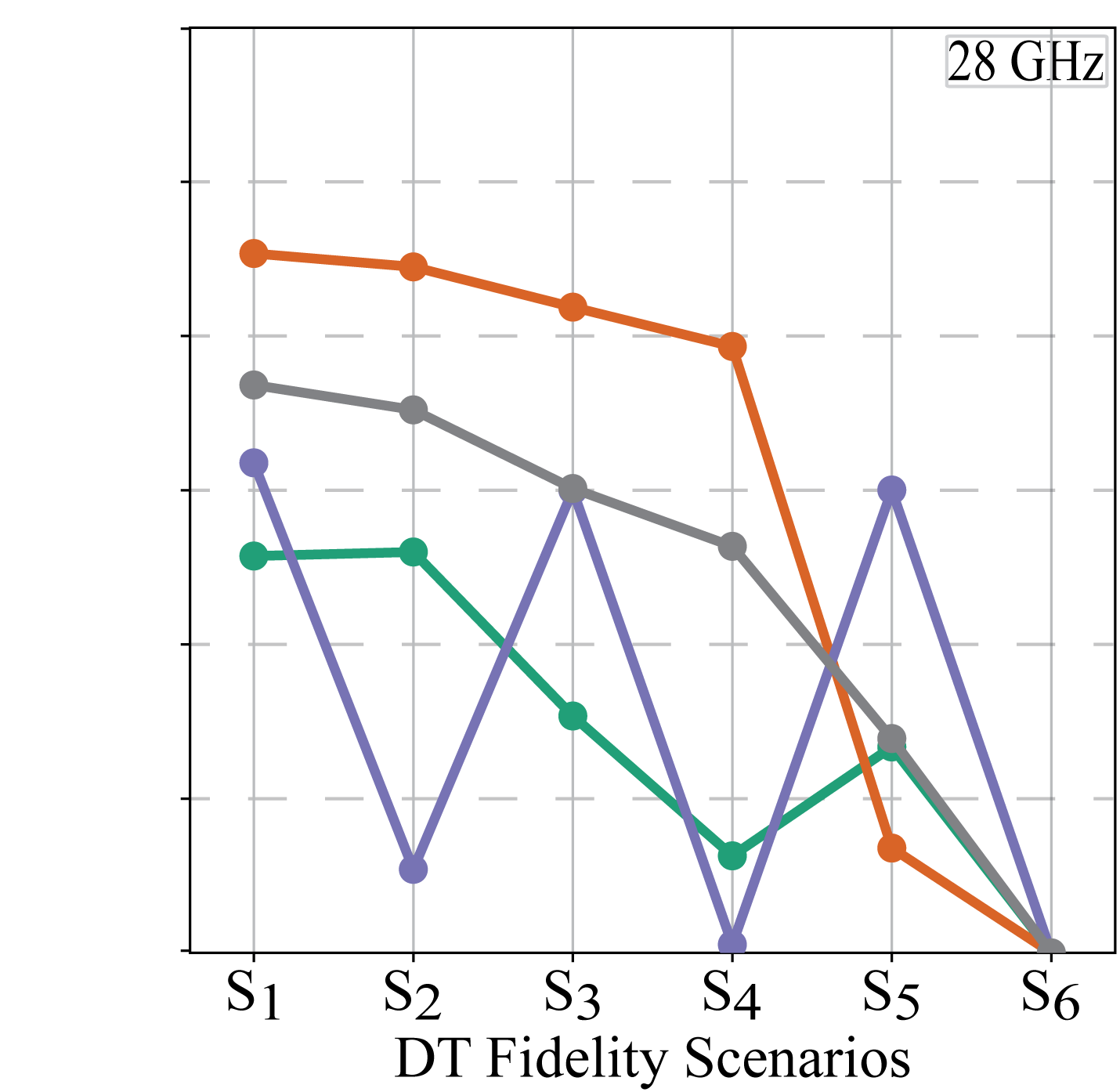}%
    }\hspace{-5mm}%
    \subfloat[\hspace*{-8mm}]{\label{fig:crt_60}%
        \includegraphics[height=4.5cm]{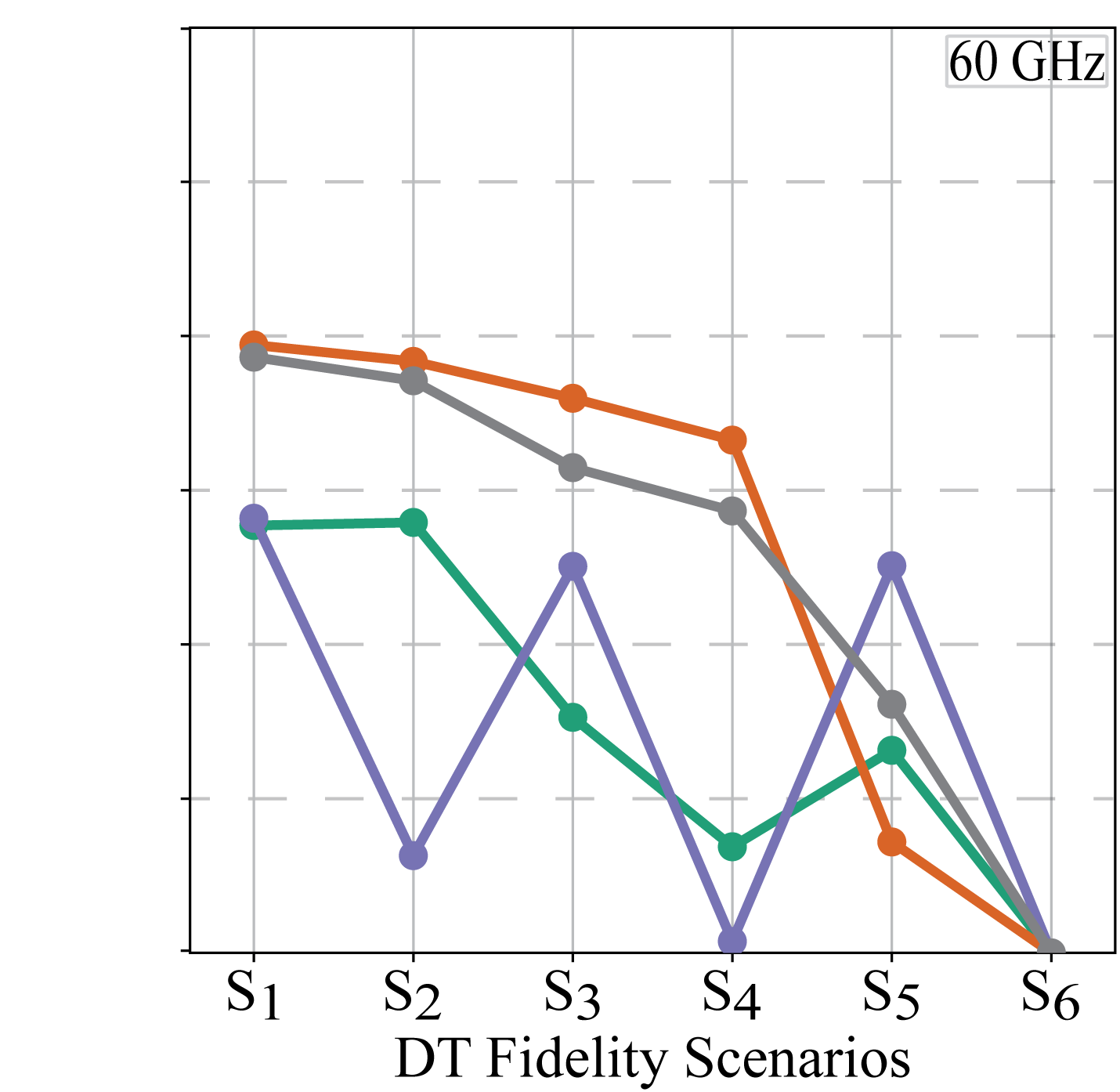}%
    } \\ \vspace{-3.5mm}%
    
    % --- Row 2: 60 GHz ---
    \hspace{0mm}% <--- ADJUST THIS SPACE to align bottom-left with top-left
    \subfloat[\hspace*{-8mm}]{\label{fig:tcrt_3p5}%
        \includegraphics[height=4.5cm]{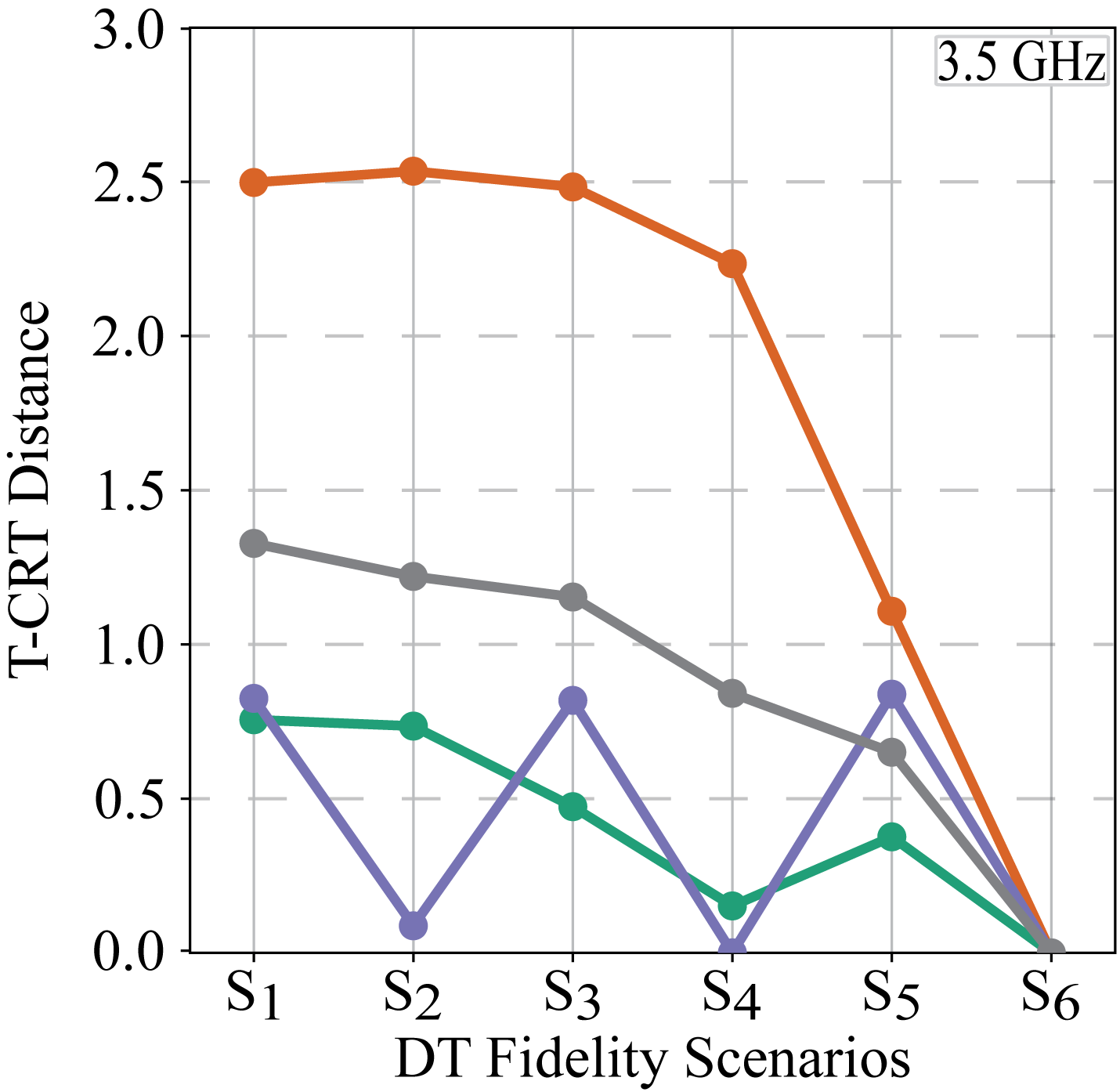}%
    }\hspace{-5mm}%
    \subfloat[\hspace*{-8mm}]{\label{fig:tcrt_13}%
        \includegraphics[height=4.5cm]{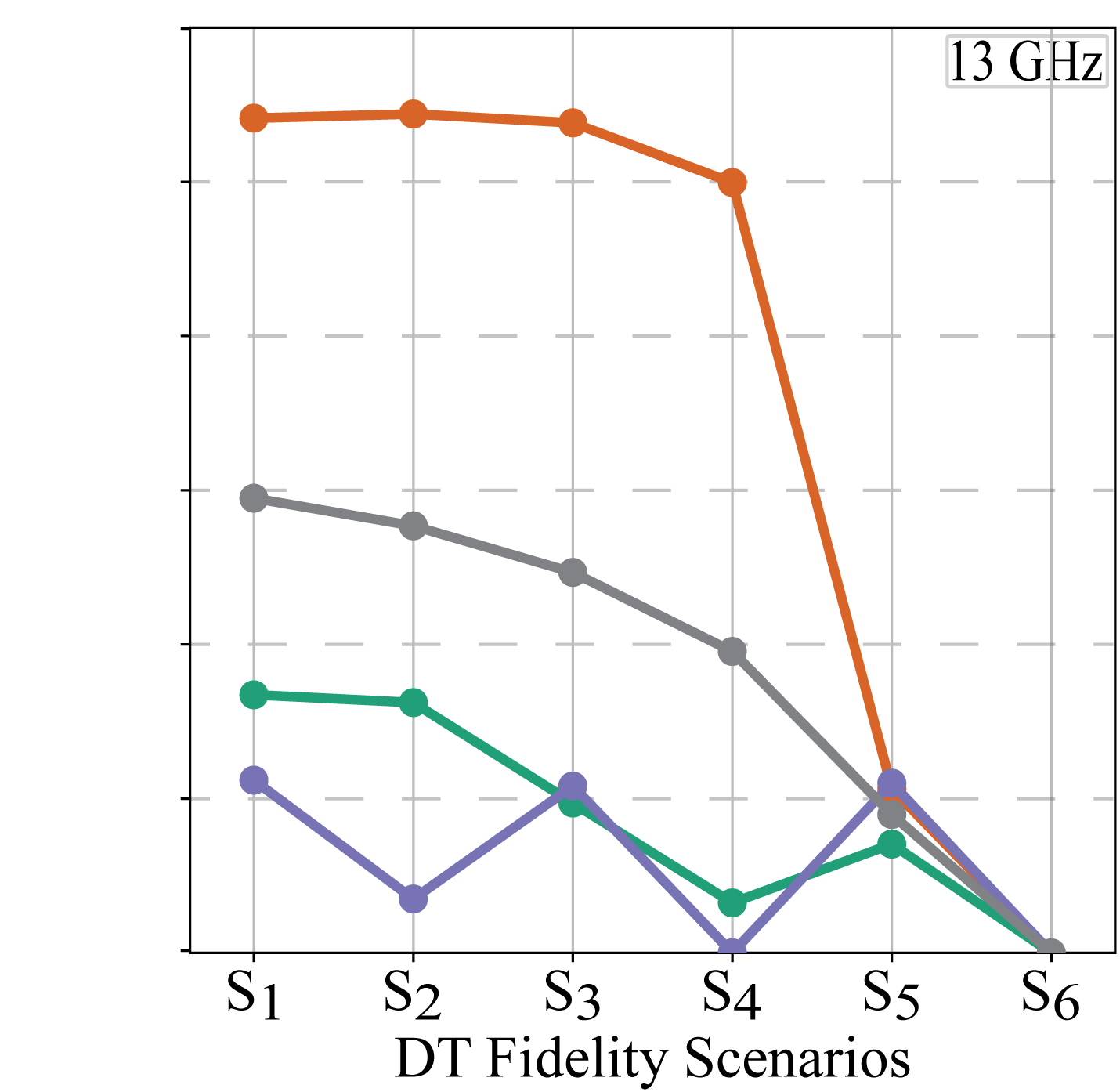}%
    }\hspace{-5mm}%
    \subfloat[\hspace*{-8mm}]{\label{fig:tcrt_28}%
        \includegraphics[height=4.5cm]{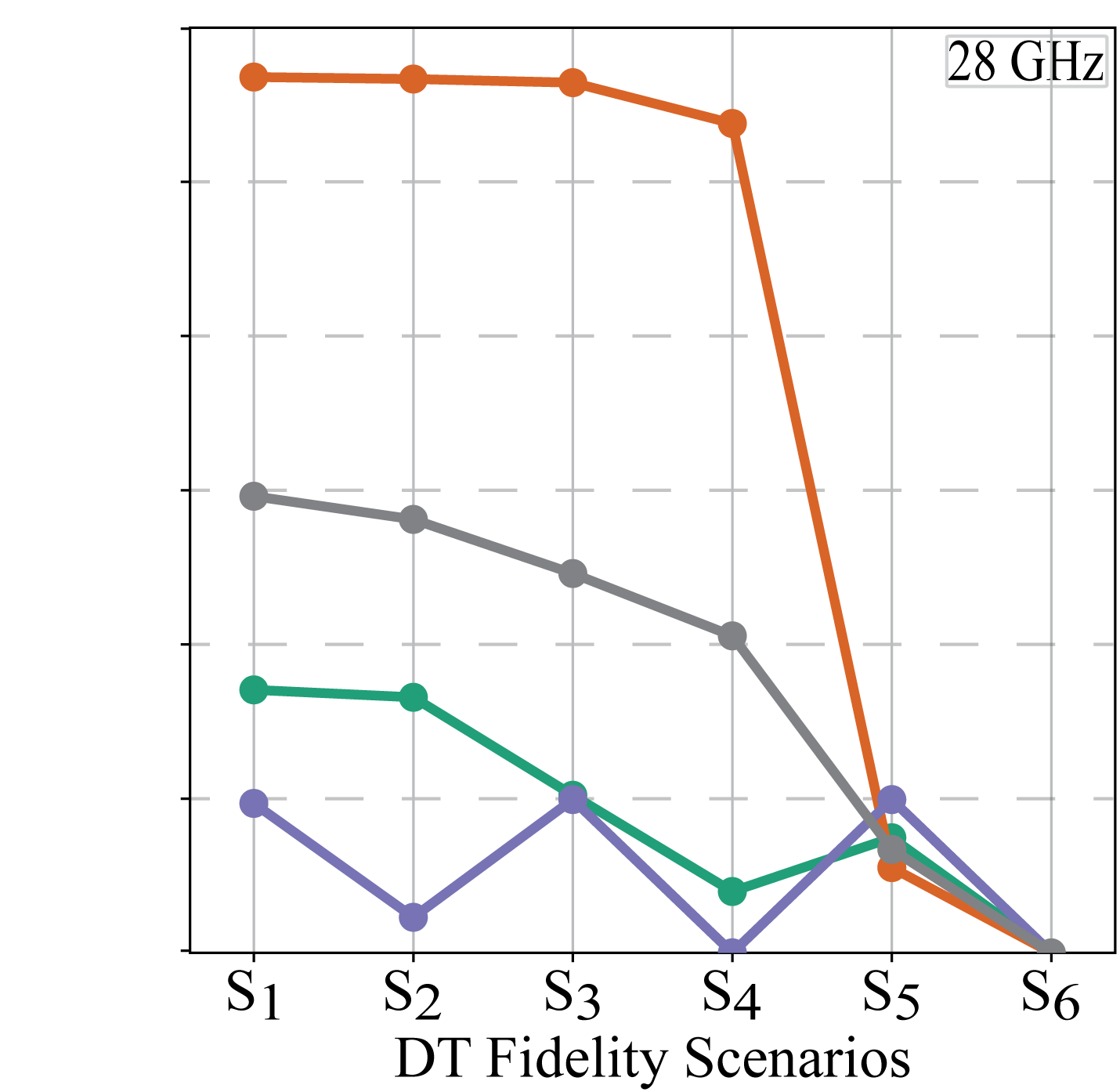}%
    }\hspace{-5mm}%
    \subfloat[\hspace*{-8mm}]{\label{fig:tcrt_60}%
        \includegraphics[height=4.5cm]{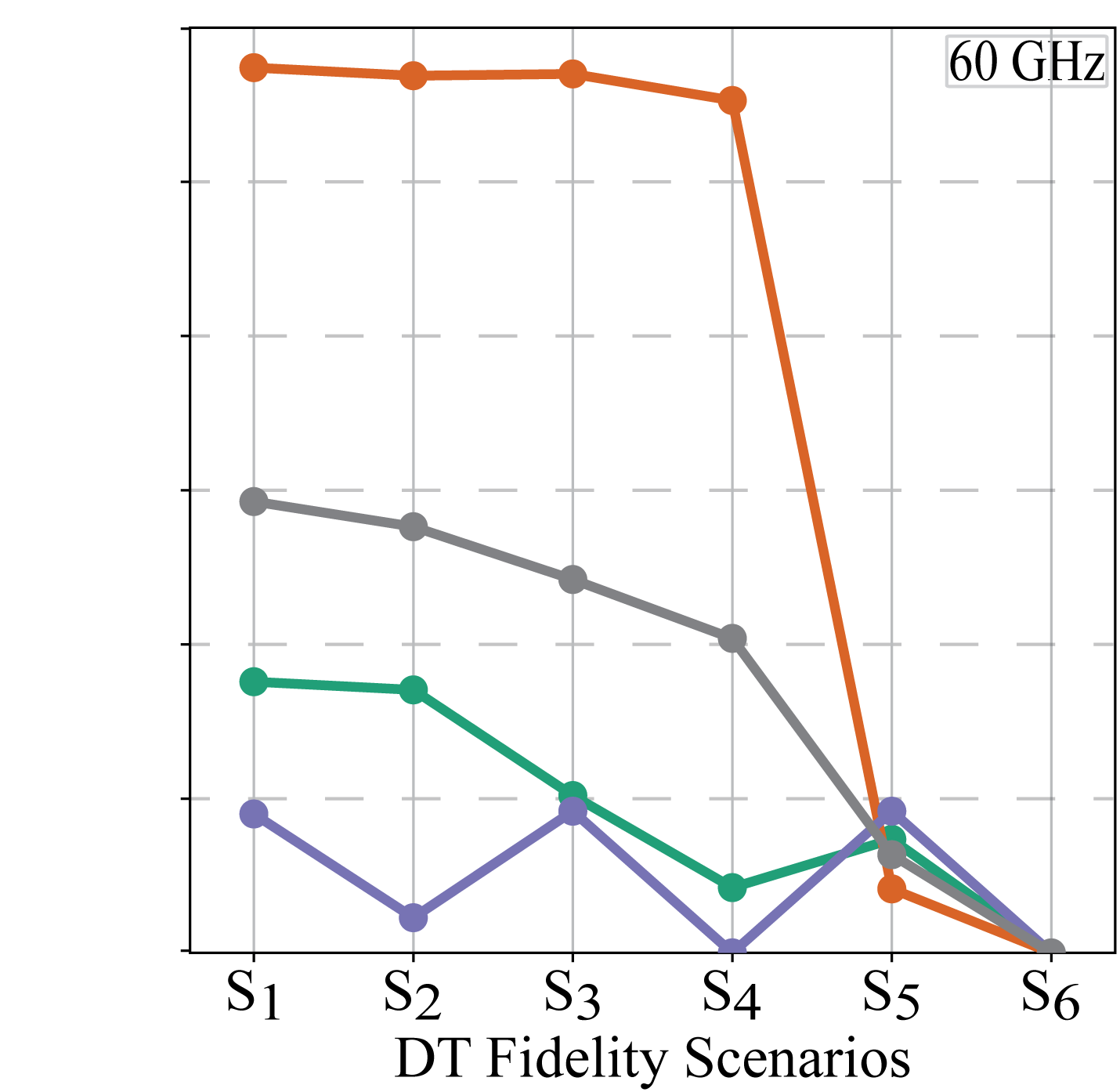}%
    }%
    \caption{Chamfer ray tracing (CRT) distance at (a) $\unit[3.5]{GHz}$, (b) $\unit[13]{GHz}$, (c) $\unit[28]{GHz}$, and (d) $\unit[60]{GHz}$. Truncated CRT (T-CRT) distance at (e) $\unit[3.5]{GHz}$, (f) $\unit[13]{GHz}$, (g) $\unit[28]{GHz}$, and (h) $\unit[60]{GHz}$. Curves represent three targeted regions ($\mathrm{R_1}$, $\mathrm{R_2}$, and $\mathrm{R_3}$) and map-wide analysis.}
    \label{fig:crt_and_tcrt}
\end{figure*}

\subsection{Doppler Spread} \label{sec:res_doppler}

Fig.~\ref{fig:doppler} shows the mean \ac{rmsdos} against the \ac{rx} speed. Since every Doppler shift scales linearly with the speed, the ratios between scenarios do not depend on it, and we report the values at $\unit[30]{km/h}$. The spread also scales with the carrier frequency, so scenarios are compared within each band. Across bands, the spread in $\mathrm{S_6}$ grows by a factor of $15.5$ to $16.1$ from $\unit[3.5]{GHz}$ to $\unit[60]{GHz}$, slightly less than the frequency ratio of $17.1$, as fewer paths contribute at higher frequencies.

Map-wide, a buildings-only \ac{dt} ($\mathrm{S_1}$) underestimates the \ac{rmsdos} by about $20\%$ in every band, from $\unit[26.3]{Hz}$ to $\unit[20.5]{Hz}$ at $\unit[3.5]{GHz}$ and from $\unit[423.3]{Hz}$ to $\unit[336.4]{Hz}$ at $\unit[60]{GHz}$ ($d=0.29$ to $0.35$). The gap comes from the street-level objects, the foliage, and the \ac{hf} materials of the full scene, with the largest steps from the \ac{hf} materials with street-level objects present ($\mathrm{S_3}\to\mathrm{S_4}$, $9.0\%$) and with foliage present ($\mathrm{S_5}\to\mathrm{S_6}$, $12.2\%$) at $\unit[3.5]{GHz}$, whereas the \ac{hf} building materials alone change it by $0.2\%$.

In $\mathrm{R_1}$, the dominant \ac{los} path concentrates most of the received power in a single direction, which limits the \ac{rmsdos} in $\mathrm{S_1}$ to $\unit[14.4]{Hz}$ at $\unit[3.5]{GHz}$. The street-level objects add paths from other directions and raise it by $37.6\%$ ($\mathrm{S_1}\to\mathrm{S_3}$, $d=0.35$), and the \ac{hf} materials of the buildings and street-level objects raise it by a further $34.4\%$ ($\mathrm{S_3}\to\mathrm{S_4}$, $d=0.41$). The building materials and the foliage have almost no effect ($|d| \leq 0.04$). As a result, the spread in $\mathrm{S_6}$ exceeds that in $\mathrm{S_1}$ by $78.9\%$ to $83.5\%$ in every band, from $\unit[14.4]{Hz}$ to $\unit[26.4]{Hz}$ at $\unit[3.5]{GHz}$ and from $\unit[229.9]{Hz}$ to $\unit[421.8]{Hz}$ at $\unit[60]{GHz}$.

In $\mathrm{R_2}$, the unobstructed \ac{los} path keeps the \ac{rmsdos} low in the scenarios without foliage, between $\unit[4.7]{Hz}$ and $\unit[6.4]{Hz}$ at $\unit[3.5]{GHz}$. Adding the foliage ($\mathrm{S_3}\to\mathrm{S_5}$) triples it to $\unit[14.5]{Hz}$, and to $\unit[234.7]{Hz}$ from $\unit[67.4]{Hz}$ at $\unit[60]{GHz}$, with $d$ between $1.50$ and $1.60$ in every band, since the dominant path is replaced by paths arriving from several directions. The \ac{hf} materials ($\mathrm{S_5}\to\mathrm{S_6}$) raise the spread by a further $16.5\%$ at $\unit[3.5]{GHz}$ and $12.0\%$ at $\unit[60]{GHz}$.

In the \ac{nlos} region $\mathrm{R_3}$, the received power arrives from multiple directions in all scenarios. The \ac{rmsdos} is therefore the highest of all regions and nearly insensitive to fidelity, ranging from $\unit[32.1]{Hz}$ to $\unit[34.5]{Hz}$ at $\unit[3.5]{GHz}$ and from $\unit[526.5]{Hz}$ to $\unit[544.1]{Hz}$ at $\unit[60]{GHz}$, with $|d| \leq 0.16$ for all fidelity steps.

\subsection{Holistic Multipath Structure: CRT and T-CRT} \label{sec:res_crt}

We compare the simplified scenarios ($\mathrm{S_1}$ to $\mathrm{S_5}$) with the reference $\mathrm{S_6}$ using the \ac{crt} on the $512$ strongest paths and the T-\ac{crt} (Section~\ref{sec:metrics_crt}) on the effective paths. Fig.~\ref{fig:crt_and_tcrt} shows both distances for all regions and bands.

From a map-wide perspective, both distances decrease monotonically with fidelity across all bands. At $\unit[3.5]{GHz}$, the \ac{crt} decreases from $0.38$ in $\mathrm{S_1}$ to $0.14$ in $\mathrm{S_5}$, and the T-\ac{crt} from $1.33$ to $0.65$.

In $\mathrm{R_2}$, the scenarios without foliage ($\mathrm{S_1}$ to $\mathrm{S_4}$) show the largest T-\ac{crt}, between $2.24$ and $2.53$ at $\unit[3.5]{GHz}$ and between $2.76$ and $2.87$ at $\unit[60]{GHz}$. At $36.9\%$ to $40.5\%$ of the links, these scenarios predict detectable paths where $\mathrm{S_6}$ has none in at least one seed. Excluding these mismatched realizations, the T-\ac{crt} of $\mathrm{S_1}$ to $\mathrm{S_3}$ remains between $0.82$ and $1.28$ across the bands. Adding the foliage ($\mathrm{S_3}\to\mathrm{S_5}$) reduces the T-\ac{crt} from $2.48$ to $1.11$ at $\unit[3.5]{GHz}$ and from $2.85$ to $0.21$ at $\unit[60]{GHz}$.

In the \ac{nlos} region $\mathrm{R_3}$, the T-\ac{crt} alternates with the material assignment in every band. At $\unit[3.5]{GHz}$, it decreases from $0.83$ in $\mathrm{S_1}$ to $0.09$ in $\mathrm{S_2}$ and from $0.82$ in $\mathrm{S_3}$ to $0.00$ in $\mathrm{S_4}$, which differs from $\mathrm{S_6}$ only in the foliage, while it remains at $0.84$ in $\mathrm{S_5}$. The materials thus govern the effective multipath structure in this region, consistent with the \ac{rmsds}, $\rho_{\mathrm{dom}}$, and capacity in Sections~\ref{sec:res_delay_dom} and~\ref{sec:res_cap}.

In the open \ac{los} region $\mathrm{R_1}$, the effective multipath structure changes considerably, although the previous metrics show little sensitivity to fidelity. The T-\ac{crt} of $\mathrm{S_1}$ ranges from $0.76$ at $\unit[3.5]{GHz}$ to $0.88$ at $\unit[60]{GHz}$. At $\unit[3.5]{GHz}$, adding the street-level objects ($\mathrm{S_1}\to\mathrm{S_3}$) reduces it from $0.76$ to $0.47$, the \ac{hf} materials of the buildings and street-level objects ($\mathrm{S_3}\to\mathrm{S_4}$) further to $0.15$, and $\mathrm{S_5}$, which differs from $\mathrm{S_6}$ only in its materials, retains $0.38$. Even in an open \ac{los} region, the effective multipath structure therefore depends on both the street-level geometry and the materials.

\subsection{Ray Tracing Runtime} \label{sec:res_time}

To evaluate the computational cost of geometric and material fidelity, we measure the wall-clock time of the \ac{rt} simulation on an NVIDIA RTX 3070. Table~\ref{tab:rt_runtime} lists the scene initialization time and the solver time per link, with and without diffuse scattering, for $10^{6}$ rays and a maximum depth of three.

Scene initialization is a one-time cost that grows with the number of 3D meshes in the scene. Loading the buildings-only scenes ($\mathrm{S_1}$ and $\mathrm{S_2}$) takes about $\unit[270]{ms}$, adding the street-level objects ($\mathrm{S_3}$ and $\mathrm{S_4}$) increases this to $\unit[640]{ms}$, and adding the foliage meshes ($\mathrm{S_5}$ and $\mathrm{S_6}$) to $\unit[810]{ms}$. The solver time, which recurs for every link, also grows with the geometry, from $\unit[95.1]{ms}$ in $\mathrm{S_1}$ to $\unit[122.5]{ms}$ in $\mathrm{S_6}$, an increase of $\unit[27.4]{ms}$, or $29\%$, per link. The material refinements ($\mathrm{S_1}\to\mathrm{S_2}$, $\mathrm{S_3}\to\mathrm{S_4}$, $\mathrm{S_5}\to\mathrm{S_6}$) change it by at most $\unit[1.1]{ms}$, as they change the interaction coefficients but not the number of launched rays. Diffuse scattering adds $4\%$ to $5\%$ to the solver time in all scenarios. In the considered scene, the computational cost of the \ac{hf} scenarios is therefore small, and their main cost is expected to lie in the scene preparation, since assigning materials to complex urban geometry currently relies on manual labeling or semantic segmentation, which vision-based material recognition may automate in the future.

\begin{table}[t]
\centering
\footnotesize
\caption{Average \ac{dt} scene initialization and \ac{rt} execution times with and without scattering per fidelity scenario, evaluated over $160$ independent runs.}
\label{tab:rt_runtime}
\resizebox{\columnwidth}{!}{%
\begin{tabular}{lccc}
\toprule
Scenario & Scene setup (ms) & \multicolumn{2}{c}{Solver (ms)} \\
\cmidrule(lr){3-4}
 & & Scat. on & Scat. off \\
\midrule
$\mathrm{S_1}$ & $280$ & $95.1 \pm 4.0$  & $90.3 \pm 2.0$  \\
$\mathrm{S_2}$ & $260$ & $95.3 \pm 4.0$  & $91.0 \pm 1.2$  \\
$\mathrm{S_3}$ & $640$ & $105.6 \pm 4.3$ & $101.5 \pm 2.1$ \\
$\mathrm{S_4}$ & $640$ & $106.7 \pm 4.0$ & $101.8 \pm 1.2$ \\
$\mathrm{S_5}$ & $810$ & $121.6 \pm 3.6$ & $116.5 \pm 1.1$ \\
$\mathrm{S_6}$ & $810$ & $122.5 \pm 4.7$ & $117.2 \pm 1.6$ \\
\bottomrule
\end{tabular}%
}
\end{table}

\section{Conclusion} \label{sec:conclusion}

This paper investigated the separate and joint effects of geometric and material fidelity on \ac{rt}-based wireless \acp{dt} across four frequency bands. By adding street-level objects, foliage, and \ac{hf} material assignments step by step, the analysis showed that environmental detail and material accuracy affect different aspects of the multipath channel, and that their relative importance depends on the propagation condition. In the reflection-dominated \ac{nlos} region, material fidelity had the largest effect on the \ac{efnop}, the dominant-path phase, the capacity, and the T-\ac{crt}. Where vegetation obstructed the links, foliage was the dominant element, since omitting it preserved \ac{los} paths that the reference scene blocks and led to the largest overestimation of the capacity and the largest T-\ac{crt}. In the open \ac{los} region, street-level objects and \ac{hf} materials left the capacity almost unchanged but altered the effective multipath structure and increased the \ac{rmsdos}. The effect of the \ac{hf} materials also depended on the geometry. In the open \ac{los} region, the materials changed the channel much more once street-level objects were present, whereas in the vegetated region, the foliage masked their effect.

These results lead to several lessons for building wireless \acp{dt}. First, fidelity requirements are site-specific, so the modeling effort should follow the propagation condition, with foliage prioritized where vegetation obstructs the links and accurate building materials prioritized in reflection-dominated areas. Second, power-based metrics such as capacity can hide fidelity gaps affecting mobile users, so a \ac{dt} intended for mobility should also be assessed using time-varying metrics such as the Doppler spread. Third, map-wide statistics alone can understate the required fidelity and should be complemented by region-level evaluations. Fourth, since the simulation cost of an \ac{hf}-\ac{dt} is small, its main cost is expected to lie in scene preparation, which motivates automated object segmentation and material assignment.

These results follow from the modeling choices of this study, in which the foliage acts as an opaque obstacle, the \ac{efnop} assumes the full array gain for every path, and the links use isotropic \ac{siso} antennas with static scatterers. The opaque foliage is consistent with canopy attenuation at \ac{mmwave} frequencies, whereas in the lower bands, where attenuation is lower, the foliage effects are likely overstated. Future work will model partial transmission through foliage, calibrate the diffuse scattering parameters, validate the fidelity steps against controlled channel measurements in other environments, and extend the analysis to multi-antenna links with beamforming and dynamic scenes.

\section*{Acknowledgment} \label{sec:Acknowledgment}

The authors acknowledge the use of Claude and Gemini to assist with code writing, text editing, and grammatical enhancements. The application of artificial intelligence was restricted to drafting assistance and structural recommendations. The authors reviewed and verified all final content for accuracy and scientific integrity.

\renewcommand{\refname}{REFERENCES}
\bibliographystyle{IEEEtran}
\bibliography{IEEEabrv,references}

@STRING{IEEE_J_VT         = "{IEEE} Trans. Veh. Technol."}

@STRING{IEEE_J_JSAC       = "{IEEE} J. Sel. Areas Commun."}

@STRING{IEEE_J_COM        = "{IEEE} Trans. Commun."}

@STRING{IEEE_J_WCOM       = "{IEEE} Trans. Wireless Commun."}

@STRING{IEEE_OJCOM        = "{IEEE} Open J. Commun. Soc."}

@STRING{IEEE_WICOML       = "{IEEE} Wireless Commun. Lett."}

@STRING{IEEE_TMCOM        = "{IEEE} Trans. Mach. Learn. Commun. Netw."}

@STRING{IEEE_J_NET        = "{IEEE/ACM} Trans. Netw."}

@STRING{IEEE_NETW         = "{IEEE} Netw."}

@STRING{COMP_NETW        = "Comput. Netw."}

@STRING{IEEE_J_GRS        = "{IEEE} Trans. Geosci. Remote Sens."}

@STRING{IEEE_J_AWPL       = "{IEEE} Antennas Wireless Propag. Lett."}

@STRING{IEEE_J_AP         = "{IEEE} Trans. Antennas Propag."}

@STRING{IEEE_J_MTT        = "{IEEE} Trans. Microw. Theory Tech."}

@STRING{IEEE_J_IM         = "{IEEE} Trans. Instrum. Meas."}

@STRING{IEEE_M_COM        = "{IEEE} Commun. Mag."}

@STRING{IEEE_O_CSTO        = "{IEEE} Commun. Surveys Tuts."}

@STRING{INT_J_MW           = "Int. J. Microw. Wirel. Technol."}

@IEEEtranBSTCTL{BSTcontrol,
	CTLdash_repeated_names = "no",
	CTLuse_forced_etal = "yes",
	CTLmax_names_forced_etal = "6",
	CTLnames_show_etal = "6"
}

@STRING{VTC            = "Proc. IEEE Vehic. Technol. Conf. (VTC)"}

@STRING{ICC            = "Proc. IEEE Int. Conf. Commun. (ICC)"}

@string{GLOBECOM       = "Proc. IEEE Global Commun. Conf. (GLOBECOM)"}

@STRING{MOCAST           = "Proc. 6th Int. Conf. Modern Circuits Syst. Technol. (MOCAST)"}

@STRING{CoRL       = "Proc. Conf. Robot Learning (CoRL)"}

@STRING{ECIS       = "Proc. IEEE Int. Conf. Electron., Commun. Intell. Sci. (ECIS)"}

@STRING{IPIN         = "Proc. IEEE Int. Conf. Indoor Position. Indoor Navig. (IPIN)"}

@STRING{ORSS         = " Proc. IEEE Int. Oppot. Res. Scholars Symp. (ORSS)"}

@STRING{INFOCOM         = " Proc. IEEE INFOCOM"}

@ARTICLE{dt_main1_definition,
  author={Khan, Latif U. and Han, Zhu and Saad, Walid and Hossain, Ekram and Guizani, Mohsen and Hong, Choong Seon},
  journal=IEEE_O_CSTO, 
  title={Digital Twin of Wireless Systems: Overview, Taxonomy, Challenges, and Opportunities}, 
  year={2022},
  volume={24},
  number={4},
  pages={2230-2254},
  doi={10.1109/COMST.2022.3198273}}

@ARTICLE{6g_surv_saad,
  author={Saad, Walid and Bennis, Mehdi and Chen, Mingzhe},
  journal=IEEE_NETW, 
  title={A Vision of {6G} Wireless Systems: Applications, Trends, Technologies, and Open Research Problems}, 
  year={2020},
  volume={34},
  number={3},
  pages={134-142},
  doi={10.1109/MNET.001.1900287}}

@ARTICLE{isac,
  author={Liu, Fan and Cui, Yuanhao and Masouros, Christos and Xu, Jie and Han, Tony Xiao and Eldar, Yonina C. and Buzzi, Stefano},
  journal=IEEE_J_JSAC, 
  title={Integrated Sensing and Communications: Toward Dual-Functional Wireless Networks for {6G} and Beyond}, 
  year={2022},
  volume={40},
  number={6},
  pages={1728-1767},
  doi={10.1109/JSAC.2022.3156632}}

@ARTICLE{alkh_dt_mag,
  author={Alkhateeb, Ahmed and Jiang, Shuaifeng and Charan, Gouranga},
  journal=IEEE_M_COM, 
  title={Real-Time Digital Twins: Vision and Research Directions for {6G} and Beyond}, 
  year={2023},
  volume={61},
  number={11},
  pages={128-134},
  doi={10.1109/MCOM.001.2200866}}

@techreport{nokia2025dt,
    author      = {{Nokia Bell Labs}},
    title       = {Digital Twins in {6G} Networks: Revolutionizing Connectivity and {RAN} Performance},
    institution = {Nokia},
    type        = {White Paper},
    year        = {2025},
}

@INPROCEEDINGS{alk_jiang_dt_realw,
  author={Jiang, Shuaifeng and Alkhateeb, Ahmed},
  booktitle=ICC, 
  title={Digital Twin Based Beam Prediction: Can We Train in the Digital World and Deploy in Reality?}, 
  year={2023},
  volume={},
  number={},
  pages={36-41},
  doi={10.1109/ICCWorkshops57953.2023.10283592}}

@INPROCEEDINGS{giordani2017mmwave,
  author={Giordani, Marco and Zanella, Andrea and Zorzi, Michele},
  booktitle=MOCAST, 
  title={Millimeter wave communication in vehicular networks: Challenges and opportunities}, 
  year={2017},
  volume={},
  number={},
  pages={1-6},
  doi={10.1109/MOCAST.2017.7937682}}

@ARTICLE{alk_dt_aided_csi_fb,
  author={Luo, Hao and Jiang, Shuaifeng and Khosravirad, Saeed R. and Alkhateeb, Ahmed},
  journal=IEEE_J_COM, 
  title={Digital Twin Aided Massive {MIMO} {CSI} Feedback: Exploring the Impact of Twinning Fidelity}, 
  year={2025},
  volume={73},
  number={12},
  pages={15909-15925},
  doi={10.1109/TCOMM.2025.3618710}}

@ARTICLE{abbas2015simulation,
  author={Abbas, Taimoor and Nuckelt, Jörg and Kürner, Thomas and Zemen, Thomas and Mecklenbräuker, Christoph F. and Tufvesson, Fredrik},
  journal=IEEE_J_AP, 
  title={Simulation and Measurement-Based Vehicle-to-Vehicle Channel Characterization: Accuracy and Constraint Analysis}, 
  year={2015},
  volume={63},
  number={7},
  pages={3208-3218},
  doi={10.1109/TAP.2015.2428280}}

@article{ref_cazzella,
title = {High-fidelity {RF} mapping: Assessing environmental modeling in {6G} network digital twins},
journal = COMP_NETW,
volume = {274},
pages = {111797},
year = {2026},
issn = {1389-1286},
doi = {https://doi.org/10.1016/j.comnet.2025.111797},
author = {Lorenzo Cazzella and Francesco Linsalata and Damiano Badini and Matteo Matteucci and Maurizio Magarini and Umberto Spagnolini},
}

@INPROCEEDINGS{Shi_calibration_ecis,
  author={Shi, Jiayue and Huang, Chen and Qi, Tianrun and Li, Junling and Wang, Cheng-Xiang},
  booktitle=ECIS, 
  title={A Novel Material Parameter Calibration Algorithm for {6G} Ray-Tracing Channel Modeling}, 
  year={2025},
  volume={},
  number={},
  pages={1-6},
  doi={10.1109/ECIS65594.2025.11087107}}

@misc{yinghorama,
      title={{HoRAMA}: Holistic Reconstruction with Automated Material Assignment for Ray Tracing using {NYURay}}, 
      author={Mingjun Ying and Guanyue Qian and Xinquan Wang and Peijie Ma and Dipankar Shakya and Theodore S. Rappaport},
      year={2026},
      note={arXiv preprint arXiv:2602.12942} 
}

@ARTICLE{ai_based_csi_fb,
  author={Huang, Tzu-Hao and Wen, Chao-Kai and Tsai, Shang-Ho and Duong, Trung Q.},
  journal=IEEE_WICOML, 
  title={{AI}-Based {CSI} Feedback With Digital Twins: Real-World Validation and Insights}, 
  year={2025},
  volume={14},
  number={8},
  pages={2396-2400},
  doi={10.1109/LWC.2025.3570738}}

@ARTICLE{carla_bldg_conc_toward_rt_dt,
  author={Zhu, Michele and Cazzella, Lorenzo and Linsalata, Francesco and Magarini, Maurizio and Matteucci, Matteo and Spagnolini, Umberto},
  journal=IEEE_OJCOM, 
  title={Toward Real-Time Digital Twins of {EM} Environments: Computational Benchmark for Ray Launching Software}, 
  year={2024},
  volume={5},
  number={},
  pages={6291-6302},
  doi={10.1109/OJCOMS.2024.3463963}}

@inproceedings{carla,
  title = {{CARLA}: {An} Open Urban Driving Simulator},
  author = {Dosovitskiy, Alexey and Ros, German and Codevilla, Felipe and Lopez, Antonio and Koltun, Vladlen},
  booktitle = CoRL,
  pages = {1--16},
  year = {2017}
}

@misc{OpenStreetMap,
   author = {{OpenStreetMap contributors}},
   title = {{Planet dump retrieved from https://planet.osm.org }},
   howpublished = "\url{ https://www.openstreetmap.org }",
   year = {2017},
 }

@electronic{blender,
  title = {Blender: A {3D} modelling and rendering package},
  author = {{Blender Development Team}},
  organization = {Blender Foundation},
  address = {Amsterdam, The Netherlands},
  year = {2026},
  url = {https://www.blender.org}
}

@electronic{mitsubablender,
  author = {Jakob, Wenzel and Juhé, Francesc and Styperek, Bartosz and {Mitsuba Renderer Team}},
  title = {Mitsuba integration add-on for {Blender}},
  url = {https://github.com/mitsuba-renderer/mitsuba-blender},
  year = {2026}
}

@inproceedings{sionna,
  title={Sionna {RT}: Differentiable Ray Tracing for Radio Propagation Modeling},
  author={Hoydis, Jakob and A{\"i}t Aoudia, Fay{\c{c}}al and Cammerer, Sebastian and Nimier-David, Merlin and Binder, Nikolaus and Marcus, Guillermo and Keller, Alexander},
  booktitle=GLOBECOM,
  pages={317--321},
  year={2023},
  doi={10.1109/GCWkshps58843.2023.10465179}
}

@techreport{itu_rec_40,
  author      = {{ITU-R}},
  title       = {Effects of building materials and structures on radiowave propagation in the range of 1 {MHz} to {450 GHz}},
  institution = {International Telecommunication Union},
  type = {Recommendation},
  number = {ITU-R P.2040-4},
  month       = sep,
  year        = {2025}
}

@ARTICLE{ulaby_p1,
  author={El-rayes, Mohamed A. and Ulaby, Fawwaz T.},
  journal=IEEE_J_GRS, 
  title={Microwave Dielectric Spectrum of Vegetation - Part {I}: Experimental Observations}, 
  year={1987},
  volume={GE-25},
  number={5},
  pages={541-549},
  doi={10.1109/TGRS.1987.289832}}

@ARTICLE{ulaby_p2,
  author={Ulaby, Fawwaz T. and El-rayes, Mohamed A.},
  journal=IEEE_J_GRS, 
  title={Microwave Dielectric Spectrum of Vegetation - Part {II}: Dual-Dispersion Model}, 
  year={1987},
  volume={GE-25},
  number={5},
  pages={550-557},
  doi={10.1109/TGRS.1987.289833}}

@book{balanis2012advanced,
  title={Advanced Engineering Electromagnetics},
  author={Balanis, Constantine A},
  year={2012},
  edition={2nd},
  publisher={John Wiley \& Sons}
}

@ARTICLE{lai2023,
  author={Lai, Chiehping and Senic, Damir and Gentile, Camillo and Senic, Jelena and Golmie, Nada},
  journal={IEEE Access}, 
  title={Raytracing Digital Foliage at Millimeter-Wave: A Case Study on Calibration Against {60-GHz} Channel Measurements on Summer and Winter Trees}, 
  year={2023},
  volume={11},
  number={},
  pages={145931-145943},
  doi={10.1109/ACCESS.2023.3345248}}

@ARTICLE{riddle2003,
  author={Riddle, B. and Baker-Jarvis, J. and Krupka, J.},
  journal=IEEE_J_MTT, 
  title={Complex permittivity measurements of common plastics over variable temperatures}, 
  year={2003},
  volume={51},
  number={3},
  pages={727-733},
  doi={10.1109/TMTT.2003.808730}}

@ARTICLE{charbonnier2020,
  author={Charbonnier, Romain and Lai, Chiehping and Tenoux, Thierry and Caudill, Derek and Gougeon, Grégory and Senic, Jelena and others},
  journal=IEEE_J_VT, 
  title={Calibration of Ray-Tracing With Diffuse Scattering Against {28-GHz} Directional Urban Channel Measurements}, 
  year={2020},
  volume={69},
  number={12},
  pages={14264-14276},
  doi={10.1109/TVT.2020.3038620}}

@ARTICLE{degliesposti2007,
  author={Degli-Esposti, Vittorio and Fuschini, Franco and Vitucci, Enrico M. and Falciasecca, Gabriele},
  journal=IEEE_J_AP, 
  title={Measurement and Modelling of Scattering From Buildings}, 
  year={2007},
  volume={55},
  number={1},
  pages={143-153},
  doi={10.1109/TAP.2006.888422}}

@INPROCEEDINGS{lidar_ai_aug_5g6g,
  author={Schubert, Jakob and Yammine, George and Karbownik, Piotr and Maestri, Andrea and George, Nisha and Stahlke, Maximilian and others},
  booktitle=IPIN, 
  title={{AI}-Augmented Digital Twin Framework for Scalable {5G/6G} Network Densification}, 
  year={2025},
  volume={},
  number={},
  pages={1-6},
  doi={10.1109/IPIN66788.2025.11213435}}

@ARTICLE{akgun2024advancing,
  author={Akgun, Berk and Jolly, Aditya and Sachdev, Balwinder and Ravichandran, Divya and Amiri, Roohollah and Jain, Vikas and others},
  journal={IEEE Access}, 
  title={Advancing Next Generation Wireless Networks With Digital Twin: Construction, Validation, and Real-World Applications on an Indoor {Over-the-Air} Testbed}, 
  year={2024},
  volume={12},
  number={},
  pages={166298-166319},
  doi={10.1109/ACCESS.2024.3493609}}

@ARTICLE{delmoro2025site,
  author={Moro, Lorenzo Del and Linsalata, Francesco and Spagnolini, Umberto and Magarini, Maurizio},
  journal=IEEE_J_COM, 
  title={Site Geometry and Calibration Uncertainties in Digital Twin-enabled Channel Estimation}, 
  year={2026},
  volume={},
  number={},
  pages={1-1},
  doi={10.1109/TCOMM.2026.3725321}}

@ARTICLE{open_wireless,
  author={Iye, Tetsuya and Sakamoto, Masaya and Takaya, Shohei and Sato, Eisaku and Susukida, Yuki and Nagaoka, Yu and others},
  journal={IEEE Access}, 
  title={Open Wireless Digital Twin: End-to-End {5G} Mobility Emulation With OpenAirInterface and Ray Tracing}, 
  year={2025},
  volume={13},
  number={},
  pages={175109-175122},
  doi={10.1109/ACCESS.2025.3619105}}

@ARTICLE{multiverse,
  author={Salehi, Batool and Demir, Utku and Roy, Debashri and Pradhan, Suyash and Dy, Jennifer and Ioannidis, Stratis and others},
  journal=IEEE_J_NET , 
  title={Multiverse at the Edge: Interacting Real World and Digital Twins for Wireless Beamforming}, 
  year={2024},
  volume={32},
  number={4},
  pages={3092-3110},
  doi={10.1109/TNET.2024.3377114}}

@INPROCEEDINGS{karthik2025experiments,
  author={Marlin, Aaron and Qu, Lilian and Zhu, Max and Matson, Neil Cameron and Sundaresan, Karthikeyan},
  booktitle=ORSS, 
  title={Experiments in Wireless Digital Twin Creation}, 
  year={2025},
  volume={},
  number={},
  pages={1-5},
  doi={10.1109/ORSS66051.2025.11121633}}

@ARTICLE{ruah2024calibrating,
  author={Ruah, Clement and Simeone, Osvaldo and Hoydis, Jakob and Al-Hashimi, Bashir},
  journal=IEEE_TMCOM, 
  title={Calibrating Wireless Ray Tracing for Digital Twinning Using Local Phase Error Estimates}, 
  year={2024},
  volume={2},
  number={},
  pages={1193-1215},
  doi={10.1109/TMLCN.2024.3448391}}

@misc{ai2025propagation,
      title={Propagation-Consistent Wireless Environment Digital Twin Construction Under Sparse Measurements}, 
      author={Junjie Ai and Shurui Xu and Yanqing Ren and Zhuoyu Liu and Weicong Chen and Wankai Tang and others},
      year={2026},
      note={arXiv preprint arXiv:2605.22361v1},
}

@misc{2026_adaptwin,
      title={{AdaPTwin}: Adaptive Multi-Fidelity Predictive Digital Twin for Proactive Radio Resource Management in Vehicular Networks}, 
      author={Armin Makvandi and Md. Zoheb Hassan and Md. Jahangir Hossain},
      year={2026},
      note={arXiv preprint arXiv:2605.21897},
}

@INPROCEEDINGS{stoch_worse,
  author={Pegurri, Roberto and Linsalata, Francesco and Moro, Eugenio and Hoydis, Jakob and Spagnolini, Umberto},
  booktitle=INFOCOM, 
  title={Toward Digital Network Twins: Integrating Sionna {RT} in {ns-3} for {6G} {Multi-Rat} Networks Simulations}, 
  year={2025},
  volume={},
  number={},
  pages={1-6},
  doi={10.1109/INFOCOMWKSHPS65812.2025.11152946}}

@misc{zhou2026fidelity,
      title={Fidelity Where it Matters: Site-Specific Nonuniform Refinement for Wireless Digital Twins}, 
      author={Zihao Zhou and Zhaolin Wang and Yuanwei Liu},
      year={2026},
      note={arXiv preprint arXiv:2605.08772v1},
}

@ARTICLE{3dwifisignal,
  author={Wang, Mengyuan and Wang, Haopeng and Dong, Haiwei and Saddik, Abdulmotaleb El},
  journal=IEEE_J_IM, 
  title={{3D} {Wi-Fi} Signal Measurement in Realistic Digital Twin Testbed Environments Using Ray Tracing}, 
  year={2026},
  volume={75},
  number={},
  pages={1-13},
  doi={10.1109/TIM.2026.3660422}}

@misc{alikhani2025wireless,
      title={Wireless Digital Twin Calibration: Refining {DFT}-Domain Channel Information}, 
      author={Hao Luo and Saeed R. Khosravirad and Ahmed Alkhateeb},
      year={2026},
      note={arXiv preprint arXiv:2603.16126v2},
}

@book{cohen1988statistical,
  title={Statistical Power Analysis for the Behavioral Sciences},
  author={Cohen, Jacob},
  year={1988},
  edition={2nd},
  publisher={Lawrence Erlbaum Associates}
}

@techreport{3gpp_ts38_104,
  author      = {{3GPP}},
  title       = {{{NR}; Base Station ({BS}) radio transmission and reception}},
  institution = {3rd Generation Partnership Project (3GPP)},
  type = {Technical Specification (TS)},
  number = {TS 38.104, V19.4.0, Rel. 19},
  year        = {2026}
}

@techreport{itu_p833,
  author = {{ITU-R}},
  title       = {Attenuation in vegetation},
  institution = {International Telecommunication Union},
  type        = {Recommendation},
  number = {ITU-R P.833-10}, 
  month = sep, 
  year = {2021}
}

@ARTICLE{kibaroglu2018,
  author={Kibaroglu, Kerim and Sayginer, Mustafa and Phelps, Thomas and Rebeiz, Gabriel M.},
  journal=IEEE_J_MTT, 
  title={A 64-Element 28-{GHz} Phased-Array Transceiver With 52-{dBm} {EIRP} and 8–12-{Gb/s} {5G} Link at 300 Meters Without Any Calibration}, 
  year={2018},
  volume={66},
  number={12},
  pages={5796-5811},
  doi={10.1109/TMTT.2018.2854174}}

@ARTICLE{mmwave_sparse,
  author={Sloane, William and Gentile, Camillo and Shafi, Mansoor and Senic, Jelena and Martin, Philippa A. and Woodward, Graeme K.},
  journal=IEEE_J_AWPL, 
  title={Measurement-Based Analysis of Millimeter-Wave Channel Sparsity}, 
  year={2023},
  volume={22},
  number={4},
  pages={784-788},
  doi={10.1109/LAWP.2022.3225246}}

@book{balanis_antenna,
  title={Antenna Theory: Analysis and Design},
  author={Balanis, Constantine A},
  edition={4th},
  year={2016},
  publisher={John Wiley \& Sons}
}

@book{goldsmith_wireless,
  title={Wireless Communications},
  author={Goldsmith, Andrea},
  year={2005},
  publisher={Cambridge University Press}
}

@ARTICLE{karim2026dt,
  author={Karim, Mahima and Hassan, Md. Zoheb and Rahman, Md. Arafatur},
  journal=IEEE_OJCOM, 
  title={Digital Twin for Context Awareness, Security, and Resilience in Vehicular Networks for {5G} and Beyond: A Comprehensive Survey}, 
  year={2026},
  volume={7},
  number={},
  pages={10687-10730},
  doi={10.1109/OJCOMS.2026.3725212}}

@article{goktepe2016influence,
author={Göktepe, Baris and Peter, Michael and Weiler, Richard J. and Keusgen, Wilhelm}, 
title={The influence of street furniture, tree trunks, and traffic in urban scenarios on ray tracing simulations in the millimeter wave band}, 
journal=INT_J_MW, 
volume={8}, 
number={4–5}, 
DOI={10.1017/S1759078716000349}, 
year={2016}, 
pages={785–793}}

@ARTICLE{zochmann2019position,
  author={Z{ö}chmann, Erich and Hofer, Markus and Lerch, Martin and Pratschner, Stefan and Bernadó, Laura and Blumenstein, Jiri and others},
  journal={IEEE Access}, 
  title={Position-Specific Statistics of {60 GHz} Vehicular Channels During Overtaking}, 
  year={2019},
  volume={7},
  number={},
  pages={14216-14232},
  doi={10.1109/ACCESS.2019.2893136}}

@ARTICLE{van3twin,
  author={Pegurri, Roberto and Gasco, Diego and Linsalata, Francesco and Rapelli, Marco and Moro, Eugenio and Raviglione, Francesco and others},
  journal=IEEE_J_WCOM, 
  title={{VaN3Twin}: The Multi-Technology {V2X} Digital Twin With Ray Tracing in the Loop}, 
  year={2026},
  volume={25},
  number={},
  pages={16812-16827},
  doi={10.1109/TWC.2026.3685710}}

@unpublished{yildirim2027vtc,
  author = {Yildirim, Bumin K. and Abdallah, Asmaa and Celik, Abdulkadir and Eltawil, Ahmed M.},
  title  = {Digital Twin Fidelity in {FR3}: Impact of Foliage, Non-Building Objects, and Materials on Static and Mobile Channels},
  note   = {submitted to \emph{Proc. IEEE Veh. Technol. Conf. (VTC)}},
  year   = {2027}
}

\vfill

\end{document}